\documentclass[a4paper, USenglish, cleveref, autoref]{lipics-v2021}
\pdfoutput=1 %uncomment to ensure pdflatex processing (mandatatory e.g. to submit to arXiv)
\hideLIPIcs  %uncomment to remove references to LIPIcs series (logo, DOI, ...), e.g. when preparing a pre-final version to be uploaded to arXiv or another public repository

\title{Modelling Skill-Based Queueing Systems using Pass-and-Swap Queues and Whittle Networks}

\titlerunning{Modelling Skill-Based Queueing Systems}

\author{Céline Comte\footnote{Corresponding author}}{LAAS-CNRS, Université de Toulouse, CNRS, Toulouse, France}{celine.comte@cnrs.fr}{https://orcid.org/0009-0005-9413-7124}{}

\author{Jan-Pieter Dorsman}{Korteweg-de Vries Institute for Mathematics, University of Amsterdam, Amsterdam, The Netherlands}{j.l.dorsman@uva.nl}{https://orcid.org/0000-0001-6403-6377}{The work of Jan-Pieter Dorsman was in part supported by the NWO Gravitation project NETWORKS under grant no.\ 024.002.003.}

\author{Kristen Gardner}{Department of Computer Science, Amherst College, Amherst, USA}{kgardner@amherst.edu}{https://orcid.org/0000-0001-9126-3516}{}

\authorrunning{C. Comte, J.\,L. Dorsman, and K. Gardner}

\Copyright{Céline Comte, Jan-Pieter Dorsman, and Kristen Gardner}

 %ACM 2012 classifications from https://dl.acm.org/ccs/ccs_flat.cfm


\category{}

\relatedversion{}

\nolinenumbers %uncomment to disable line numbering

\theoremstyle{EX}
\newtheorem{system}{SBQS}

\usepackage[acronym]{glossaries}
\glsdisablehyper
\newacronym{alis}{ALIS}{assign-to-the-longest-idle-server}
\newacronym{bf}{BF}{balanced fairness}
\newacronym{rais}{RAIS}{random-assignment-to-idle-server}
\newacronym{ctmc}{CTMC}{continuous-time Markov chain}
\newacronym{fcfs}{FCFS}{first-come-first-served}
\newacronym{jiq}{JIQ}{join-idle-queue}
\newacronym{iid}{i.i.d.}{independent and identically distributed}
\newacronym{oi}{OI}{order-independent}
\newacronym{pands}{P\&S}{pass-and-swap}
\newacronym{poset}{poset}{partially-ordered set}
\newacronym{ps}{PS}{processor sharing}
\newacronym{sbqs}{SBQS}{skill-based queueing systems}

\newcommand{\x}{$\times$}

\newcommand\bN{\mathbb{N}}

\newcommand\cA{\mathcal{A}}
\newcommand\cC{\mathcal{C}}
\newcommand\cD{\mathcal{D}}
\newcommand\cE{\mathcal{E}}

\newcommand\cN{\mathcal{N}}

\newcommand\cS{\mathcal{S}}
\newcommand\cT{\mathcal{T}}
\newcommand\cU{\mathcal{U}}
\newcommand\cV{\mathcal{V}}
\newcommand\cW{\mathcal{W}}
\newcommand\cX{\mathcal{X}}

\newcommand\one{{\textsc{a}}}
\newcommand\two{{\textsc{b}}}
\newcommand\tq{{\textsc{q}}}

\usepackage{bbm}
\newcommand\ind{1}

\newcommand\card{\textrm{card}}
\newcommand\support{\textrm{supp}}
\newcommand\dep{\textrm{dep}}
\newcommand\cls{\textsc{cls}}
\newcommand\stt{\textsc{stt}}

\newcommand\oi{{\textsc{\textmd{oi}}}}
\newcommand\pands{{\textsc{\textmd{p}}\scalebox{0.6}{\&}\textsc{\textmd{s}}}}
\newcommand\whittle{{\textsc{\textmd{w}}}}

\newcommand{\spacepw}{\Sigma^{\pands-\whittle}}
\newcommand{\spacepp}{\Sigma^{\pands-\pands}}

\newcommand{\pio}{\pi^\oi}
\newcommand{\pip}{\pi^\pands}
\newcommand{\piw}{\pi^\whittle}
\newcommand{\pipp}{\pi^{\pands-\pands}}
\newcommand{\piww}{\pi^{\whittle-\whittle}}
\newcommand{\pipw}{\pi^{\pands-\whittle}}

\newcommand{\Ao}{K^\oi}
\newcommand{\Ap}{K^\pands}
\newcommand{\Aw}{K^\whittle}
\newcommand{\App}{K^{\pands-\pands}}
\newcommand{\Aww}{K^{\whittle-\whittle}}
\newcommand{\Apw}{K^{\pands-\whittle}}

\newcommand\sbqs{{\textsc{sbqs}}}
\newcommand\M{{\textsc{m}}}
\newcommand\swapping{{\textsc{s}}}

\newcommand\alis{{\textsc{sbqs\scalebox{0.75}{1}}}}
\newcommand\spacealis{\Sigma^\alis}
\newcommand\pialis{{\pi^\alis}}
\newcommand\Aalis{{K^\alis}}
\newcommand\Balis{{L^\alis}}

\newcommand\rais{{\textsc{sbqs\scalebox{0.75}{2}}}}
\newcommand\spacerais{\Sigma^\rais}
\newcommand\pirais{\pi^\rais}
\newcommand\Arais{{K^{\rais}}}
\newcommand\Brais{{L^{\rais}}}

\newcommand{\fcfsalis}{{\textsc{sbqs\scalebox{0.75}{3}}}}
\newcommand{\Afcfsalis}{{K^\fcfsalis}}
\newcommand{\pifcfsalis}{{\pi^{\fcfsalis}}}

\newcommand{\fcfsrais}{{\textsc{sbqs\scalebox{0.75}{4}}}}

\newcommand{\meso}{\textsc{meso}}
\newcommand\Ameso{{K^\meso}}
\newcommand\pimeso{{\pi^\meso}}
\newcommand\spacemeso{{\Sigma^\meso}}
\newcommand\res{\textsc{res}}

\usepackage{tikz}
\usetikzlibrary{calc, shapes}
\usetikzlibrary{decorations.pathreplacing}  % curly braces
\usetikzlibrary{shapes.misc, positioning}
\usetikzlibrary{fit}
\usetikzlibrary{patterns}
\usetikzlibrary {arrows.meta}
\tikzset{
	every node/.style={align=center},
	order/.style={->, black},
	type/.style={
		rectangle,
		draw=black,
		minimum width=20,
		minimum height=20,
	},
	server/.style={
		circle,
		draw=black,
		minimum width=23,
		minimum height=23,
	},
	token/.style={
		regular polygon,
		regular polygon sides=8,
		draw=black!70,
		line width=0.35pt,
		minimum width=22pt,
		minimum height=22pt,
		inner sep=1pt,
	},
	u1 token/.style={token,fill=blue!55},
	u2 token/.style={token,fill=orange!75},
	u3 token/.style={token,fill=green!55},
}

\begin{document}

\maketitle

\begin{abstract}
	This paper establishes a unified framework for analyzing skill-based queueing systems (SBQSs) by connecting pass-and-swap (P\&S) queues and Whittle networks, two key classes of product-form queueing models. We demonstrate their equivalence under specific conditions, enabling the analysis of complex systems through simpler, well-understood components. More precisely, our contributions are threefold: (i) Following Comte and Dorsman (2021), we propose a closed tandem network representation of SBQSs, where P\&S queues and Whittle networks serve as building blocks, allowing us to derive product-form stationary distributions for a wide range of systems. Furthermore, we prove a form of equivalence between P\&S queues and Whittle networks. (ii) We provide explicit results for load-balancing policies, including (a) a proof of equivalence between assign-to-the-longest-idle-server (ALIS) and randomly-assign-to-idle-server (RAIS), and between FCFS-ALIS and FCFS-RAIS, and (b) the first closed-form expression for RAIS routing probabilities. (iii) Lastly, we highlight generalizations to state-dependent arrival rates, multi-stage waiting mechanisms, and priority-based scheduling, showcasing the framework’s broad applicability. This work provides a general, flexible, and computationally tractable approach to analyzing SBQSs, with implications for performance evaluation in computer systems, telecommunications, and service operations.%
\end{abstract}

\section{Introduction}

In the study of queueing systems, the derivation of the stationary distribution of the system state is frequently a key analytical goal. The existence of a closed-form expression for the stationary distribution often allows for the derivation of performance metrics of interest such as the mean number of customers in the system, mean response time, or even the full distributions of these quantities. Furthermore, the stationary distribution of the system state is a valuable performance metric in its own right, as it can yield insight about the system's behavior and about the relationship between systems that may not appear to be closely connected at first glance. 

Unfortunately, for many systems of practical interest, derivation of the stationary distribution is not straightforward. Consequently, analysis often proceeds via highly intricate proofs that are tailored to a specific application and not easily generalized or extended to other contexts, even when the underlying systems are closely related. The importance of deriving the stationary distribution, coupled with the frequent challenge in doing so, motivates the development of general unifying frameworks that allow researchers to identify whether an application of interest can be studied using an existing framework, rather than via a bespoke approach tailored to the particular setting.

One important set of systems that warrant such a unifying framework are those systems that admit a product-form stationary distribution. In the context of this paper, by ``product-form'' we mean informally that, up to a normalizing constant, the stationary probabilities are a product of factors, with one factor corresponding to each customer in the system; each factor is straightforward to compute from the customer's class, its position in the queue, other customers present in the system, and the model primitives (e.g., the service rates).
This structure is not predicated on a single state descriptor. Indeed, in this paper we will see several different state descriptors, all of which can yield a product-form stationary distribution. Such product forms arise in a wide range of applications, from the very simple (e.g., M/M/k) to the complex (e.g., nonbipartite matching systems). In the past 15 years, there has been an abundance of literature analyzing systems that give rise to product-form stationary distributions, with a corresponding proliferation of notation and terminology. Of particular interest in this paper is the literature on \emph{\gls{sbqs}}, wherein a bipartite graph structure defines compatibility constraints between customer types and servers; many such systems have been shown to have a product-form stationary distribution. In addition to the value inherent to any closed-form stationary distribution, product forms have been instrumental in, for example, developing heavy-traffic analysis~\cite{CBV24} and reinforcement learning algorithms~\cite{CM26}.

Several general models have emerged in the literature that unify some of the existing analyses and, at the same time, expand the space of known product-form systems by offering increasingly broad sufficient conditions for the existence of a product-form stationary distribution. The seminal work of Krzesinski~\cite{K11} introduced the \gls{oi} queue, proving that the stationary distribution has a product form if the service process satisfies particular conditions. Informally, the \gls{oi} conditions state that the service rate allocated to a customer can depend only on that customer's class and on the number of customers of each class present in the system with earlier arrival times (but not on their order, hence ``order-independent''). Many applications of practical interest with the \gls{fcfs} service discipline can be modeled as \gls{oi} systems, including the multiserver center with concurrent classes of customers~\cite{CK90} and its generalization with hierarchical concurrency constraints~\cite{KS92}; the redundancy cancel-on-complete system~\cite{G15,CBV24,BC17}  and the equivalent collaborative service model~\cite{GR20,AKRW18}; and various stochastic matching models~\cite{AKRW18,CKW09,AW12a}.
However, one can readily observe that the \gls{oi} conditions do not encompass all \gls{fcfs} product-form models: for example, while the classical M/M/k system with homogeneous service rates satisfies the \gls{oi} conditions, the M/M/k with heterogeneous service rates does not.

The more general Token-Based Central Queue framework, proposed by Ayesta et al.~\cite{ABDV21}, does encompass the M/M/k system with heterogeneous rates under the \gls{fcfs} service discipline. The Token-Based Central Queue framework generalizes the \gls{oi} system by introducing a layer of ``tokens'' in between customers and servers; first, the tokens are allocated among customers, and then service is allocated among tokens. While the service process must still be order-independent with respect to the tokens, it may no longer be order-independent from the perspective of the customers. In addition to the M/M/k with heterogeneous service rates, other systems that can be modeled using the Token-Based Central Queue framework but \emph{not} the \gls{oi} framework include the redundancy cancel-on-start system~\cite{ABV18} and the equivalent noncollaborative service model~\cite{VAW12,AW14}, and a system with both dedicated and flexible customers~\cite{ABDV21}.
Still more broadly, the \gls{pands} queue, introduced by Comte and Dorsman~\cite{CD21}, further generalizes the Token-Based Central Queue by allowing the service completion of one customer to result in the departure of a different customer. The \gls{pands} framework can be used to model still additional queueing systems, including a hierarchical load balancing mechanism~\cite{CD21}, and will play a key role in the present paper.

Concurrently to the above stream of literature, a second line of work has focused on identifying product-form systems that can be described as Whittle networks~\cite{S99}. Whittle networks can be seen as a generalization of Jackson networks~\cite{J57} wherein the service rate at each queue can depend on the complete network state. Each queue's service rate is typically split among customers in a \gls{ps} manner, thus leading to insensitivity properties~\cite{B02}, though any other work-conserving non-anticipating policy leads to the same stationary distribution under the exponential-service-time assumption. The allocation of capacity among queues must satisfy a particular balance condition, which, informally, states that the product of the rates of two consecutive departures must be independent of the order in which those departures occur. Under this assumption, the product-form nature of the stationary distribution follows from classical reversibility arguments~\cite[Theorem~1.15]{S99}. The extension of Whittle networks to state-dependent arrival rates (again, satisfying a balance condition) studied in~\cite{BJP04,JM10,JP18}, will be particularly relevant to our paper.

While \gls{pands} queues and Whittle networks are quite general, it is worth noting that neither category fully encompasses the space of (known) product-form systems. Both models are part of the broader family of product-form models studied through the lens of reversibility (e.g., time-reversibility, quasi-reversibility) and partial balance, following a long tradition in queueing theory~\cite{kelly}. Note however that even reversibility does not explain all existing product-form systems. For example, the closed multiserver job system admits a product-form stationary distribution~\cite{GHS23}, but is neither a \gls{pands} queue nor a Whittle network, and also does not seem to satisfy any reversibility condition.
It remains an open problem to identify a fully general set of necessary and sufficient conditions for a system to admit a product-form stationary distribution.

Broadly, the goal of this paper is to identify and prove relationships between known product-form queueing systems that intuitively seem related, but for which the relationship has not previously been formally categorized.
Consistent with many of the results in the literature that we seek to connect, we focus exclusively on systems with Poisson arrivals and exponential services. We consider both loss systems and systems with a bounded queue size. Our major contributions are as follows:
\begin{itemize}
	\item We \textbf{introduce a collection of homogeneous notation and terminology} (Sections~\ref{sec:sbqs} and~\ref{sec:notation}) that can be used to describe a broad range of systems that have previously been studied in the literature using idiosyncratic model-specific notation. In Appendix~\ref{app:primer}, we provide the reader with a detailed review of \gls{pands} queues and Whittle networks using our notation. 
	\item We \textbf{propose a unified framework for the exact performance analysis} of a wide range of, using \gls{pands} queues and Whittle networks as building blocks (Sections~\ref{sec:pp}-\ref{sec:pw}).
	In general, \gls{pands} queues are used
	to model sequential or deterministic scheduling and load-balancing schemes,
	while Whittle networks are used to model parallel or randomized systems and algorithms. Our framework allows us to identify a product-form stationary distribution for any system that can be interpreted as a closed network of extended Whittle networks and/or \gls{pands} queues.
	\item We \textbf{prove a form of equivalence between
		\gls{pands} queues and Whittle networks}, thereby identifying an important connection between two product-form models that previously have been studied separately in the literature (Section~\ref{eq:pp-ww-pw-equivalence}). 
	To derive this result, we also extend the definition of Whittle networks to allow some customer types to receive a service rate of zero, whereas in classical Whittle networks all customer types receive a strictly positive service rate.
	\item We \textbf{leverage our unified framework to explicitly connect results} that previously have been siloed based on the particular characteristics of the systems under consideration (Sections~\ref{sec:alis-rais}-\ref{sec:fa-fr}). 
	In particular, we use our framework to show an equivalence between three distinct research tracks, each focusing on a different algorithm: \gls{alis}~\cite{AW12,AW14}, \gls{rais}~\cite{AHW10,VAW12}, and insensitive load balancing~\cite{BJP04,JM10,JP18}.
	\item We \textbf{derive an explicit form for the \gls{rais} routing probabilities}, which specify, for \gls{rais} load balancing, the probabilities with which customers of each given class are routed to each of their compatible servers (Section~\ref{sec:alis-rais-equivalence}, Theorem~\ref{prop:rais-equivalence-alis}). Previous results~\cite{VAW12} have given only an algorithmic approach to deriving these probabilities, and not a closed-form expression.
	\item We \textbf{identify several extensions of existing queueing systems that preserve their product-form nature}. Some of these extensions have not been captured by earlier works and are now directly covered by our framework based on \gls{pands} queues and Whittle networks (Section~\ref{sec:extensions}). 
\end{itemize}

\begin{remark}
	In this paper we focus only on no-queue and finite-queue systems; we do not consider infinite-queue systems that have an unbounded buffer size. This restriction is necessary given that a key component of our approach involves reinterpreting the system of interest as a closed network; reframing a system with an unbounded buffer in this way would require an infinite number of tokens in the corresponding closed network. We note that we can consider closed networks with an arbitrarily large finite number of tokens, which is likely a suitable approximation for a system with an unbounded buffer. Furthermore, we believe that some of our results, and the derivations thereof, will provide a useful stepping stone towards the analysis of systems with unbounded buffers. See the related discussion at the end of \Cref{sec:extensions}.
\end{remark}

\begin{remark}
	While some of our results may seem fairly predictable \emph{a posteriori}, in some cases the proofs were not at all straightforward. We believe that  formalizing these proofs will be useful for future extensions, and thus the proofs represent a meaningful contribution in their own right.
\end{remark}

\glsreset{sbqs}

\section{Skill-based queueing systems (SBQSs)}
\label{sec:sbqs}

Many product-form systems previously introduced in the literature fall into the category of \emph{\gls{sbqs}}, which we will return to throughout the paper to provide motivating examples.
\glspl{sbqs} are a versatile class of multi-type multi-server queueing systems where compatibility constraints between job\footnote{We will use the term ``job'' to refer to an entity that receives service specifically in a \gls{sbqs}, and the term ``customer'' to refer to entities in any abstract queueing model. As we will later see, ``customers'' (also called ``tokens'') in the abstract model may represent either jobs or servers (or even tokens) in the \gls{sbqs}, depending on the application.} types and servers are
described by a bipartite graph. In this graph, job types and servers are represented by nodes; an edge exists between the nodes corresponding to job type $t_i$ and server $s_j$ if type-$t_i$ jobs can be processed by server $s_j$. 
These constraints capture the notion that each server has a particular set of ``skills'' that renders it able to process only a subset of the jobs. 
\Glspl{sbqs}
appear in many applications,
including, for example, call centers~\cite{KM02}, wireless networks~\cite{MDP22},
ride-sharing systems~\cite{OW20}, and organ donation~\cite{DMN21}.

In the following formal definition, we introduce the notation that we will use to describe SBQSs throughout the paper.

\addtocounter{system}{-1}
\begin{system}[Generic system] \label{sys:skill-based}
	Consider a queueing system
	with a set $\cT = \{t_1, t_2, \ldots, t_m\}$ of job types
	and a set $\cS = \{s_1, s_2, \ldots, s_n\}$ of servers.
	For each $t_k \in \cT$, type-$t_k$ jobs arrive
	as a Poisson process with rate $\lambda_{t_k} > 0$.
	For each $s_i \in \cS$, the service rate of server~$s_i$ is $\mu_{s_i}$.
	If a job is simultaneously in service on a set $\cS' \subseteq \cS$ of servers, its service time is exponentially distributed with rate $\sum_{s_i \in \cS'} \mu_{s_i}$.
	The compatibility constraints between job types and servers
	are described by a bipartite graph
	$G^\sbqs = (\cT, \cS, \cE^\sbqs)$ %$G = (\cT, \cS, \cE)$,
	where $\cT$ and $\cS$ are the two parts of the graph and $\cE^\sbqs$ is the set of edges; for job type $t_k \in \cT$ and server $s_i \in \cS$, the edge $\{t_k, s_i\} \in \cE^\sbqs$ means that type-$t_k$ jobs can be processed by server~$s_i$.
	For each $t_k \in \cT$, we let $\cN^{G^\sbqs}_{t_k} \subseteq \cS$ denote the set of neighbors of~$t_k$, namely, the set of servers that can process type-$t_k$ jobs. Similarly, for each $s_i \in \cS$, we let $\cN^{G^\sbqs}_{s_i}$ denote the set of neighbors of $s_i$, namely, the set of job types that can be processed by server~$s_i$. We assume that $G^\sbqs$ has no isolated node: $\cN^{G^\sbqs}_{t_k} \neq \emptyset$ for each $t_k \in \cT$ and
	$\cN^{G^\sbqs}_{s_i} \neq \emptyset$ for each $s_i \in \cS$.
	
	As a running example throughout the paper,
	we will consider the toy \gls{sbqs} called the M-system, 
	depicted in \Cref{fig:skill-based}.
	This system has a set $\cT = \{t_1, t_2\}$ of job types,
	a set $\cS = \{s_1, s_2, s_3\}$ of servers,
	and compatibility graph
	$G^\M = (\cT, \cS, \cE^\M)$ with
	$\cE^\M = \{ \{t_1, s_1\}, \{t_1, s_2\}, \{t_2, s_2\}, \{t_2, s_3\} \}$.\hfill $\triangleleft$
	
	\begin{figure}[htb]
		\centering
		\begin{tikzpicture}[xscale=1.4, yscale=1.4]
			\node[type, fill=yellow!75] (t1) at (1, 0) {$t_1$};
			\node[type, fill=red!55] (t2) at (2, 0) {$t_2$};
			
			\node[server, fill=blue!55] (s1) at (1 - 0.5, -1) {$s_1$};
			\node[server, fill=orange!75] (s2) at (2 - 0.5, -1) {$s_2$};
			\node[server, fill=green!55] (s3) at (3 - 0.5, -1) {$s_3$};
			
			\foreach \i/\k in {1/1, 1/2, 2/2, 2/3} \draw[-] (t\i) -- (s\k);
			\node[anchor=west, xshift=3] at (t2-|s3.east) {Job types};
			\node[anchor=west, xshift=3] at (s3.east) {Servers};
		\end{tikzpicture}
		\caption{A toy \gls{sbqs} called the M-system}
		\label{fig:skill-based}
	\end{figure}
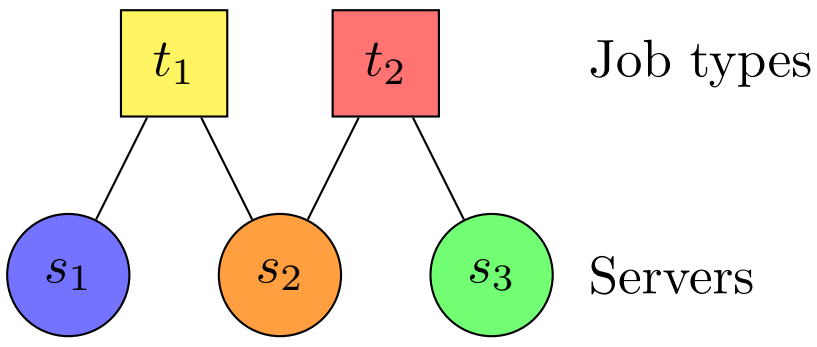
\end{system}

We next formalize four motivating examples that we will refer to throughout the remainder of the paper. All four adhere to the broad description of \gls{sbqs}~\ref{sys:skill-based}, but differ in their details. In particular, for each system we will specify (1) whether there is \emph{no queue} (NQ) or a \emph{finite queue} (FQ) for waiting jobs, (2) the scheduling rule, and (3) the load-balancing scheme. In this paper, all of the examples we discuss will employ \gls{fcfs} scheduling; in systems with no queue, the scheduling rule is immaterial and hence will be denoted by $\emptyset$.

We consider two load-balancing schemes in our example systems: \gls{alis} and \gls{rais}. Under \gls{alis}, each arriving type-$t_k$ job is routed to the idle server in $\cN^{G^\sbqs}_{t_k}$ that became idle first, if any; this is the load-balancing analogue of \gls{fcfs} scheduling. The ALIS mechanism was shown to yield a product-form stationary distribution in
no-queue systems~\cite{AW12}, infinite-queue systems~\cite{AW14,AKRW18}, and finite-queue systems~\cite{CD21}.

Under \gls{rais}, each arriving type-$t_k$ job is routed to an idle server $s_i \in \cN^{G^\sbqs}_{t_k}$, if there are any such servers, chosen at random according to specific state-dependent routing probabilities $p_{t_k, s_i}$\footnote{The load-balancing scheme that employs these particular probabilities has two names, depending on the context: it is called Random-Assignment-to-Idle-Server (RAIS) in \cite{AHW10,VAW12} and insensitive load balancing in \cite{BJP04,JM10,JP18}; the latter name acknowledges that performance under this scheme is insensitive to the service time distribution in some parallel
	systems (see \Cref{sec:properties} for more details on ``parallel''). In the remainder, we will consistently use RAIS to refer to this load-balancing scheme.}. Importantly, a product-form stationary distribution exists only for certain choices of $p_{t_k, s_i}$~\cite{AHW10,VAW12}.
The routing probabilities are selected to satisfy a balance condition that, as we will see later, matches the balance condition found in Whittle networks and is sufficient to obtain a product-form stationary distribution;
unfortunately, these routing probabilities are not straightforward to derive. Adan et al.~\cite{AHW10} show that the routing probabilities are the solution to a specific network flow problem; their result gives an algorithmic approach to finding the routing probabilities, but not an explicit solution.
In this paper, we derive for the first time
a closed-form expression for the RAIS routing probabilities $p_{t_k, s_i}$ (Equation~\eqref{eq:rais-p_tk_ui} in Section~\ref{sec:alis-rais-equivalence}).

We are now ready to define our four example systems.

\begin{system}[\textsc{nq}-{\small $\emptyset$}-\textsc{alis}~\cite{AW12}] \label{sys:alis}
	Each arriving type-$t_k$ job is routed to the idle server in $\cN^{G^\sbqs}_{t_k}$ that became idle first, if any, otherwise the job is rejected and permanently lost.\hfill$\triangleleft$
\end{system}

\begin{system}[\textsc{nq}-{\small $\emptyset$}-\textsc{rais}~\cite{AHW10}]
	\label{sys:rais}
	Each arriving type-$t_k$ job is routed to an idle server in $\cN^{G^\sbqs}_{t_k}$ chosen at random according to routing probabilities $p_{t_k, s_i}$.
	If there are no idle compatible servers, the job is rejected and permanently lost.\hfill$\triangleleft$
\end{system}

\begin{system}[\textsc{fq}-\textsc{fcfs}-\textsc{alis}~\cite{AW14}] \label{sys:fcfs-alis}
	Each arriving type-$t_k$ job is routed to the idle server in $\cN^{G^\sbqs}_{t_k}$ that became idle first, if any.
	The system permits a finite queue with at most $h=(h_{t_1},h_{t_2},\dots,h_{t_m}) \in \bN_*^m$ waiting jobs of each type.
	Thus, if there are no idle compatible servers and there are fewer than $h_{t_k}$ type-$t_k$ jobs waiting, then the incoming type-$t_k$ job is added to the queue as a waiting type-$t_k$ job; otherwise this job is lost permanently.
	If a server becomes idle and finds several compatible jobs waiting, it begins processing the compatible job that has been waiting the longest (i.e., \gls{fcfs}).
	\cite{AW14} introduced IQ-\gls{fcfs}--\gls{alis} and derived its stationary distribution.
	\hfill$\triangleleft$
\end{system}

\begin{system}[\textsc{fq}-\textsc{fcfs}-\textsc{rais}~\cite{VAW12}] \label{sys:fcfs-rais}
	Each arriving type-$t_k$ job is routed to an idle server in $\cN^{G^\sbqs}_{t_k}$ chosen at random according to routing probabilities $p_{t_k, s_i}$, if there are any such servers.
	The system permits a finite queue with at most $h=(h_{t_1},h_{t_2},\dots,h_{t_m}) \in \bN_*^m$ waiting jobs of each type.
	Thus, if there are no idle compatible servers and there are fewer than $h_{t_k}$ type-$t_k$ jobs waiting, then the incoming type-$t_k$ job is added to the queue as a waiting type-$t_k$ job; otherwise this job is lost permanently.
	If a server becomes idle and finds several compatible jobs waiting, it begins processing the compatible job that has been waiting the longest (i.e., \gls{fcfs}).
	\cite{VAW12} introduced the IQ-\gls{fcfs}--\gls{rais} system and derived its stationary distribution.
	\hfill$\triangleleft$
\end{system}

\subsection{Reframing as a closed network} \label{sec:closed-interpretation}

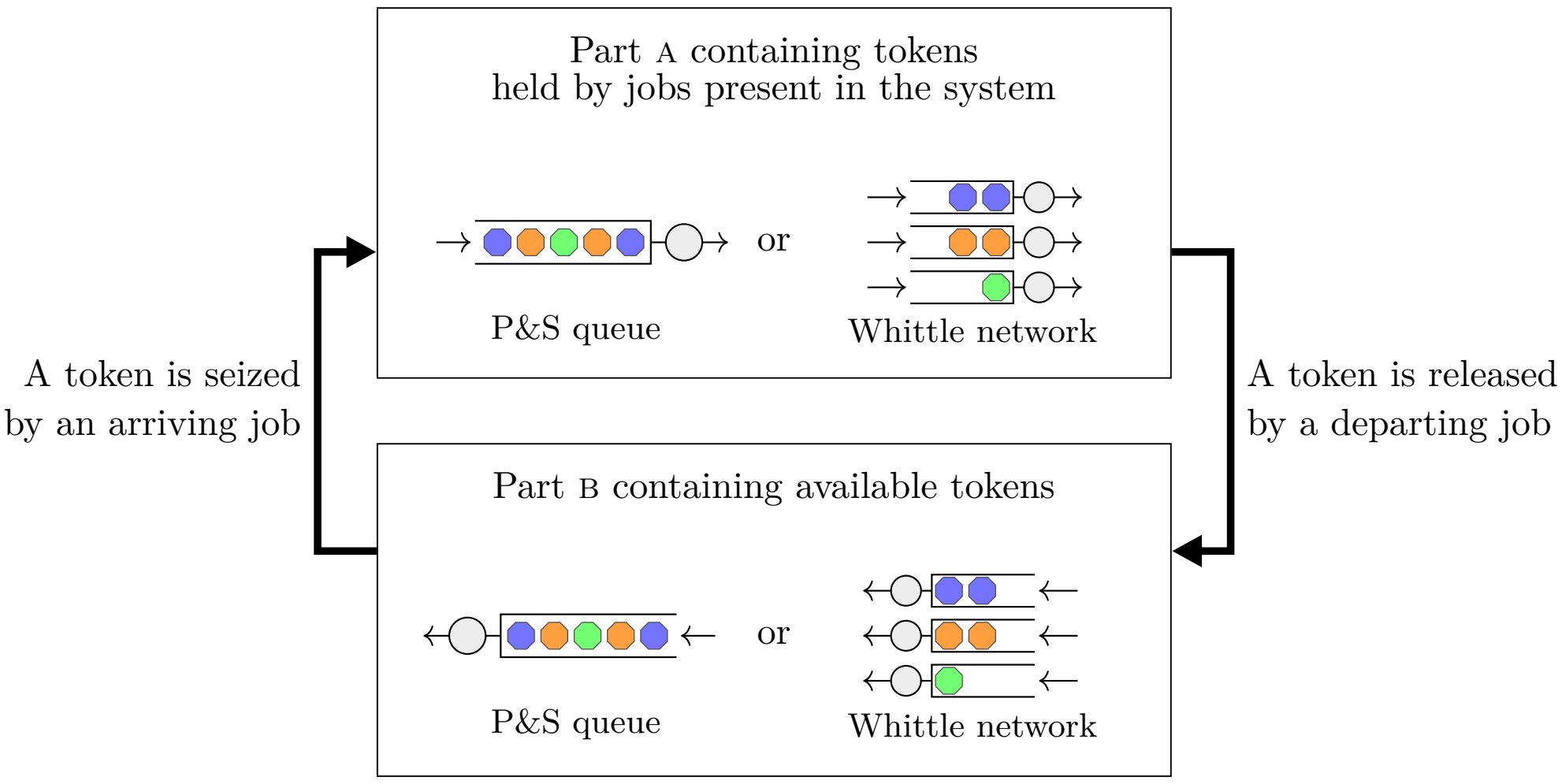
\begin{figure}[t]
	\centering
	\scalebox{0.9}{%
		\begin{tikzpicture}[
			font=\linespread{1}\selectfont,
			every node/.style={align=center},
			part box/.style={
				draw, minimum width=7.4cm, inner sep=0pt
			},
			part one/.style={part box, minimum height=3.45cm},
			part two/.style={part box, minimum height=3.10cm},
			model label/.style={font=\small, inner sep=1pt},
			server/.style={circle, draw, fill=black!7, line width=0.45pt,
				minimum size=0.34cm, inner sep=0pt},
			job/.style={regular polygon,regular polygon sides=8, draw=black!70, line width=0.27pt, minimum width=0.27cm, minimum height=0.16cm, inner sep=0pt},
			job1/.style={job, fill=blue!55},
			job2/.style={job, fill=orange!75},
			job3/.style={job, fill=green!55},
			pics/ps queue/.style={code={
					\draw[line width=0.45pt]
					(-0.94,0.20) -- (0.70,0.20)
					-- (0.70,-0.20) -- (-0.94,-0.20);
					\draw[->, line width=0.45pt] (-1.30,0) -- (-0.98,0);
					\draw[line width=0.45pt] (0.70,0) -- (0.84,0);
					\node[server] at (1.01,0) {};
					\draw[->, line width=0.45pt] (1.18,0) -- (1.42,0);
					\foreach \x/\jobstyle in {%-
						-0.73/job1,-0.42/job2,-0.11/job3,%
						0.20/job2,0.51/job1%
					}{
						\node[\jobstyle] at (\x,0) {};
					}
			}},
			pics/whittle network/.style={code={
					\foreach \y/\jobstyle/\numjobs in {%-
						0.42/job1/2,0/job2/2,-0.42/job3/1%
					}{
						\begin{scope}[shift={(0,\y)}]
							\draw[line width=0.45pt]
							(-0.58,0.15) -- (0.38,0.15)
							-- (0.38,-0.15) -- (-0.58,-0.15);
							\draw[->, line width=0.45pt]
							(-0.98,0) -- (-0.62,0);
							\draw[line width=0.45pt] (0.38,0) -- (0.48,0);
							\node[server, minimum size=0.28cm]
							at (0.62,0) {};
							\draw[->, line width=0.45pt]
							(0.76,0) -- (1.02,0);
							\foreach \i in {1,...,\numjobs}{
								\node[\jobstyle]
								at ({0.22-0.31*(\i-1)},0) {};
							}
						\end{scope}
					}
			}}
			]
			\node[part one] (one) {};
			\node[part two, anchor=north] (two)
			at ($(one.south)-(0,0.6)$) {};
			
			\node[anchor=north, inner sep=0pt]
			at ($(one.north)-(0,0.26)$)
			{Part $\one$ containing tokens \\[-3pt]
				held by jobs present in the system};
			\node[anchor=north, inner sep=0pt]
			at ($(two.north)-(0,0.26)$)
			{Part $\two$ containing available tokens};
			
			% Part A: jobs move from left to right.
			\pic at ($(one.center)+(-1.85,-0.46)$) {ps queue};
			\node at ($(one.center)+(0,-0.46)$) {or};
			\pic at ($(one.center)+(1.85,-0.46)$) {whittle network};
			\node[model label]
			at ($(one.center)+(-1.85,-1.28)$) {P\&S queue};
			\node[model label]
			at ($(one.center)+(1.85,-1.28)$) {Whittle network};
			
			% Part B: mirror both mini-figures so jobs move from right to left.
			\pic[xscale=-1] at ($(two.center)+(-1.85,-0.24)$) {ps queue};
			\node at ($(two.center)+(0,-0.24)$) {or};
			\pic[xscale=-1] at ($(two.center)+(1.85,-0.24)$) {whittle network};
			\node[model label]
			at ($(two.center)+(-1.85,-1.07)$) {P\&S queue};
			\node[model label]
			at ($(two.center)+(1.85,-1.07)$) {Whittle network};
			
			% Rectangular tandem arrows, matching the style of Fig. alis-example.
			\coordinate (releaseTop) at ($(one.east)+(0,-0.55)$);
			\coordinate (releaseBottom) at ($(two.east)+(0,0.55)$);
			\coordinate (releaseOuterTop) at ($(releaseTop)+(0.55,0)$);
			\coordinate (releaseOuterBottom) at ($(releaseBottom)+(0.55,0)$);
			\draw[line width=2pt, arrows={-Stealth[inset=0pt, width=8pt, length=8pt]}]
			(releaseTop) -- (releaseOuterTop)
			-- node[midway, right, align=left]
			{A token is released \\ by a departing job}
			(releaseOuterBottom) -- (releaseBottom);
			
			\coordinate (seizeBottom) at ($(two.west)+(0,0.55)$);
			\coordinate (seizeTop) at ($(one.west)+(0,-0.55)$);
			\coordinate (seizeOuterBottom) at ($(seizeBottom)+(-0.55,0)$);
			\coordinate (seizeOuterTop) at ($(seizeTop)+(-0.55,0)$);
			\draw[line width=2pt, arrows={-Stealth[inset=0pt, width=8pt, length=8pt]}]
			(seizeBottom) -- (seizeOuterBottom)
			-- node[midway, left, align=right]
			{A token is seized \\ by an arriving job}
			(seizeOuterTop) -- (seizeTop);
		\end{tikzpicture}%
	}
	\caption{High-level description of the closed queueing network}
	\label{fig:structure}
\end{figure}

In this paper, an \gls{sbqs} is described by a two-part closed network; this approach has been employed previously in the literature, e.g.,~\cite{CD21,XAGR25}.
The network, shown in \Cref{fig:structure},
has parts denoted by~$\one$ and~$\two$.
Part~$\one$ captures the queue (if there is one) and service process of the corresponding \gls{sbqs}, and part~$\two$ captures the arrival process.
In particular, customers in the closed network represent tokens that can be either held by jobs present in the \gls{sbqs} (in which case they are in part~$\one$) or available (in which case they are in part~$\two$).
When a job arrives to the \gls{sbqs} and either enters service or joins the queue, a token moves from part~$\two$ to part~$\one$ in the corresponding closed network. 
Similarly, when a job completes service and departs from the \gls{sbqs}, a token moves from part~$\one$ to part~$\two$ in the corresponding closed system.
In other words, service completions of tokens in part~$\one$
correspond to job completions in the \gls{sbqs},
while service completions in part~$\two$
correspond to job arrivals in the \gls{sbqs}.
When the \gls{sbqs} is empty, all tokens are in part~$\two$ of the closed network.

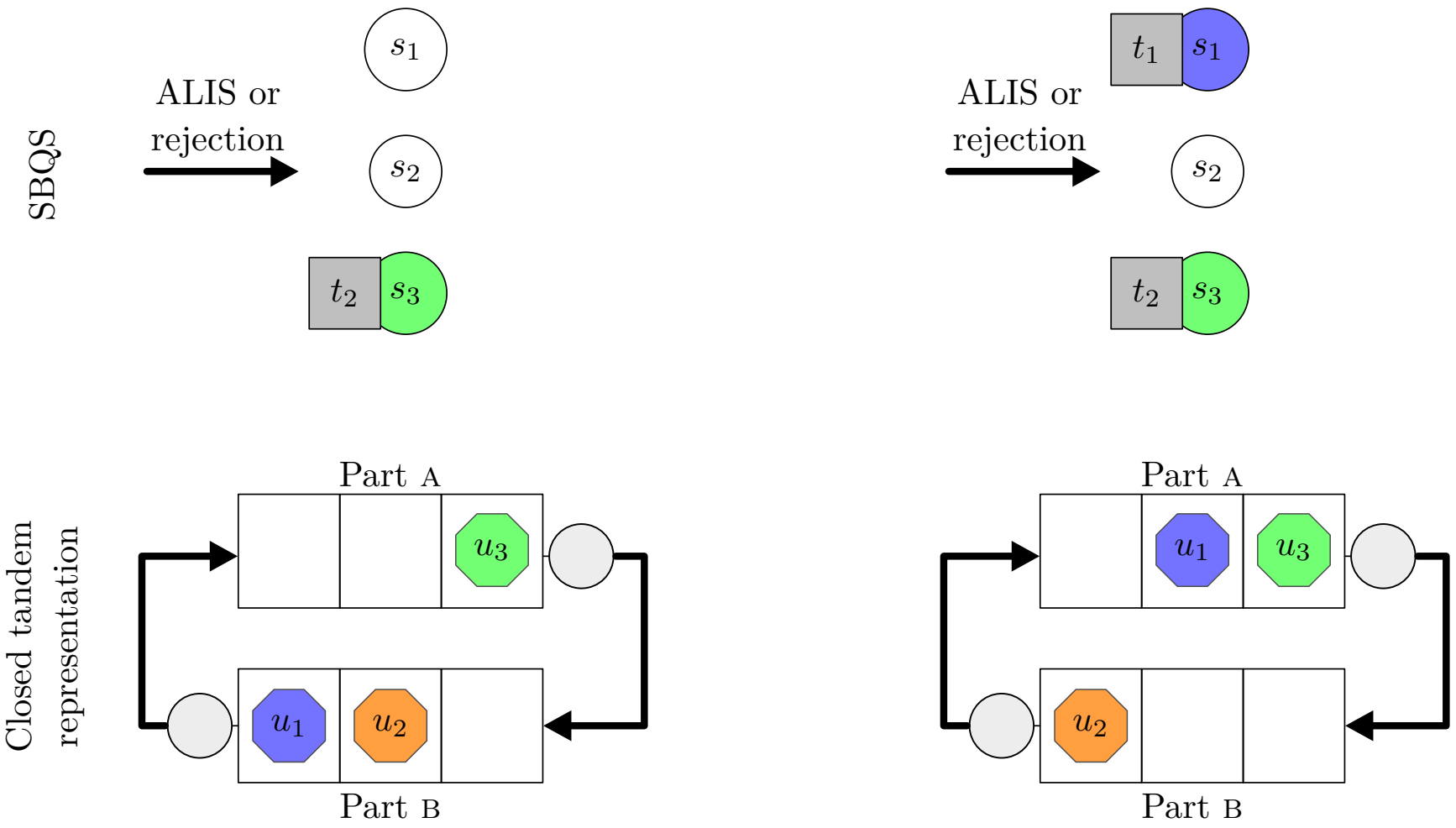
\begin{figure}
	\centering
	\scalebox{0.8}{%
		\begin{tikzpicture}[
			x=0.01cm,
			y=-0.01cm,
			line cap=round,
			line join=round,
			u1 token/.style={token,fill=blue!55},
			u2 token/.style={token,fill=orange!75},
			u3 token/.style={token,fill=green!55},
			tandem server/.style={circle,draw,fill=black!7,line width=0.45pt,minimum size=18pt,inner sep=0pt},
			]
			% More compact canvas: Parts A and B of each closed tandem are closer together.
			\path[use as bounding box] (0,0) rectangle (1500,835);
			\fill[white] (0,0) rectangle (1500,835);
			
			\node[rotate=90] at (100,170) {SBQS};
			\node[rotate=90,align=center] at (100,625) {Closed tandem \\ representation};
			
			% First SBQS
			\node[circle,draw, minimum width=23, minimum height=23] at (455,47) {$s_1$};
			\node[circle,draw] at (455,167) {$s_2$};
			\node[circle,fill=green!55,draw=black,minimum width=23,minimum height=23] at (455,287) {$s_3$};
			\node[type,fill=gray!50] at (395,287) {$t_2$};
			
			\draw[line width=2pt,arrows={-Stealth[inset=0pt,width=8pt,length=8pt]}] (200,167) -- (350,167);
			\node[align=center] at (270,115) {ALIS or \\ rejection};
			
			% Second SBQS
			\node[circle,fill=blue!55,draw=black,minimum width=23,minimum height=23] at (1245,47) {$s_1$};
			\node[type,fill=gray!50] at (1185,47) {$t_1$};
			\node[circle,draw] at (1245,167) {$s_2$};
			\node[circle,fill=green!55,draw=black,minimum width=23,minimum height=23] at (1245,287) {$s_3$};
			\node[type,fill=gray!50] at (1185,287) {$t_2$};
			
			\draw[line width=2pt,arrows={-Stealth[inset=0pt,width=8pt,length=8pt]}] (990,167) -- (1140,167);
			\node[align=center] at (1060,115) {ALIS or \\ rejection};
			
			% First tandem, Part A
			\node at (440,465) {Part $\one$};
			\foreach \x in {290,390,490} {
				\draw (\x,485) rectangle ++(100,112);
			}
			\node[u3 token] at (540,540) {$u_3$};
			
			% Server on the departure side of Part A.
			\draw (590,546) -- (596,546);
			\node[tandem server] at (628,546) {};
			
			% First tandem, Part B
			\node at (440,792) {Part $\two$};
			\foreach \x in {290,390,490} {
				\draw (\x,657) rectangle ++(100,112);
			}
			\node[u1 token] at (340,713) {$u_1$};
			\node[u2 token] at (440,713) {$u_2$};
			
			% Server on the departure side of Part B.
			\draw (290,713) -- (284,713);
			\node[tandem server] at (252,713) {};
			
			% Compact rectangular arrows around the first tandem.
			\draw[line width=2pt,arrows={-Stealth[inset=0pt,width=8pt,length=8pt]}]
			(662,546) -- (690,546) -- (690,713) -- (590,713);
			
			\draw[line width=2pt,arrows={-Stealth[inset=0pt,width=8pt,length=8pt]}]
			(218,713) -- (195,713) -- (195,546) -- (290,546);
			
			% Second tandem, Part A
			\node at (1230,465) {Part $\one$};
			\foreach \x in {1080,1180,1280} {
				\draw (\x,485) rectangle ++(100,112);
			}
			\node[u3 token] at (1330,540) {$u_3$};
			\node[u1 token] at (1230,540) {$u_1$};
			
			% Server on the departure side of Part A.
			\draw (1380,546) -- (1386,546);
			\node[tandem server] at (1418,546) {};
			
			% Second tandem, Part B
			\node at (1230,792) {Part $\two$};
			\foreach \x in {1080,1180,1280} {
				\draw (\x,657) rectangle ++(100,112);
			}
			\node[u2 token] at (1130,713) {$u_2$};
			
			% Server on the departure side of Part B.
			\draw (1080,713) -- (1074,713);
			\node[tandem server] at (1042,713) {};
			
			% Compact rectangular arrows around the second tandem.
			\draw[line width=2pt,arrows={-Stealth[inset=0pt,width=8pt,length=8pt]}]
			(1452,546) -- (1480,546) -- (1480,713) -- (1380,713);
			
			\draw[line width=2pt,arrows={-Stealth[inset=0pt,width=8pt,length=8pt]}]
			(1008,713) -- (985,713) -- (985,546) -- (1080,546);
			
		\end{tikzpicture}%
	}
	\caption{The \textsc{nq}-{\small $\emptyset$}-\textsc{alis} system (top) and the corresponding closed network (bottom). (a) Server $s_3$ is busy in the \textsc{nq}-{\small $\emptyset$}-\textsc{alis} system; in the corresponding closed system, token $u_3$ is claimed, while tokens $u_1$ and $u_2$ are available, with token $u_1$ having been available for longer. (b) A type-$t_1$ job arrives to the system; in the \textsc{nq}-{\small $\emptyset$}-\textsc{alis} system, it enters service on server $s_1$, and in the closed system it claims token $u_1$, which moves to part $\one$ of the system.}
	\label{fig:alis-example}
\end{figure}

\begin{example} \label{ex:alis-closed}
	Consider an \textsc{nq}-{\small $\emptyset$}-\textsc{alis} system with two job types, three servers, and a compatibility graph given by the M-system described in \Cref{sys:skill-based} and depicted in Figure~\ref{fig:skill-based}. Figure~\ref{fig:alis-example} illustrates how we reinterpret this system as a two-part closed network. There are three tokens in the system, $u_1,u_2,$ and $u_3$, where a job
	holds token $u_i$ when it is in service
	on server $s_i$, $i=1,2,3$. In Figure~\ref{fig:alis-example}(a), in the \textsc{nq}-{\small $\emptyset$}-\textsc{alis} system server $s_3$ is busy (with a type-$t_2$ job in service, as this is the only job type compatible with server $s_3$) and servers $s_1$ and $s_2$ are idle. In the corresponding closed system, token $u_3$ is in part~$\one$, indicating that the token is in use, while tokens $u_1$ and $u_2$ are in part~$\two$, indicating that they are available to be claimed by arriving jobs. Furthermore, their order in the queue in part~$\two$ shows that token $u_1$ has been available for longer than token $u_2$. Figure~\ref{fig:alis-example}(b) illustrates the same system after the arrival of a type-$t_1$ job. In the \textsc{nq}-{\small $\emptyset$}-\textsc{alis} system, this job enters service on server $s_1$, the compatible server that has been idle longer. In the corresponding closed system, token $u_1$ moves from part~$\two$ to part~$\one$.\hfill$\triangleleft$
\end{example}

In Example~\ref{ex:alis-closed}, the customers (tokens) in the closed system correspond to \emph{servers} rather than jobs in the \gls{sbqs}, contrary to what one might expect. The closed system corresponding to the \textsc{nq}-{\small $\emptyset$}-\textsc{rais} system has a similar structure. Meanwhile, both the \textsc{fq}-\textsc{fcfs}-\textsc{alis} and \textsc{fq}-\textsc{fcfs}-\textsc{rais}  systems require additional tokens to capture the fact that a finite number of jobs are permitted to wait in the queue. Thus, in these systems, some tokens correspond to servers that are either busy (when in part~$\one$) or idle (when in part~$\two$), while others correspond to jobs that are waiting in the queue (when in part~$\one$) or that can be admitted to the system upon an arrival (when in part~$\two$).

\subsection{Properties of skill-based queueing systems} \label{sec:properties}

\begin{figure}[htb]
	\scalebox{0.84}{%
		\begin{tikzpicture}[every node/.style={scale=0.94}]
			
			% Dimensions
			\def\W{16.5}
			\def\H{6.5}
			
			% White background
			\fill[white] (0,0) rectangle (\W,\H);
			
			% Transparent blue overlay on the left half
			\fill[
			blue,
			fill opacity=0.35
			]
			(0,0) rectangle ({\W/2},\H);
			
			% Yellow half-ellipse
			
			% Vertical height of ellipse
			\def\yellowheight{\H/(4/3)}
			
			% Horizontal radius
			\def\yellowradius{3.7}
			
			% Transparent yellow fill
			\path[
			fill=yellow,
			fill opacity=0.35
			] 
			({\W/2+\yellowradius},0) -- 
			({\W/2-\yellowradius},0) 
			[rounded corners=50pt] -- ({\W/2-\yellowradius},\H/1.3) 
			-- ({\W/2+\yellowradius},\H/1.3) 
			[sharp corners] -- cycle;
			
			% Dotted yellow outline
			\draw[
			yellow!80!orange,
			dashed,
			line width=4pt
			]
			({\W/2+\yellowradius},0) -- 
			({\W/2-\yellowradius},0) 
			[rounded corners=50pt] -- ({\W/2-\yellowradius},\H/1.3) 
			-- ({\W/2+\yellowradius},\H/1.3) 
			[sharp corners] -- cycle;
			
			% Red half-ellipse
			
			% Horizontal radius
			\def\redradius{4}
			
			% Transparent red fill
			\path[
			fill=red,
			fill opacity=0.2
			] 
			({\W/2+\redradius},\H) -- 
			({\W/2-\redradius},\H) 
			[rounded corners=50pt] -- ({\W/2-\redradius},\H/2.5) 
			-- ({\W/2+\redradius},\H/2.5) 
			[sharp corners] -- cycle;
			
			% Dotted red outline
			\draw[
			red!80,
			dotted,
			line width=4pt
			]
			({\W/2+\redradius},\H) -- 
			({\W/2-\redradius},\H) 
			[rounded corners=50pt] -- ({\W/2-\redradius},\H/2.5) 
			-- ({\W/2+\redradius},\H/2.5) 
			[sharp corners] -- cycle;
			
			% Horizontal radius
			\def\redradiuslarge{\W/(2.07)}
			
			% Transparent red fill
			\path[
			fill=red,
			fill opacity=0.2
			] 
			({\W/2+\redradiuslarge},\H) -- 
			({\W/2-\redradiuslarge},\H) 
			[rounded corners=50pt] -- ({\W/2-\redradiuslarge},\H/4.3) 
			-- ({\W/2+\redradiuslarge},\H/4.3) 
			[sharp corners] -- cycle;
			
			% Dotted red outline
			\draw[
			red!80,
			dotted,
			line width=4pt
			]
			({\W/2+\redradiuslarge},\H) -- 
			({\W/2-\redradiuslarge},\H) 
			[rounded corners=50pt] -- ({\W/2-\redradiuslarge},\H/4.3) 
			-- ({\W/2+\redradiuslarge},\H/4.3) 
			[sharp corners] -- cycle;
			
			% Outer rectangle
			\draw[
			black,
			line width=0.8pt
			]
			(0,0) rectangle (\W,\H);
			
			% References
			\footnotesize
			\node[align=left] at (2.1,0.7)
			{Adan et al.~\cite{AKRW18}};
			
			\node[align=left] at (6.1,0.7) {Visschers et al.~\cite{VAW12} \\ Ayesta et al.~\cite{ABDV21}};
			
			\node[align=left] at (2.4,3.5) {Comte \& Dorsman~\cite{CD21}, \textsection 5 \\ Dorsman \& Gardner~\cite{DG24}, \textsection 3,4,5};
			
			\node[align=left] at (6.5,3.8) {Adan et al.~\cite{AHW10} \\
				Comte~\cite{C19-1}};
			
			\node[align=left] at (6.6,5.8) {Adan \& Weiss~\cite{AW12}\\ Haji \& Ross~\cite{HR15}};
			
			\node[align=left] at (9.8,0.8) {Jonckheere~\cite{J06}};
			
			\node[align=left] at (10.1,3.8) {Bonald et al.~\cite{BJP04}\\ Jonckheere \& Mairesse~\cite{JM10}\\
				Jonckheere \& Prabhu~\cite{JP18}};
			
			% LEGEND
			
			% Dimensions for each box
			\def\legW{3}
			\def\legH{1.5}
			
			\def\shift{1}
			
			% White background
			\fill[white] (\shift,7) rectangle (\shift+\legW,7+\legH);
			
			% Outer rectangle
			\draw[
			black,
			line width=0.8pt
			]
			(\shift,7) rectangle (\shift+\legW,7+\legH);
			
			% Transparent blue overlay on the left half
			\fill[
			blue,
			fill opacity=0.35
			]
			(\shift,7) rectangle ({\shift+\legW/2},7+\legH);
			
			\node[align=left] at (\shift+0.75,7.8) {sequential};
			\node[align=left] at (\shift+2.25,7.8) {parallel};
			
			% Yellow half-ellipse
			
			% White background
			\fill[white] (\shift+4,7) rectangle (\shift+4+\legW,7+\legH);
			
			% Outer rectangle
			\draw[
			black,
			line width=0.8pt
			]
			(\shift+4,7) rectangle (\shift+4+\legW,7+\legH);
			
			%Vertical height of ellipse
			\def\legYH{\legH/(4/3)}
			
			%Horizontal radius
			\def\legYR{\legW/(4)}
			
			\path[
			fill=yellow,
			fill opacity=0.35
			] 
			({\shift+4+\legW/2-\legYR},7)
			-- ({\shift+4+\legW/2+\legYR},7)
			[rounded corners=10pt] -- 
			({\shift+4+\legW/2+\legYR},7+\legH/1.4) 
			-- ({\shift+4+\legW/2-\legYR},7+\legH/1.4)
			[sharp corners] -- cycle;
			
			%Dotted yellow outline
			\draw[
			yellow!80!orange,
			dotted,
			line width=4pt
			]
			({\shift+4+\legW/2-\legYR},7)
			-- ({\shift+4+\legW/2+\legYR},7)
			[rounded corners=10pt] -- 
			({\shift+4+\legW/2+\legYR},7+\legH/1.4) 
			-- ({\shift+4+\legW/2-\legYR},7+\legH/1.4)
			[sharp corners] -- cycle;
			
			\node[align=center] at (\shift+5.5,7.5) {randomized};
			\node[align=center] at (\shift+5.5,8.3) {deterministic};
			
			% Red half-ellipse
			
			% White background
			\fill[white] (\shift+8,7) rectangle (\shift+8+\legW,7+\legH);
			
			% Outer rectangle
			\draw[
			black,
			line width=0.8pt
			]
			(\shift+8,7) rectangle (\shift+8+\legW,7+\legH);
			
			% Horizontal radius
			\def\legRR{0.7}
			
			% Transparent red fill
			\path[
			fill=red,
			fill opacity=0.2
			]
			({\shift+8+\legW/2-\legRR},7+\legH)
			-- ({\shift+8+\legW/2+\legRR},7+\legH)
			[rounded corners=10pt] -- 
			({\shift+8+\legW/2+\legRR},7+\legH/1.8) 
			-- ({\shift+8+\legW/2-\legRR},7+\legH/1.8)
			[sharp corners] -- cycle;
			
			% Dotted red outline
			\draw[
			red!80,
			dotted,
			line width=4pt
			]
			({\shift+8+\legW/2-\legRR},7+\legH)
			-- ({\shift+8+\legW/2+\legRR},7+\legH)
			[rounded corners=10pt] -- 
			({\shift+8+\legW/2+\legRR},7+\legH/1.8) 
			-- ({\shift+8+\legW/2-\legRR},7+\legH/1.8)
			[sharp corners] -- cycle;
			
			% Horizontal radius
			\def\legRRL{\legW/(2.2)}
			
			% Transparent red fill
			\path[
			fill=red,
			fill opacity=0.2
			]
			({\shift+8+\legW/2-\legRRL},7+\legH)
			-- ({\shift+8+\legW/2+\legRRL},7+\legH)
			[rounded corners=10pt] -- 
			({\shift+8+\legW/2+\legRRL},7+\legH/4) 
			-- ({\shift+8+\legW/2-\legRRL},7+\legH/4)
			[sharp corners] -- cycle;
			
			% Dotted red outline
			\draw[
			red!80,
			dotted,
			line width=4pt
			]
			({\shift+8+\legW/2-\legRRL},7+\legH)
			-- ({\shift+8+\legW/2+\legRRL},7+\legH)
			[rounded corners=10pt] -- 
			({\shift+8+\legW/2+\legRRL},7+\legH/4) 
			-- ({\shift+8+\legW/2-\legRRL},7+\legH/4)
			[sharp corners] -- cycle;
			
			\node[align=center] at (\shift+9.5,8.1) {no queue};
			\node[align=center] at (\shift+9.5,7.6) {finite queue};
			\node[align=center] at (\shift+9.5,7.15) {infinite queue};
			
			% Black half-ellipse
			
			% White background
			\fill[white] (\shift+12,7) rectangle (\shift+12+\legW,7+\legH);
			
			% Outer rectangle
			\draw[
			black,
			line width=0.8pt
			]
			(\shift+12,7) rectangle (\shift+12+\legW,7+\legH);
			
			% Horizontal radius
			\def\legRRL{\legW/(2.2)}
			
			% Transparent red fill
			\path[
			fill=red,
			fill opacity=0.2
			]
			({\shift+12+\legW/2-\legRRL},7+\legH)
			-- ({\shift+12+\legW/2+\legRRL},7+\legH)
			[rounded corners=10pt] -- 
			({\shift+12+\legW/2+\legRRL},7+\legH/4) 
			-- ({\shift+12+\legW/2-\legRRL},7+\legH/4)
			[sharp corners] -- cycle;
			
			% Dotted red outline
			\draw[
			red!80,
			dotted,
			line width=4pt,
			]
			({\shift+12+\legW/2-\legRRL},7+\legH)
			-- ({\shift+12+\legW/2+\legRRL},7+\legH)
			[rounded corners=10pt] -- 
			({\shift+12+\legW/2+\legRRL},7+\legH/4) 
			-- ({\shift+12+\legW/2-\legRRL},7+\legH/4)
			[sharp corners] -- cycle;
			
			\node[align=center] at (\shift+13.5,8) {covered by \\ our framework};
			\node[align=center] at (\shift+13.5,7.15) {future work};
			
		\end{tikzpicture}%
	}
	\caption{Prior work on \glspl{sbqs} with a product-form stationary distribution, classified along three key dimensions.}
	\label{fig:skill-based-refs}
\end{figure}
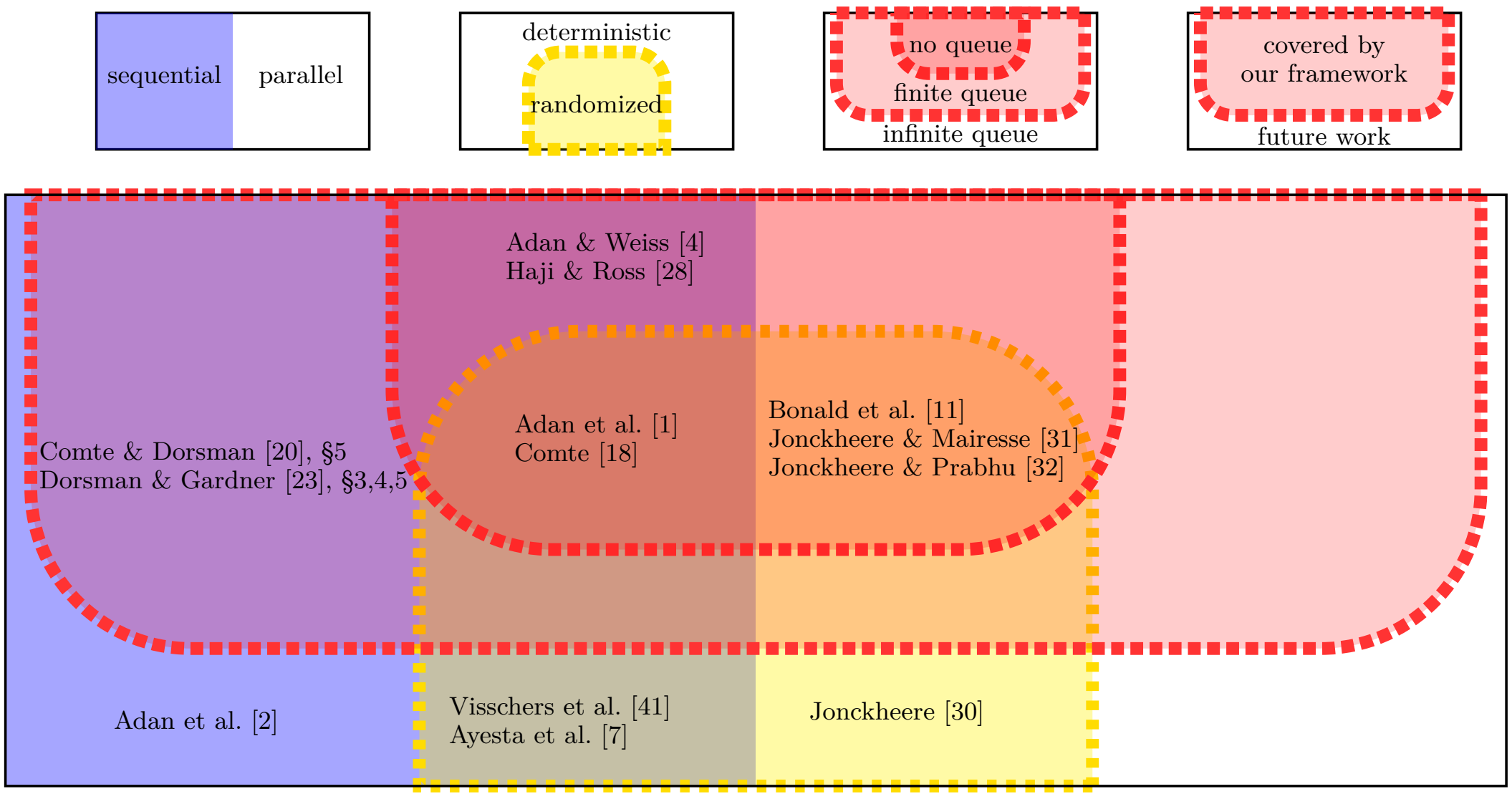

While the broad construction of
\gls{sbqs}~\ref{sys:skill-based} applies quite generally under memoryless assumptions, the specific models considered in the product-form literature vary along multiple dimensions. 
Interpreting \gls{sbqs}s using the two-part closed network described above motivates the classification of such systems based on three key characteristics: (1) the number of jobs permitted to wait in the queue, (2) the load-balancing scheme (corresponding to the service policy in part~$\two$ of the closed network), and
(3) %(2)
the scheduling rule (corresponding to the service policy in part~$\one$ of the closed network). 
Figure~\ref{fig:skill-based-refs} situates much of the product-form \gls{sbqs} literature within this classification. While some combinations of features are well-studied in the literature, many of the papers cited in Figure~\ref{fig:skill-based-refs} present entirely separate analyses that do not leverage the relationships between models.
Everything in the finite-queue or no-queue shapes is now covered by our unifying framework. Furthermore, our framework enables the analysis of no-queue and finite-queue SBQSs that have not been previously studied, i.e., the empty NQ and FQ regions. \Cref{sec:extensions} presents a useful stepping stone towards a unified analysis of the IQ models cited here as well. 

First, an \gls{sbqs} may be an \emph{infinite-queue}, \emph{finite-queue}, or \emph{no-queue} model, each of which represents a different type of admission control. In an infinite-queue model, there are no restrictions on admission to the system: all arriving jobs enter the system and join an unbounded buffer. A finite-queue model incorporates some form of job rejection rule, which may be probabilistic or deterministic and is permitted to depend on the system state and the type of the arriving job. A no-queue model is a special case of the finite-queue model wherein each server is permitted to process only one job at a time, and a job is admitted to the system only if it can enter service immediately; consequently, the number of jobs in the system is upper bounded by the number of servers. As noted in the previous section, the queue-length model corresponds to the number of tokens in the two-part closed network representing the \gls{sbqs}; observe that an infinite-queue system cannot be modeled as a closed network.

Our second classification is based on the scheduling rule of the \gls{sbqs}, which corresponds to the service process of part $\one$ of the closed network. We draw a distinction between \emph{sequential} and \emph{parallel} systems. In a sequential system each server can process at most one job at a time, and a scheduling rule determines the order in which a server processes its compatible jobs. Meanwhile, in a parallel system each server's capacity is at all times divided among its compatible jobs according to some allocation rule. In general, sequential systems can typically be described using the OI (or more generally, \gls{pands}) framework, while parallel systems are more naturally modeled as Whittle networks.
For example, the \textsc{fq}-\textsc{fcfs}-\textsc{alis} and \textsc{fq}-\textsc{fcfs}-\textsc{rais} systems are sequential because the service discipline is FCFS, and they are indeed captured by a \gls{pands} queue; for \textsc{fq}-\textsc{fcfs}-\textsc{alis} this was already shown in \cite{CD21}, and for \textsc{fq}-\textsc{fcfs}-\textsc{rais} we show it in \Cref{sec:fa-fr}. While parallel systems are less central to the main examples of this paper, in \Cref{sec:extensions} we discuss the \gls{bf} scheduling mechanism~\cite{BP03,SV15}, which is indeed captured by a Whittle network~\cite{BP03}.
Bonald and Comte~\cite{BC17} show a form of equivalence between (sequential) OI queues and (parallel) Whittle network in the special case of redundancy cancel-on-complete systems, and Comte~\cite{C19-2} extends this result to any OI queue. A major contribution of the present paper is the extension of this equivalence to \gls{pands} queues and a tailored generalization of Whittle networks.

Finally, we classify \gls{sbqs}s based on the properties of their load-balancing schemes; the load-balancing scheme refers to the rule by which arriving jobs are assigned to servers. We differentiate between systems that employ \emph{deterministic} and \emph{randomized} load-balancing schemes. This classification is analogous to that used for scheduling rules in the sense that, in general, deterministic load-balancing schemes can be captured using a \gls{pands} queue, while randomized load-balancing schemes can be modeled as Whittle networks. The \textsc{fq}-\textsc{fcfs}-\textsc{alis} and \textsc{nq}-{\small $\emptyset$}-\textsc{alis} systems both employ the deterministic \gls{alis} load-balancing scheme. Meanwhile, the \textsc{fq}-\textsc{fcfs}-\textsc{rais} and \textsc{nq}-{\small $\emptyset$}-\textsc{rais} systems both employ the randomized \gls{rais} scheme.

These three dimensions of classification lend themselves to a naming convention for \glspl{sbqs} that we have already seen for our four example systems. In particular, we will denote an \gls{sbqs} with a name in the format \textsc{q}-\textsc{s}-\textsc{l}. In this notation, \textsc{q} denotes the admission control setting. In our four example systems, we consider no-queue (\textsc{nq}), finite-queue (\textsc{fq}), and infinite-queue (\textsc{iq}) models in which admission decisions can depend only on the (per-class) number of jobs in the system. One can certainly imagine an \gls{sbqs} with a more sophisticated admission control rule (e.g., \cite{GR20}, Definition 3.6). \textsc{s} denotes the scheduling rule. The examples in this paper employ \textsc{fcfs}; a wide variety of other scheduling rules have been considered in the \gls{sbqs} literature~\cite{ARV24,BP03,GHHR17,SV15}. Finally, \textsc{l} denotes the load-balancing scheme employed when arriving job finds multiple idle compatible servers. The examples in this paper employ \textsc{alis} and \textsc{rais}.

\glsresetall  % reset all acronyms

\section{Notation}
\label{sec:notation}

We will now introduce some notation that we use throughout the paper, summarized in Table~\ref{tab:notation}. Other notation used only in particular contexts will be introduced when needed.

\begin{table}[htb]
	\scalebox{.95}{%
		\begin{tabular}{|l|l|}
			\hline 
			\multicolumn{2}{|c|}{\textbf{State Representations}} \\ \hline 
			$\cU=\{u_1,\dots,u_n\}$ & A set of $n$ customer classes \\ \hline
			$c=(c_1,\dots,c_{\ell})$ & A microstate of length $\ell$, where $c_p$ is the class of the $p$-th oldest customer \\ \hline
			$\cU^*$ & The set of all microstates \\ \hline
			$|c|_{u_i}$ & The number of class-$u_i$ customers in state $c$ \\ \hline 
			$|c| = (|c|_{u_1},\dots,|c|_{u_n})$ & The macrostate associated with microstate $c$ \\ \hline
			$x = (x_{u_1},\dots,x_{u_n})$ & A macrostate, where $x_{u_i}$ is the number of class-$u_i$ customers \\ \hline
			$h = (h_{u_1},\dots,h_{u_n})$ & The number of customers of each type in a closed network \\ \hline
			\multicolumn{2}{|c|}{\textbf{Rate and Balance Functions}} \\ \hline
			$\gamma:\cU^*\rightarrow[0,+\infty)$ & Service rate function for the microstate space \\
			\hline
			$\Delta\gamma:\cU^*\rightarrow[0,+\infty)$ & Per-customer completion rate function for the microstate space \\
			\hline
			$\Gamma:\cU^*\rightarrow(0,+\infty)$ & Balance function for the microstate space \\
			\hline
			$\bar\gamma:\bN^n\rightarrow[0,+\infty)^n$ & Service rate function for the macrostate space \\ \hline
			$\bar\gamma_{u_i}:\bN^n\rightarrow[0,+\infty)$ & Per-customer class service rate function in the macrostate space \\ \hline
			$\bar\Gamma:\bN^n\rightarrow(0,+\infty)$ & Balance function for the macrostate space \\ \hline
		\end{tabular}%
	}
	\caption{Summary of notation used throughout the paper.}
	\label{tab:notation}
\end{table}

\subsection{General notation}

Let $\bN = \{0, 1, 2, \ldots\}$ denote the set of natural numbers and $\bN_* = \{1, 2, 3, \ldots\}$ the set of positive natural numbers.
Throughout the paper, we will use the following vector notation:
given a finite set $\cU = \{u_1, u_2, \ldots, u_n\}$, we will write $x = (x_{u_1}, x_{u_2}, \ldots, x_{u_n}) \in \bN^n$.
Then, for each $x \in \bN^n$, we let $\support(x) = \{u_i \in \cU: x_{u_i} > 0\}$ denote the support of~$x$ and $\lVert x \rVert = x_{u_1} + x_{u_2} + \ldots + x_{u_n}$ its $\ell_1$ norm.
We also let $e_{u_i}$ denote the $n$-dimensional vector with one in component~$u_i$ and zero elsewhere; the dimension~$n$ will be clear from the context.
We will sometimes write 0 for a vector; it will be clear from the context both that 0 is intended as a vector rather than as a scalar and the appropriate dimension of the vector.

For each finite set~$\cU$, we let $\card(\cU)$ denote the cardinality of~$\cU$. 
We denote by $\cU^* = \{(c_1, c_2, \ldots, c_\ell): \ell \in \bN \text{ and } c_p \in \cU \text{ for each } p \in \{1, 2, \ldots, \ell\}\}$ the set of sequences of arbitrary (finite) length with elements in~$\cU$, where $*$ is called the Kleene star; the unique element of $\cU^*$ with length $\ell = 0$ is the empty sequence, denoted by~$\varnothing$.

We adopt the convention that empty sums are equal to zero
and empty products are equal to one.

We will denote a graph by $G=(\cU,\cE)$, where $\cU$ is the set of nodes and $\cE$ is the set of edges, which may be either directed or undirected depending on the setting. We will denote an undirected edge between nodes 
$u,v\in\cU$ %$u,v\in\cE$
by $\{u,v\}$, and a directed edge from node $u$ to node $v$ by $(u,v)$. Many of the queueing systems we consider in this paper will be specified using a bipartite graph.
To define a bipartite graph, we will write $G = (\cU, \cV, \cE)$, where $\cU$ and $\cV$ are the parts of the graph. Often, we will use superscripts on $G$, $\cU$, $\cV$, and $\cE$ to indicate the particular setting of the graph, node set(s), and edge set under consideration.

\subsection{Queueing systems notation} \label{sec:queueing_systems_notation}

We next define the notation that we will use to describe the state spaces for all models that we consider in this paper. Some of the models that we consider have been studied in the literature previously using different notation; our goal here is to provide consistent, shared notation that helps to highlight the connections among models.
Consider a set $\cU = \{u_1, u_2, \ldots, u_n\}$ of customer classes,
where $n \in \bN_*$.
To describe the state of a queue, we consider both a \emph{microstate} and a \emph{macrostate}. 
The microstate is given by a sequence
$c = (c_1, c_2, \ldots, c_\ell)$,
where $\ell \in \bN$ is the queue length,
and $c_p$ is the class of the $p$-th oldest customer, for each $p \in \{1, 2, \ldots, \ell\}$
(so that $c_1$ is the class of the customer that has been waiting the longest)\footnote{%
	To be clear, when we write $c = (c_1, c_2, \ldots, c_\ell) \in \cU^*$, we do not mean that $\ell$ is defined \textit{a priori} and $c$ is a sequence of length~$\ell$, but instead that $c$ is a sequence whose length is arbitrary and denoted by~$\ell$. To set the value of $\ell$ \textit{a priori}, we will write $c \in \cU^\ell$.%
}.
To simplify notation, we will generally use~$\ell$ to denote the length of the sequence~$c$.
The empty microstate, with $\ell = 0$, is denoted by $\varnothing$.
The set of all microstates is denoted by~$\cU^*$.
For each microstate $c \in \cU^*$, the associated macrostate is
$|c| = (|c|_{u_1}, |c|_{u_2}, \ldots, |c|_{u_n}) \in \bN^n$
where $|c|_{u_i}$ is the number of class-$u_i$ customers in state~$c$,
that is, $|c|_{u_i} = \card(\{p \in \{1, 2, \ldots, \ell\}: c_p = u_i\})$.
The set of macrostates is~$\bN^n$.
Throughout, we will typically denote a macrostate by $x = (x_{u_1},\dots,x_{u_n}) 
\in \bN^n$.
In a closed network of two components in tandem, the macrostates of parts $\one$ and $\two$ will be denoted by $x^{\one}$ and $x^{\two}$ respectively; we then let $h=(h_{u_1},h_{u_2},\dots,h_{u_n}) = x^{\one} + x^{\two}$ give the total (fixed) number of customers of each type in the system.

For the microstate space, we define several key functions that aid in describing the system dynamics. First, let $\gamma:\cU^*\rightarrow[0,+\infty)$ be the \emph{rate function} associated with the system; in particular, $\gamma(c)$ gives the total departure rate when the system is in microstate $c$. We further define the function $\Delta\gamma:\cU^*\rightarrow[0,+\infty)$ such that $\Delta\gamma(c_1,\dots,c_p)$ gives the service completion rate of the customer in position $p$ when the microstate has prefix $(c_1,\dots,c_p)$ (as we will see, for all systems that we consider in this paper, the microstate prefix up to position $p$ suffices to determine the service completion rate of the $p$-th customer).

We define a closely related function for the macrostate space. In particular, the function
$\bar\gamma:\bN^n\rightarrow[0,+\infty)^{n}$
is the service rate function,
such that, for each $x \in \bN^n$,
$\bar\gamma_{u_i}(x)$ is the total service rate allocated to class-$u_i$ customers in macrostate~$x$, for each $u_i \in \cU$.
Observe that we use similar notation to denote a function on microstates and the analogous function on macrostates, where we write the latter with a bar on top (i.e., $\gamma$ for microstates and  $\bar\gamma$ for macrostates). This notation highlights the close relationship between the microstate and macrostate versions of these functions, and we will see the ``bar'' notation used similarly at other points in the paper.

\section{Closed queueing models} \label{sec:closed-models}

This section contains the main contributions of our paper,
pertaining to closed variants of the
\gls{oi} queue, \gls{pands} queue, and the Whittle network. The open variants of the queueing models are discussed in Appendix~\ref{app:primer}.

In \Cref{sec:high-level},
we first give an overview of the structure
of the three closed queueing models we will study in the remainder.
In \Cref{sec:pp,sec:ww,sec:pw},
we describe %introduce
these three models:
first the \textsc{p{\small\&}s}-\textsc{p{\small\&}s} model
introduced in \cite{CD21},
and then two new models called \textsc{w}-\textsc{w} and \textsc{p{\small\&}s}-\textsc{w}.
\Cref{eq:pp-ww-pw-equivalence} concludes
by showing that all three models are equivalent.

\begin{remark} \label{rem:reversibility}
	This section considers closed networks composed of \gls{pands} queues and Whittle networks, both of which are known to be quasi-reversible. Based on properties of quasi-reversibility \cite[Chapter~3]{kelly}, it is thus unsurprising that these closed networks admit a product-form stationary distribution. However, due to restrictions in the state space following from placement ordering (cf.\ \Cref{sec:high-level}), the stationary distributions are not immediate and hence need a separate derivation.
\end{remark}

\subsection{High-level description and placement order} \label{sec:high-level}

The goal of this section is to
provide intuition for the structure and evolution of the systems we study; rigorous statements and proofs specific to each model will come later.

The queueing models we introduce describe sbqss with token-based queue management policies (e.g., routing, scheduling, admission control).
As described in Section~\ref{sec:closed-interpretation}, we view the system as a two-part closed network wherein tokens move between part~$\one$, in which they are held by a job that is in service or in the queue, and part~$\two$, in which they are available to be claimed by an arriving job.
We assume that there are $n$ token classes,
and that the class of a token is fixed over time.
The token's class determines both
which job type(s) can seize this token and which server(s) can process a job holding the token.
As explained in \Cref{sec:queueing_systems_notation},
we let $\cU = \{u_1, u_2, \ldots, u_n\}$ denote the set of token classes
and $h = (h_{u_1}, h_{u_2}, \ldots, h_{u_n}) \in \bN_*^n$
count the number of token of each class.
For some models, the macrostate descriptor will define a \gls{ctmc}; in other cases we will need the microstate descriptor to realize the Markov property.

We now introduce a partial order, which we call the \emph{placement order},
that will impose a restriction over
the set of states that can be visited
and on the possible transitions between these states.
We will see in \Cref{sec:pp,sec:pw} that
the placement order can be obtained as
a consequence of applying the \gls{pands} mechanism
in a closed queueing system,
but for now we describe it as an assumption.

Assume that $(\cU, \preceq^\one)$
is a \gls{poset}.
In other words, $\preceq^\one$ is a partial order on~$\cU$,
that is, a binary relationship on $\cU$ that is
reflexive, antisymmetric, and transitive.
Let $\preceq^\two$
be the dual (or converse) order of $\preceq^\one$,
i.e., $u_i \preceq^\two u_j$ if and only if $u_i \succeq^\one u_j$.
We will also often use the strict partial orders~$\prec^\one$ and $\prec^\two$
associated with $\preceq^\one$ and $\preceq^\two$.
A sequence $c = (c_1, c_2, \ldots, c_\ell) \in \cU^*$
is said to be non-decreasing with respect to~$\preceq^\one$
if $c_p \nsucc^\one c_q$
for each $p, q \in \{1, 2, \ldots, \ell\}$
such that $p < q$.

A partial order can be fully described
by its \emph{Hasse diagram}
as follows.
For each $u_i, u_j \in \cU$,
we say that $u_i$ is covered by~$u_j$ under $\preceq^\tq$ if
$u_i \prec^\tq u_j$ and, for each $u_k \in \cU \setminus \{u_i, u_j\}$,
we have $u_i \nprec^\tq u_k$ or $u_k \nprec^\tq u_j$
(i.e., there is no class~$u_k$ that is ``between'' $u_i$ and~$u_j$).
Then the Hasse diagram of the \gls{poset} $(\cU, \preceq^\tq)$ is
the directed acyclic graph
$H^{\tq, \swapping} = (\cU, \cE^{\tq, \swapping})$, where
$\cE^{\tq, \swapping} = \{(u_i, u_j) \in \cU \times \cU: \text{$u_i$ is covered by $u_j$ under $\preceq^\tq$}\}$.

\begin{example}
	As a running toy example in \Cref{sec:closed-models},
	consider the partially ordered set $(\cU, \preceq^\one)$, where
	$\cU = \{u_1, u_2, u_3, u_4, u_5\}$, and
	$u_3 \prec^\one u_1$, $u_4 \prec^\one u_1$,
	$u_4 \prec^\one u_2$, and $u_5 \prec^\one u_2$.
	The Hasse diagram of $(\cU, \preceq^\one)$ is shown in \Cref{fig:hasse_a}.
	That of $(\cU, \preceq^\two)$, in \Cref{fig:hasse_b},
	is obtained by reversing edges.
	For $\tq \in \{\one, \two\}$,
	because
	the order $\preceq^\tq$ is partial,
	$u_i \nprec^\tq u_j$
	is not necessarily equivalent to $u_i \succeq^\tq u_j$.
	For instance, in \Cref{fig:hasse_a}, we have both
	$u_3 \nprec^\one u_4$ and $u_3 \nsucceq^\one u_4$.\hfill$\triangleleft$
	
	\begin{figure}[htb]
		\centering
		\subfloat
		[Hasse diagram of $(\cU, \preceq^\one)$\label{fig:hasse_a}]
		{
			\begin{tikzpicture}[scale=1.4]
				% nodes
				\foreach \i/\j/\k in {1/0/0, 2/1/0, 3/-0.5/-1, 4/0.5/-1, 5/1.5/-1}
				\node (\i) at (\j, \k) {\i};
				\node[token, fill=yellow!75] (1) at (1) {$u_1$};
				\node[token, fill=red!55] (2) at (2) {$u_2$};
				\node[token, fill=blue!55] (3) at (3) {$u_3$};
				\node[token, fill=orange!75] (4) at (4) {$u_4$};
				\node[token, fill=green!55] (5) at (5) {$u_5$};
				
				% arrows
				\foreach \i/\j in {3/1, 4/1, 4/2, 5/2}
				\draw[order] (\i) -- (\j);
			\end{tikzpicture}
		}
		\qquad \qquad
		\subfloat
		[Hasse diagram of $(\cU, \preceq^\two)$\label{fig:hasse_b}]
		{
			\begin{tikzpicture}[scale=1.4]
				% nodes
				\foreach \i/\j/\k in {1/0/0, 2/1/0, 3/-0.5/-1, 4/0.5/-1, 5/1.5/-1}
				\node (\i) at (\j, \k) {\i};
				\node[token, fill=yellow!75] (1) at (1) {$u_1$};
				\node[token, fill=red!55] (2) at (2) {$u_2$};
				\node[token, fill=blue!55] (3) at (3) {$u_3$};
				\node[token, fill=orange!75] (4) at (4) {$u_4$};
				\node[token, fill=green!55] (5) at (5) {$u_5$};
				
				% arrows
				\foreach \i/\j in {3/1, 4/1, 4/2, 5/2}
				\draw[order, <-] (\i) -- (\j);
			\end{tikzpicture}
		}
		\caption{Placement order of the toy example of \Cref{sec:closed-models}, with $\cU = \{u_1, u_2, u_3, u_4, u_5\}$.}
		\label{fig:hasse}
	\end{figure}
\end{example}

Perhaps the most intuitive way of explaining how the placement order impacts the queueing model is by describing how it restricts transitions.
In the queueing models we consider, the token classes that can depart part~$\tq$ are those that are \emph{maximal} for the placement order~$\prec^\tq$:
\begin{align*}
	\dep^\tq(x) = \{
	u_i \in \support(x):
	u_i \nprec^\tq u_j
	\text{ for each } u_j \in \support(x)
	\},
	\quad \text{for each } x \in \cX^\tq,
\end{align*}
where $\dep$ is a shorthand for ``departure''.
To build intuition on how these constraints
will restrict the state space,
consider an initial state where all tokens
are in one part, say part~$\one$,
so that $x^\one = h$ and $x^\two = 0$.
The set $\dep^\one(x^\one) = \dep^\one(h)$
contains all the token classes that are maximal for~$\prec^\one$,
that is, the token classes that have no descendant
in the Hasse diagram of~$\preceq^\one$.
In the running example,
we have $\dep^\one(h) = \{u_1, u_2\}$,
meaning that only a departure of
classes~$u_1$ or~$u_2$
can happen;
thus a possible next state is
$(y^\one, y^\two)$ with
$y^\one = (h_{u_1} - 1, h_{u_2}, h_{u_3}, h_{u_4}, h_{u_5})$
and $y^\two = (1, 0, 0, 0, 0)$.
In particular, from state~$(h, 0)$,
the only states that are reachable in one transition are those in which part~$\two$ contains a token of a class that is maximal for~$\preceq^\one$
(or equivalently, that is minimal for~$\preceq^\two$).

Building on this intuition,
we now define what it means for a macrostate to \emph{adhere} to the placement order.

\begin{definition}[Adherence of a macrostate to the placement order] \label{def:adherence}
	We say that $(x^\one, x^\two) \in \bN^n \times \bN^n$
	adheres to the placement order if 
	$u_i \nsucc^\one u_j$
	(or equivalently $u_j \nsucc^\two u_i$)
	for each $u_i \in \support(x^\one)$ and $u_j \in \support(x^\two)$.
\end{definition}

In other words, if a macrostate $(x^\one, x^\two)$ adheres to the placement order, then part~$\tq$ can only contain class-$u_i$ tokens
if part~$\tq$ already contains all class-$u_j$ tokens
such that $u_j \prec^\tq u_i$.
That is, part~$\one$ is filled in first
with the classes that are minimal for $\preceq^\one$
(equivalently,
maximal for $\preceq^\two$),
and it is cleared out first of the classes
that are maximal for~$\preceq^\one$,
and vice versa.
Here are examples of macrostates
that do or do not adhere
to the order of \Cref{fig:hasse},
for the special case where $h = (2, 2, 2, 2, 2)$:
\begin{itemize}
	\item With $x^\one = (0, 2, 1, 2, 2)$
	and $x^\two = (2, 0, 1, 0, 0)$,
	$(x^\one, x^\two)$
	adheres to the placement order. Indeed, $\support(x^\one) = \{u_2, u_3, u_4, u_5\}$
	and $\support(x^\two) = \{u_1, u_3\}$, and thus we can verify that there is no $u_i \in \support(x^\one)$ and $u_j \in \support(x^\two)$ such that $u_i \succ^\one u_j$.
	\item With $x^\one = (1, 2, 1, 1, 2)$
	and $x^\two = (1, 0, 1, 1, 0)$,
	$(x^\one, x^\two)$
	does not adhere to the placement order
	because $u_1 \in \support(x^\one) = \cU$,
	$u_4 \in \support(x^\two) = \{u_1, u_3, u_4\}$,
	and $u_1 \succ^\one u_4$.
\end{itemize}

Given a placement order, the macrostate space of the queueing model is given by
\begin{align} \label{eq:state-space}
	\cX = \{
	(x^\one, x^\two) \in \bN^n \times \bN^n:
	x^\one + x^\two = h
	\text{ and } (x^\one, x^\two)
	\text{ adheres to the placement order}
	\}.
\end{align}
Observe that we always have $(h, 0) \in \cX$ and $(0, h) \in \cX$.
\Cref{prop:adherence} shows that,
if a token leaves part~$\tq$ and its class is maximal for~$\preceq^\tq$ among the token classes currently in part~$\tq$, then the state after the transition still adheres to the placement order, and conversely.

\begin{proposition} \label{prop:adherence}
	For each $(x^\one, x^\two) \in \cX$ and $u_i \in \cU$, we have
	$(x^\one - e_{u_i}, x^\two + e_{u_i}) \in \cX$
	if and only if $u_i \in \dep^\one(x^\one)$,
	and $(x^\one + e_{u_i}, x^\two - e_{u_i}) \in \cX$
	if and only if $u_i \in \dep^\two(x^\two)$.
\end{proposition}

\begin{proof}
	See Appendix~\ref{app:adherence}.
\end{proof}

If part~$\tq \in \{\one, \two\}$ is a \gls{pands} queue,
the placement order also induces restrictions
on its microstate space that will be detailed later,
but the set of feasible macrostates remains~$\cX$.
We also let
\begin{align*}
	\cX^\one &= \{x^\one \in \bN^n:
	(x^\one, h - x^\one) \in \cX\},
	&
	\cX^\two &= \{x^\two \in \bN^n:
	(h - x^\two, x^\two) \in \cX\}.
\end{align*}
Observe that $0 \in \cX^\tq$ and $h \in \cX^\tq$ for each $\tq \in \{\one, \two\}$.
We can verify that, equivalently,
\begin{align*}
	\cX^\tq &= \{
	x \in \bN^n:
	x \le h \text{ and, }
	\text{for each } u_i, u_j \in \cU,
	~x_{u_i} < h_{u_i} \text{ with } u_i \prec^\tq u_j \text{ implies } x_{u_j} = 0
	\}.
\end{align*}
For example, with the placement order of \Cref{fig:hasse} %,
and $h = (2, 2, 2, 2, 2)$, we have
$x^\one = (0, 2, 2, 2, 2) \in \cX^\one$
because the only $u_i \in \cU$
for which $x^\one_{u_i} < h_{u_i}$ is $u_1$,
and $u_1$ is maximal under $\preceq^\one$.
However, $x^\one = (1, 2, 2, 1, 2) \notin \cX^\one$
because $x^\one_{u_1} = 1 > 0$
and $x^\one_{u_4} = 1 < h_{u_4}$
with $u_1 \succ^\one u_4$.

\subsection{Closed tandem network of two P\&S queues ({\normalfont \textsc{p{\small\&}s}-\textsc{p{\small\&}s}})} \label{sec:pp}

We now describe a first queueing model
that fits the framework of \Cref{sec:high-level}.
Each part is a (single) \gls{pands} queue,
so that the queueing model is a closed tandem network
of two \gls{pands} queues.
This model was introduced in
\cite[Sections~5.2.2--5.2.3]{CD21}; we recall it here for self-containedness
and because notation differs.
An example of a queueing system
that fits this framework
is SBQS~\ref{sys:fcfs-alis} (see \Cref{sec:fa}).

\subsubsection{Definition} \label{sec:pp-definition}

Consider a closed tandem network of two \gls{pands} queues,
called queue~$\one$ and queue~$\two$.
The microstate of the network is denoted by
$(c^\one, c^\two)$,
where $c^\tq = (c^\tq_1, c^\tq_2, \ldots, c^\tq_{\ell^\tq}) \in \cU^*$ is the microstate of queue~$\tq \in \{\one, \two\}$.
There are $h_{u_i}$ tokens for each class $u_i \in \cU$,
so that $|c^\one| + |c^\two| = h$
with $h = (h_{u_1}, h_{u_2}, \ldots, h_{u_n})$.
Let $\spacepp$ denote the microstate space of the tandem network, which will be described in more detail below.
We assume that the evolution of the microstate over time
defines a \gls{ctmc}
with the following transitions
out of each microstate $(c^\one, c^\two) \in \spacepp$:
\begin{align}
	\label{eq:pp-transition}
	(c^\one, c^\two)
	\mapsto \begin{cases}
		(\stt(c^\one, p),
		(c^\two_1, \ldots, c^\two_{\ell^\two}, \cls(c^\one, p))) \\
		\quad \text{at rate $\Delta\gamma^\one(c^\one_1, \ldots, c^\one_p)$,
			for each $p \in \{1, 2, \ldots \ell^\one\}$}, \\
		((c^\one_1, \ldots, c^\one_{\ell^\one}, \cls(c^\two, p)), \stt(c^\two, p)) \\
		\quad \text{at rate $\Delta\gamma^\two(c^\two_1, \ldots, c^\two_p)$, for each $p \in \{1, 2, \ldots \ell^\two\}$},
	\end{cases}
\end{align}
where $\gamma^\one$ and $\gamma^\two$
are the rate functions of the two \gls{pands} queues,
and $\stt$ and $\cls$ are defined by the \gls{pands} mechanism.
These transitions say that,
when a token completes service at one of the two queues,
we apply the
\gls{pands} mechanism in this queue,
and the departing token is added
to the end of the other queue.
This model will be called a \textsc{p{\small\&}s}-\textsc{p{\small\&}s} model
in the remainder.

\paragraph*{Transition rate functions}

Like in the open \gls{oi} and \gls{pands} models (see Appendix~\ref{app:primer}),
the completion rate of each token
only depends on its class and on how many tokens of each class precede said token in the same queue.
More formally, for each $\tq \in \{\one, \two\}$,
when queue~$\tq$ is in microstate
$c^\tq = (c^\tq_1, c^\tq_2, \ldots, c^\tq_{\ell^\tq}) \in \cU^*$,
the completion rate of the customer
in position~$p \in \{1, 2, \ldots, \ell^\tq\}$
is given by
$\Delta\gamma^\tq(c^\tq_1, \ldots, c^\tq_p)
= \gamma^\tq(c^\tq_1, \ldots, c^\tq_p)
- \gamma^\tq(c^\tq_1, \ldots, c^\tq_{p-1})$,
where $\gamma^\tq: \cU^* \to [0, +\infty)$
is the rate function\footnote{%
	In reality, we can restrict the definition of $\gamma^\tq$
	to the set $\cC^\tq \subsetneq \cU^*$ that will be specified later.
	However, in the examples we consider,
	there is always a natural way of extending the definition of $\gamma^\tq$
	from $\cC^\tq$ to $\cU^*$,
	so we neglect the distinction.
} of queue~$\tq$.
We again assume that $\gamma^\tq$
satisfies the OI condition~\eqref{eq:o-oi-condition}
and is positive everywhere except at~$\varnothing$.
Appendix~\ref{sec:o-graph-based-rate-functions} gives a family of rate functions
that satisfy these conditions.

\paragraph*{Swapping graph and placement order}

Assume that both \gls{pands} queues have the same swapping graph,
again denoted by $G^\swapping = (\cU, \cE^\swapping)$,
and that the functions $\stt$ and $\cls$
are as defined in Appendix~\ref{sec:p}:
for each microstate~$c^\tq$ of the queue in part~$\tq$,
$\stt(c^\tq, p)$ is the state reached
after a completion of the customer in position~$p$,
and $\cls(c^\tq, p)$ is the class of the customer
that leaves the queue during this transition.
To make explicit the connection with \Cref{sec:high-level},
we assume that this swapping graph~$G^\swapping$
is the undirected underlying graph
of the Hasse diagrams of the placement order.
For example, for the Hasse diagrams of \Cref{fig:hasse},
we have $\cE^\swapping = \{\{u_1, u_3\}, \{u_1, u_4\}, \{u_2, u_4\}, \{u_2, u_5\}\}$.

Definition~\ref{def:adherence} defined what it means for a macrostate to adhere to the placement order. We are now ready to provide the analogous definition for microstates.

\begin{definition}[Adherence of a microstate to the placement order] \label{def:pp-adherence}
	We say that a microstate $(c^\one, c^\two) \in \cU^* \times \cU^*$
	adheres to the placement order if
	$(c^\one_1$, $c^\one_2$, \ldots, $c^\one_{\ell^\one}$, $c^\two_{\ell^\two}$, $c^\two_{\ell^\two-1}$, \ldots, $c^\two_1)$
	is non-decreasing with respect to~$\preceq^\one$,
	that is,
	\begin{enumerate}
		\item \textit{Within $c^\one$:} For each $1 \le p < q \le \ell^\one$, we have $c^\one_p \nsucc^\one c^\one_q$.
		\item \textit{Within $c^\two$:} For each $1 \le p < q \le \ell^\two$, we have $c^\two_p \nsucc^\two c^\two_q$
		(i.e., $c^\two_q \nsucc^\one c^\two_p$).
		\item\label{def:pp-adherence-3} \textit{Interaction between~$c^\one$ and~$c^\two$:} For each $1 \le p \leq \ell^\one$ and $1 \le q \le \ell^\two$,
		we have $c^\one_p \nsucc^\one c^\two_q$.
	\end{enumerate}
\end{definition}

Let $\spacepp$ be the set of microstates
that adhere to the placement order:
\begin{multline} \label{eq:pp-state-space-1}
	\spacepp \triangleq
		\big\{
		(c^\one, c^\two) \in \cU^* \times \cU^*:{}
		|c^\one| + |c^\two| = h, \\
		(c^\one, c^\two) \text{ adheres to the placement order}
		\big\}.
\end{multline}
If the swapping graph is empty,
the network reduces to a closed tandem of two \gls{oi} queues, in which case
$\spacepp = \{(c^\one, c^\two) \in \cU^* \times \cU^*: |c^\one| + |c^\two| = h\}$.
Observe that in general, if $(c^\one, c^\two) \in \spacepp$,
then $(|c^\one|, |c^\two|) \in \cX$
where $\cX$ is as defined in~\eqref{eq:state-space}.
That is,
\Cref{def:pp-adherence}.\ref{def:pp-adherence-3}
implies
\Cref{def:adherence}: adherence to the placement order in terms of microstates implies adherence to the placement order in terms of macrostates. 
Conversely, as observed in \cite[Section~5.2.3]{CD21},
one can show that
\begin{align}
	\label{eq:pp-state-space}
	\spacepp &= \bigcup_{(x^\one, x^\two) \in \cX}
	\cC^\one_{x^\one} \times \cC^\two_{x^\two},
\end{align}
where, for each $\tq \in \{\one, \two\}$
and each $x \in \cX^\tq$,
\begin{align*}
	\cC^\tq_x
	&\triangleq \left\{
	c \in \cU^*:
	|c| = x
	\text{ and } c \text{ is non-decreasing with respect to~$\preceq^\tq$}
	\right\}.
\end{align*}
We also let $\cC^\tq \triangleq \bigcup_{x \in \cX^\tq} \cC^\tq_x$
for each $\tq \in \{\one, \two\}$.

We now show that,
if the initial microstate adheres to the placement order,
then any microstate obtained by applying the \gls{pands} mechanism as in~\eqref{eq:pp-transition}
also adhere to the placement order.
Combined with~\eqref{eq:pp-state-space},
this result also shows that
the dynamics are consistent with those
described in \Cref{sec:high-level}.

\begin{proposition}[Proposition~4 in \cite{CD21}] \label{prop:pp-adherence}
	For each $(c^\one, c^\two) \in \spacepp$, we have:
	\begin{itemize}
		\item For each $p \in \{1, \ldots, \ell^\one\}$,
		$(\stt(c^\one, p),
		(c^\two_1, \ldots, c^\two_{\ell^\two}, \cls(c^\one, p)))
		\in \spacepp$ and
		$\cls(c^\one, p) \in \dep^\one(|c^\one|)$.
		\item For each $p \in \{1, \ldots, \ell^\two\}$,
		$((c^\one_1, \ldots, c^\one_{\ell^\one}, \cls(c^\two, p)), \stt(c^\two, p))
		\in \spacepp$ and
		$\cls(c^\two, p) \in \dep^\two(|c^\two|)$.
	\end{itemize}
\end{proposition}

\subsubsection{Stationary distribution} \label{sec:pp-stationary}

Lastly, we recall one of the main results of \cite{CD21},
namely, the form of the stationary distribution of this tandem network.
As is shown in Appendix~\ref{sec:w-o-p-equivalence} for open models,
we will later show an equivalence between~\eqref{eq:pp-stationary}
and the stationary distributions of other closed queueing models
based on (closed variants of) Whittle networks.

\begin{proposition}[Theorem~5 in \cite{CD21}] \label{theo:pp-stationary}
	Assume that the \gls{ctmc}
	defined by~\eqref{eq:pp-transition} on~$\spacepp$
	is irreducible.
	Then, the stationary distribution
	of this \gls{ctmc} is given by
	\begin{align}
		\label{eq:pp-stationary}
		\pipp(c^\one; c^\two) &= \frac1{\App} \Gamma^\one(c^\one) \Gamma^\two(c^\two),
		\quad \text{for each $(c^\one; c^\two) \in \spacepp$},
	\end{align}
	where for each $\tq \in \{\one, \two\}$,
	$\Gamma^\tq: \cC^\tq \to (0, +\infty)$
	is the balance function of queue~$\tq$, given by
	\begin{align}
		\label{eq:pp-Pi}
		\Gamma^\tq(c^\tq)
		&= \prod_{p = 1}^{\ell^\tq} \frac1{\gamma^\tq(c^\tq_1, \ldots, c^\tq_p)},
		\quad \text{for each $c^\tq \in \cC^\tq$},
	\end{align}
	and $\App$ is the normalizing constant of the stationary distribution,
	given by
	\begin{align}
		\label{eq:pp-normalizing}
		\App &= \sum_{(c^\one; c^\two) \in \spacepp}
		\Gamma^\one(c^\one) \Gamma^\two(c^\two).
	\end{align}
\end{proposition}

\subsection{Closed tandem network of two Whittle networks ({\normalfont \textsc{w}-\textsc{w}})} \label{sec:ww}

We consider a second model that fits the framework of \Cref{sec:high-level}, namely, a closed tandem network of two extended Whittle networks.\footnote{In this sentence, the word \emph{network} appears twice, with two slightly different meanings: \emph{Whittle network} is a consecrated expression for the model introduced in Appendix~\ref{sec:w}, and here \emph{network} means that the queues are correlated via their service speeds, even when there is no routing; in \emph{closed tandem network}, \emph{network} means that the two parts (each one a Whittle network) are connected by internal routing of customers, even though the service rate within each part only depends on this part's internal state.}We say \emph{extended} because queues may have a zero service rate even if they contain a positive number of customers, which cannot happen in the open model of Appendix~\ref{sec:w}.

\subsubsection{Definition} \label{sec:ww-definition}

Consider a closed tandem network divided into two parts,
called part~$\one$ and part~$\two$,
each of which consists of a Whittle network.
Each Whittle network consists of $n$ queues
indexed by $\cU = \{u_1, u_2, \ldots, u_n\}$
that are coupled through their departure rates,
as explained below.
The macrostate of the tandem network
is denoted by $x = (x^\one, x^\two) \in \cX$,
where $x^\tq = (x^\tq_{u_1}, x^\tq_{u_2}, \ldots, x^\tq_{u_n})$
is the macrostate of the Whittle network
in part~$\tq$, for $\tq \in \{\one, \two\}$,
i.e., $x^\tq_{u_i}$ is the number of tokens
at queue~${u_i}$ in part~$\tq$.
The state space~$\cX$ was defined in \Cref{sec:high-level}
and will be discussed again below.
We assume that the evolution of the macrostate over time
defines a \gls{ctmc}
with the following transitions
out of each macrostate $x = (x^\one, x^\two) \in \cX$:
\begin{align} \label{eq:ww-transition}
	(x^\one, x^\two) \mapsto \begin{cases}
		(x^\one - e_{u_i}, x^\two + e_{u_i})
		&\text{at rate $\overline\gamma^\one_{u_i}(x^\one)$, for each $u_i \in \dep^\one(x^\one)$}, \\
		(x^\one + e_{u_i}, x^\two - e_{u_i})
		&\text{at rate $\overline\gamma^\two_{u_i}(x^\two)$,
			for each $u_i \in \dep^\two(x^\two)$}.
	\end{cases}
\end{align}
A token that leaves queue~$u_i$ in part~$\one$ joins queue~$u_i$ in part~$\two$,
and vice versa.
For each $\tq \in \{\one, \two\}$,
the departure rate vector
$\overline\gamma^\tq(x^\tq) = (\overline\gamma^\tq_{u_1}(x^\tq), \overline\gamma^\tq_{u_2}(x^\tq), \ldots, \overline\gamma^\tq_{u_n}(x^\tq)) \in [0, +\infty)^n$ from the queues in part~$\tq$ is specified below. Observe that, since $x^\one + x^\two = h$ for each $x \in \cX$, we can write $\overline\gamma^\one$ (resp.\ $\overline\gamma^\two$) as a function of either $x^\one$ or $x^\two$, but it will simplify later derivations to write $\overline\gamma^\one$ (resp.\ $\overline\gamma^\two$) as a function of only $x^\one$ (resp.\ $x^\two$).
This model will be called a \textsc{w}-\textsc{w} network in the remainder.

The function
$\overline\gamma^\tq: \cX^\tq \to [0, +\infty)^n$
is called the rate function of part~$\tq$ of the \textsc{w}-\textsc{w} network,
for each $\tq \in \{\one, \two\}$.
The rate functions
are assumed to satisfy certain properties specified below:
(i) \Cref{def:ww-compatible} guarantees that
the macrostate and transitions
adhere to the placement order
as specified in \Cref{sec:high-level}, and
(ii) \Cref{def:ww-balance} and \Cref{lem:ww-balance}
guarantee that
the \gls{ctmc}
is time-reversible.
Recall that
$\dep^\tq(x^\tq) \subseteq \support(x^\tq)$
is the set of token classes
that are maximal in the support of~$x^\tq$
for the partial order~$\preceq^\tq$,
and that $\cX$ is the set of macrostates $x = (x^\one, x^\two)$
such that $x^\one + x^\two = h$
and that adhere to the placement order.
\Cref{def:ww-balance} and \Cref{lem:ww-balance}, respectively,
are closely related to \Cref{def:w-balance} and \Cref{lem:w-balance}
in Appendix~\ref{app:primer},
with two important differences:
(i) here we focus on a closed system,
so that $\overline\gamma^\tq$ needs to be defined
only on $\cX^\tq$ rather than on $\bN^n$,
and (ii) $\support(x)$ is replaced with $\dep^\tq(x)$.

\begin{definition} \label{def:ww-compatible}
	Let $\tq \in \{\one, \two\}$.
	A rate function $\overline\gamma^\tq: \cX^\tq \to [0, +\infty)^n$
	is called \emph{$\prec^\tq$-compatible} if,
	for each $x \in \cX^\tq$ and $u_i \in \cU$,
	$\overline\gamma^\tq_{u_i}(x) > 0$
	if and only if $u_i \in \dep^\tq(x)$.
\end{definition}

In words, a $\prec^\tq$-compatible
rate function ensures that a job is
served in part $\tq$ of the \textsc{w}-\textsc{w} system
only if the job is
maximal for~$\prec^\tq$ among jobs in part $\tq$.
Thus, transitions that occur in a $\prec^\tq$-adhering macrostate according to a $\prec^\tq$-compatible rate function $\overline\gamma^\tq$ necessarily lead to a $\prec^\tq$-adhering macrostate.
The following definition concerns properties of a $\prec^\tq$-compatible rate function; \Cref{lem:ww-balance} then shows that \Cref{def:ww-balance}.\ref{def:ww-balance-2} and \Cref{def:ww-balance}.\ref{def:ww-balance-3} are equivalent.

\begin{definition} \label{def:ww-balance}
	Let $\tq \in \{\one, \two\}$ and
	consider a
	$\prec^\tq$-compatible rate function
	$\overline\gamma^\tq: \cX^\tq \to [0, +\infty)^n$.
	\begin{enumerate}
		\item \label{def:ww-balance-1}
		The rate function $\overline\gamma^\tq$
		is called \emph{balanced} if 
		\begin{multline}
			\label{eq:ww-balance-1}
			\overline\gamma^\tq_{u_i}(x)
			\overline\gamma^\tq_{u_j}(x - e_{u_i})
			= \overline\gamma^\tq_{u_i}(x - e_{u_j}) \overline\gamma^\tq_{u_j}(x), \\
			\quad \text{for each $x \in \cX^\tq$,
				$u_i, u_j \in \dep^\tq(x)$ with $u_i \neq u_j$}.
		\end{multline}
		\item \label{def:ww-balance-2}
		Let $\overline\Gamma^\tq: \cX^\tq \to (0, +\infty)$
		such that $\overline\Gamma^\tq(0) = 1$.
		The rate function
		$\overline\gamma^\tq: \cX^\tq \to [0, +\infty)^n$
		is called \emph{$\overline\Gamma^\tq$-balanced} if
		\begin{align}
			\label{eq:ww-balance-2}
			\overline\gamma^\tq_{u_i}(x)
			&= \frac{\overline\Gamma^\tq(x - e_{u_i})}
			{\overline\Gamma^\tq(x)},
			\quad \text{for each $x \in \cX^\tq$},
			\quad \text{for each $u_i \in \dep^\tq(x)$}.
		\end{align}
		\item \label{def:ww-balance-3}
		Let $\overline\Gamma^\tq: \cX^\tq \to (0, +\infty)$
		such that $\overline\Gamma^\tq(0) = 1$.
		The rate function
		$\overline\gamma^\tq: \cX^\tq \to [0, +\infty)^n$
		is called \emph{$\overline\Gamma^\tq$-balanced} if
		\begin{align}
			\label{eq:ww-balance-3}
			\overline\Gamma^\tq(x)
			&= \prod_{p = 1}^{\ell} %{\ell^\tq}
			\frac1{\overline\gamma^\tq_{c_p}
				(e_{c_1} + e_{c_2} + \ldots + e_{c_p})},
			\quad \text{for each $x \in \cX^\tq$ and $c \in \cC^{\tq}_x$}. % c^\tq
		\end{align}
	\end{enumerate}
\end{definition}

\begin{lemma} \label{lem:ww-balance}
	Let $\tq \in \{\one, \two\}$
	and consider a $\prec^\tq$-compatible
	rate function $\overline\gamma^\tq: \cX^\tq \to [0, +\infty)^n$.
	The following statements are equivalent:
	\begin{itemize}
		\item $\overline\gamma^\tq$ is balanced in the sense of
		\Cref{def:ww-balance}.\ref{def:ww-balance-1}.
		\item There exists $\overline\Gamma^\tq: \cX^\tq \to (0, +\infty)$ such that $\overline\gamma^\tq$ is $\overline\Gamma^\tq$-balanced in the sense of
		\Cref{def:ww-balance}.\ref{def:ww-balance-2}.
		\item There exists $\overline\Gamma^\tq: \cX^\tq \to (0, +\infty)$ such that $\overline\gamma^\tq$ is $\overline\Gamma^\tq$-balanced in the sense of
		\Cref{def:ww-balance}.\ref{def:ww-balance-3}.
	\end{itemize}
\end{lemma}

\begin{proof}
	See Appendix~\ref{app:ww-balance}.
\end{proof}

In the special case where the placement order is trivial in the sense that $u_i \not\prec^\tq u_j$ for each $u_i, u_j \in \cU$, we obtain a closed-tandem variant of the original open Whittle network presented in Appendix~\ref{sec:w}.
In this case,
we have $\dep^\tq(x^\tq) = \support(x^\tq)$
for each $\tq \in \{\one, \two\}$
and $x^\tq \in \cX^\tq$
with $\cX^\tq = \{x \in \bN^n: x \le h\}$,
so that the closed tandem network
can indeed be seen as a closed variant
of the open model. 
In the remainder, when we will refer to a Whittle network in a closed-tandem context, we will always mean the extended version discussed in this section, with a possibly non-trivial placement order.

\subsubsection{Stationary distribution} \label{sec:ww-stationary}

\Cref{theo:ww-stationary} below shows that the \textsc{w}-\textsc{w} network model
introduced in \Cref{sec:ww-definition}
is reversible and has a product-form stationary distribution.

\begin{theorem} \label{theo:ww-stationary}
	The \gls{ctmc}
	defined by~\eqref{eq:ww-transition} on~$\cX$
	is irreducible and time-reversible,
	and its stationary distribution is given by
	\begin{align} \label{eq:ww-stationary}
		\piww(x^\one, x^\two)
		&= \frac1{\Aww} \overline\Gamma^\one(x^\one)
		\overline\Gamma^\two(x^\two),
		\quad \text{for each $(x^\one, x^\two) \in \cX$},
	\end{align}
	where $\Aww$ is the normalizing constant of the stationary distribution, given by
	\begin{align} \label{eq:ww-normalizing}
		\Aww
		&= \sum_{(x^\one, x^\two) \in \cX}
		\overline\Gamma^\one(x^\one) \overline\Gamma^\two(x^\two).
	\end{align}
\end{theorem}

\begin{proof}
	See Appendix~\ref{app:ww-stationary}.
\end{proof}

\subsection{Hybrid model ({\normalfont \textsc{p{\small\&}s}-\textsc{w}})} \label{sec:pw}

Our third and last model is a hybrid of
the \textsc{p{\small\&}s}-\textsc{p{\small\&}s} and \textsc{w}-\textsc{w} models:
part~$\one$ is a \gls{pands} queue,
and part~$\two$ is a Whittle network.
It again fits the general framework
described in \Cref{sec:high-level}.
We will use this \textsc{p{\small\&}s}-\textsc{w} model
to describe \textsc{fq}-\textsc{fcfs}-\textsc{rais} in \Cref{sec:fr}.

\subsubsection{Definition} \label{sec:pw-definition}

Consider a closed network consisting of $n + 1$ queues.
Part~$\one$ is a \gls{pands} queue
with a set $\cU = \{u_1, u_2, \ldots, u_n\}$ of token classes.
Part~$\two$ is a Whittle network of $n$ queues
also indexed by $\cU$.
For each $u_i \in \cU$, class-$u_i$ tokens
alternate between the \gls{pands} queue in part~$\one$
and queue~$u_i$ in part~$\two$.
The state of the \textsc{p{\small\&}s}-\textsc{w} model
will be called a \emph{midstate}
because it is also hybrid:
it has the form $(c^\one, x^\two)$,
where $c^\one = (c^\one_1, c^\one_2, \ldots, c^\one_{\ell^\one}) \in \cU^*$
is the microstate of the \gls{pands} queue in part~$\one$, and $x^\two = (x^\two_{u_1}, x^\two_{u_2}, \ldots, x^\two_{u_n})$
is the macrostate of the Whittle network in part~$\two$.
There are $h_i$ tokens of each class $u_i \in \cU$,
so that $|c^\one| + x^\two = h$,
with $h = (h_{u_1}, h_{u_2}, \ldots, h_{u_n})$.
Let $\spacepw$ denote the state space of the \textsc{p{\small\&}s}-\textsc{w}, which will be defined below.
The dynamics of the midstate over time
defines a \gls{ctmc}
with the following transitions out of each state
$(c^\one, x^\two) \in \spacepw$:
\begin{align} \label{eq:pw-transition}
	(c^\one, x^\two) \mapsto \left\{
	\begin{aligned}
		(\stt(c^\one, p),
		x^\two + e_{\cls(c^\one, p)})
		&~\text{\footnotesize at rate $\Delta\gamma^\one(c^\one_1, \ldots, c^\one_p)$, for all $p \in \{1, 2, \ldots, \ell^\one\}$}, \\
		((c^\one_1, \ldots, c^\one_{\ell^\one}, u_i), x^\two - e_{u_i})
		&~\text{\footnotesize at rate $\overline\gamma^\two_{u_i}(x^\two)$,
			for all $u_i \in \dep^\two(x^\two)$}.
	\end{aligned}
	\right.
\end{align}
The function $\dep^\two$ is as defined in \Cref{sec:high-level},
the functions $\stt$, $\cls$, and $\Delta\gamma^\one$
are as defined in \Cref{sec:pp} for part~$\one$
of the \textsc{p{\small\&}s}-\textsc{p{\small\&}s} model,
and the function $\overline\gamma^\two_{u_i}$
is as defined in \Cref{sec:ww} for part~$\two$ of the \textsc{w}-\textsc{w} model.
The first case in~\eqref{eq:pw-transition}
corresponds to a departure from part~$\one$,
which is a \gls{pands} queue.
Thus, if the transition is due to a service completion
in position~$p \in \{1, 2, \dots, \ell^\one\}$,
the new microstate of part~$\one$ is $\stt(c^\one, p)$,
and the departing token,
of class $u_i = \cls(c^\one, p) \in \cU$,
is added to queue~$u_i$ in part~$\two$.
The second case in~\eqref{eq:pw-transition} is a departure
at queue~$u_i$ of the Whittle network in part~$\two$: %,
a token is removed from this queue
and added to the \gls{pands} queue in part~$\one$ as a class-$u_i$ token.
We can now
show that the state space of the \textsc{p{\small\&}s}-\textsc{w} model
is given by
\begin{align} \label{eq:pw-space}
	\spacepw
	&\triangleq \left\{
	(c^\one, x^\two) \in \cC^\one \times \cX^\two:
	|c^\one| + x^\two = h
	\right\}
	= \bigcup_{x^\two \in \cX^\two}
	\cC^\one_{h - x^\two} \times \{x^\two\}.
\end{align}
More precisely, we can argue using \Cref{prop:pp-adherence}
that, if $(c^\one, x^\two) \in \spacepw$,
then the state reached after any transition of the form~\eqref{eq:pw-transition}
again belongs to~$\spacepw$.

\subsubsection{Stationary distribution} \label{sec:pw-stationary}

The following result is new, as our extended Whittle network
definition of \Cref{sec:ww} is new.
However, as observed in \Cref{rem:reversibility}, this result is not surprising.

\begin{theorem} \label{theo:pw-stationary}
	The \gls{ctmc}
	defined by~\eqref{eq:pw-transition} on $\spacepw$
	is irreducible,
	and its stationary distribution is given by
	\begin{align} \label{eq:pw-stationary}
		\pipw(c^\one, x^\two)
		&= \frac1{\Apw} \Gamma^\one(c^\one) \overline\Gamma^\two(x^\two),
		\quad \text{for each } (c^\one, x^\two) \in \spacepw,
	\end{align}
	where $\Apw$ is the normalizing constant, given by
	\begin{align} \label{eq:pw-normalizing}
		\Apw
		&=
		\sum_{(c^\one, x^\two) \in \spacepw}
		\Gamma^\one(c^\one) \overline\Gamma^\two(x^\two).
	\end{align}
\end{theorem}

\begin{proof}
	See Appendix~\ref{app:pw-stationary}.
\end{proof}

\subsection{Equivalence of the {\normalfont \textsc{p{\small\&}s}-\textsc{p{\small\&}s}}, {\normalfont \textsc{w}-\textsc{w}}, and {\normalfont \textsc{p{\small\&}s}-\textsc{w}} models} \label{eq:pp-ww-pw-equivalence}

\Cref{prop:universal-equivalence} below
is the foundation of our main results.
It shows the relationship between $\gamma^\tq$ and $\Gamma^\tq$
(functions of the microstate)
and $\overline\gamma^\tq$ and $\overline\Gamma^\tq$
(functions of the macrostate).
More specifically, this proposition shows that,
if $\gamma^\tq$ and $\overline\gamma^\tq$ are consistent
in the sense of~\eqref{eq:universal-equivalence-mu},
which states that the total departure rate under~$\gamma^\tq$ in each microstate
equals the total departure rate under~$\overline\gamma^\tq$ in the corresponding macrostate,
then the balance functions $\Gamma^\tq$ and $\overline\Gamma^\tq$
are also consistent in the sense of~\eqref{eq:universal-equivalence-Pi},
and vice versa.
As we will see in \Cref{theo:equivalence} below,
Condition~\eqref{eq:universal-equivalence}
implies that the \textsc{p{\small\&}s}-\textsc{p{\small\&}s}, \textsc{w}-\textsc{w}, and \textsc{p{\small\&}s}-\textsc{w} models
are equivalent,
in a sense similar to that of Appendix~\ref{sec:w-o-p-equivalence}.
This result will be applied multiple times
in the rest of the paper to show
the relationship between different queueing systems in the literature.

\begin{proposition}\label{prop:universal-equivalence}
	Consider
	a \textsc{p{\small\&}s}-\textsc{p{\small\&}s} model,
	a \textsc{w}-\textsc{w} model,
	and a \textsc{p{\small\&}s}-\textsc{w} model,
	following the same notation as in
	Sections~\ref{sec:pp}, \ref{sec:ww}, and \ref{sec:pw},
	respectively. In particular, we assume that (i) all three models share the sample placement order, (ii) the \textsc{p{\small\&}s}-\textsc{p{\small\&}s} and \textsc{p{\small\&}s}-\textsc{w} models share the same rate function in part~$\one$, and (iii) the \textsc{w}-\textsc{w} and \textsc{p{\small\&}s}-\textsc{w} models share the same rate function in part~$\two$.
	For each $\tq \in \{\one, \two\}$,
	the following statements are equivalent:
	\begin{subequations}
		\label{eq:universal-equivalence}
		\begin{align}
			\label{eq:universal-equivalence-mu}
			\gamma^\tq(c)
			&= \sum_{u_i \in \cU} \overline\gamma^\tq_{u_i}(x),
			&& \text{for each $c \in \cC^\tq$ and $x \in \cX^\tq$
				such that $|c| = x$}, \\
			\label{eq:universal-equivalence-Pi}
			\sum_{c \in \cC^\tq_{x}} \Gamma^\tq(c)
			&= \overline\Gamma^\tq(x),
			&& \text{for each $x \in \cX^\tq$}.
		\end{align}
	\end{subequations}
\end{proposition}

\begin{proof}
	See Appendix~\ref{app:universal-equivalence}.
\end{proof}

\Cref{theo:equivalence} below
shows that, under Condition~\eqref{eq:universal-equivalence},
the stationary distributions of the
\textsc{p{\small\&}s}-\textsc{p{\small\&}s}, \textsc{w}-\textsc{w},
and \textsc{p{\small\&}s}-\textsc{w} models exhibit a similar form of equivalence.
Together,
\Cref{prop:universal-equivalence}
and \Cref{theo:equivalence}
can be seen as
the counterpart for closed networks
of \Cref{prop:w-o-p-equivalence} in Appendix~\ref{app:primer}.
Equations~\eqref{eq:equality-stationary-pw-pp}
and~\eqref{eq:equality-stationary-ww-pw-pp}
are indeed closed variants of~\eqref{eq:w-o-p-equivalence-stationary}.
Equations~\eqref{eq:equality-rates-ww-pp-one}--%
\eqref{eq:equality-rates-pw-pp}
do not have counterparts
in \Cref{prop:w-o-p-equivalence},
but for \gls{oi} queues and Whittle networks,
an open variant was shown in \cite[Theorem~3.2]{C19-1}
(first for a special case in \cite[Theorem~2]{BC17}),
and a closed variant was shown in \cite[Sections~2.3 and~3.3]{C19-2}.

\begin{theorem} \label{theo:equivalence}
	Consider the same setting as in \Cref{prop:universal-equivalence}.
	Assume that~\eqref{eq:universal-equivalence} is satisfied
	and that the \gls{ctmc} associated with the
	\textsc{p{\small\&}s}-\textsc{p{\small\&}s} model
	is irreducible.
	Then, the following statements are true.
	\begin{itemize}
		\item Stationary distributions:
		For each $(c^\one, x^\two) \in \spacepw$,
		the stationary probability that the \gls{pands} queue in part~$\one$ is in
		microstate~$c^\one$
		is the same in the \textsc{p{\small\&}s}-\textsc{w} and \textsc{p{\small\&}s}-\textsc{p{\small\&}s} models, that is,
		\begin{align} \label{eq:equality-stationary-pw-pp}
			\pipw(c^\one, x^\two)
			&= \sum_{c^\two \in \cC^\two_{x^\two}} \pipp(c^\one, c^\two).
		\end{align}
		For each $(x^\one, x^\two) \in \cX$,
		the stationary probability of being in macrostate $(x^\one, x^\two)$
		is the same in the \textsc{p{\small\&}s}-\textsc{p{\small\&}s}, \textsc{w}-\textsc{w}, and \textsc{p{\small\&}s}-\textsc{w} models,
		that is,
		\begin{align} \label{eq:equality-stationary-ww-pw-pp}
			\piww(x^\one, x^\two)
			&= \sum_{c^\one \in \cC^\one_{x^\one}} \pipw(c^\one, x^\two)
			= \sum_{c^\one \in \cC^\one_{x^\one}} \sum_{c^\two \in \cC^\two_{x^\two}}
			\pipp(c^\one, c^\two).
		\end{align}
		\item Service rates in part~$\one$:
		For each $x^\one \in \cX^\one$ and $u_i \in \dep^\one(x^\one)$, we have,
		with $x^\two = h - x^\one$,
		\begin{align}
			\overline\gamma^\one_{u_i}(x^\one)
			\label{eq:equality-rates-ww-pp-one}
			&= \sum_{c^\one \in \cC^\one_{x^\one}}
			\sum_{c^\two \in \cC^\two_{x^\two}}
			\frac{\pipp(c^\one, c^\two)}{\piww(x^\one, x^\two)}
			\sum_{\substack{p = 1 \\ \cls(c^\one, p) = u_i}}^{\ell^\one}
			\Delta\gamma^\one(c^\one_1, \ldots, c^\one_p), \\
			\label{eq:equality-rates-ww-pw}
			&= \sum_{c^\one \in \cC^\one_{x^\one}}
			\frac{\pipw(c^\one, x^\two)}{\piww(x^\one, x^\two)}
			\sum_{\substack{p = 1 \\ \cls(c^\one, p) = u_i}}^{\ell^\one}
			\Delta\gamma^\one(c^\one_1, \ldots, c^\one_p).
		\end{align}
		The left-hand side of~\eqref{eq:equality-rates-ww-pp-one}
		is the departure rate from queue~$u_i$ in part~$\one$ of the \textsc{w}-\textsc{w} model,
		when the macrostate of part~$\one$ is $x^\one$.
		The right-hand side of~\eqref{eq:equality-rates-ww-pp-one}
		is the conditional expected departure rate of class~$u_i$ from part~$\one$
		in the \textsc{p{\small\&}s}-\textsc{p{\small\&}s} model,
		given that the macrostate of part~$\one$ is~$x^\one$.
		The right-hand side of~\eqref{eq:equality-rates-ww-pw}
		is the conditional expected departure rate of class~$u_i$ from part~$\one$
		in the \textsc{p{\small\&}s}-\textsc{w} model,
		given that the macrostate of part~$\one$ is~$x^\one$.
		\item Service rates in part~$\two$:
		For each $x^\two \in \cX^\two$ and $u_i \in \dep^\two(x^\two)$,
		we have, with $x^\one = h - x^\two$,
		\begin{align}
			\label{eq:equality-rates-ww-pp-two}
			\overline\gamma^\two_{u_i}(x^\two)
			&= \sum_{c^\one \in \cC^\one_{x^\one}}
			\sum_{c^\two \in \cC^\two_{x^\two}}
			\frac{\pipp(c^\one, c^\two)}{\piww(x^\one, x^\two)}
			\sum_{\substack{p = 1 \\ \cls(c^\two, p) = u_i}}^{\ell^\two}
			\Delta\gamma^\two(c^\two_1, \ldots, c^\two_p),  \\
			\label{eq:equality-rates-pw-pp}
			&= \sum_{c^\two \in \cC^\two_{x^\two}} 
			\frac{\pipp(c^\one, c^\two)}{\pipw(c^\one, x^\two)}
			\sum_{\substack{p = 1 \\ \cls(c^\two, p) = u_i}}^{\ell^\two}
			\Delta\gamma^\two(c^\two_1, \ldots, c^\two_p),
			\quad \text{for each $c^\one \in \cC^\one_{x^\one}$}.
		\end{align}
		The left-hand side of~\eqref{eq:equality-rates-ww-pp-two}
		is the departure rate from queue~$u_i$ in part~$\two$ of the \textsc{w}-\textsc{w} model and \textsc{p{\small\&}s}-\textsc{w} models,
		when the macrostate of part~$\two$ is $x^\two$.
		The right-hand sides of~\eqref{eq:equality-rates-ww-pp-two}
		and~\eqref{eq:equality-rates-pw-pp}
		are two different ways of writing
		the conditional expected departure rate of class~$u_i$ from part~$\two$ in the \textsc{p{\small\&}s}-\textsc{p{\small\&}s} model,
		given that the macrostate of part~$\two$ is~$x^\two$.
	\end{itemize}
\end{theorem}

\begin{proof}
	See Appendix~\ref{app:equivalence}.
\end{proof}

\section{No-queue systems} \label{sec:alis-rais}

We now apply the framework of \Cref{sec:closed-models} to analyze
a load-balancing setting in which each incoming job
is routed to a (single) idle compatible server upon arrival, if any,
otherwise the job is rejected and permanently lost.
We consider two load-balancing policies, called ALIS and RAIS,
that determine to which server an incoming job is routed,
in case the job finds multiple compatible idle servers.
The framework of \Cref{sec:closed-models}
is more powerful than what is strictly necessary to describe \textsc{nq}-{\small $\emptyset$}-\textsc{alis} and \textsc{nq}-{\small $\emptyset$}-\textsc{rais},
as these systems will use an empty swapping graph
(i.e., no placement order),
but the discussion will be a good introduction
to the models of \Cref{sec:fa-fr}.

\subsection{\normalfont \textsc{nq}-{\small $\emptyset$}-\textsc{alis}} \label{sec:alis}

We first consider
\textsc{nq}-{\small $\emptyset$}-\textsc{alis} (\Cref{sys:alis}).
Recall that \textsc{nq}-{\small $\emptyset$}-\textsc{alis} follows the general structure of \Cref{sys:skill-based}, with the specific rules that (i) a job finding no idle compatible server is rejected, and (ii) a job finding several idle compatible servers is assigned to the one that has been idle the longest.
We now
show that \textsc{nq}-{\small $\emptyset$}-\textsc{alis} can be described as a \textsc{w}-\textsc{p}{\small $\emptyset$}\textsc{s} model (symmetrical to the model of \Cref{sec:pw}) with an empty swapping graph $G^\swapping = (\cU, \emptyset)$, that is, a \textsc{w}-\textsc{oi} model.
We invite the reader to keep an eye on \Cref{fig:alis-example}, which illustrates this equivalence for the M-system of \Cref{sys:skill-based}.
A similar observation was made in~\cite{C19-1}.
In the equations in this section, we replace the $\whittle-\pands$ exponent with \alis{} to highlight that the results are specific to \textsc{nq}-{\small $\emptyset$}-\textsc{alis}.

\paragraph*{Model description}

\textsc{nq}-{\small $\emptyset$}-\textsc{alis} is described by a \textsc{w}-\textsc{p}{\small $\emptyset$}\textsc{s} model
with a set of token classes $\cU = \{u_1, u_2, \ldots, u_n\}$.
For each $u_i \in \cU$, there is a single class-$u_i$ token ($h_{u_i} = 1$)
called token~$u_i$.
We can see token~$u_i$ as a ``usage'' token granting access to server~$s_i$:
when a job is being served by server~$s_i$, token~$u_i$ is held by the job and is in part~$\one$;
when no job is being served by server~$s_i$,
token~$u_i$ is available and is in part~$\two$.
The swapping graph has no edges, so that part~$\one$ is a classical Whittle network
(the closed variant of the model of Appendix~\ref{sec:w}), and
part~$\two$ reduces to an \gls{oi} queue. Hence, by \Cref{def:pp-adherence} and~\eqref{eq:pp-state-space-1},
the state space
of the resulting \textsc{w}-\textsc{oi} model is given by
$
\spacealis
= \left\{
(x^\one, c^\two) \in \bN^n \times \cU^*:
x^\one_{u_i} + |c^\two|_{u_i} = 1
\right\}
$, which captures the fact that
each token~$u_i$ is in either part~$\one$ or part~$\two$.
In particular,
$\cX^{\one, \alis} = \cX^{\two, \alis} = \{0, 1\}^n$
is in bijection with the subsets of $\cU$,
and $\cC^{\two, \alis} = \{c^\two \in \cU^*: |c^\two|_{u_i} \in \{0, 1\} \text{ for each } u_i \in \cU\}$
is the set of all permutations of subsets of $\cU$.

The service rates in the Whittle network of part~$\one$ are defined in a very simple way:
for each $x^\one \in \{0, 1\}^n$ and $u_i \in \cU$,
we let $\overline\gamma^{\one, \alis}_{u_i}(x^\one) = \mu_{s_i}$ if $x^\one_{u_i} = 1$
and $\overline\gamma^{\one, \alis}_{u_i}(x^\one) = 0$ if $x^\one_{u_i} = 0$.
In other words, queue~$u_i$ in the Whittle network
is a single-server queue with service rate~$\mu_{s_i}$,
which mimics the operating of server~$s_i$.
One can verify that $\overline\gamma^{\one, \alis}$
is $\overline\Gamma^{\one, \alis}$-balanced with
\begin{align}
	\label{eq:gamma-bar-alis}
	\overline\Gamma^{\one, \alis}(x^\one)
	&= \prod_{u_i \in \cU} \left( \frac1{\mu_{s_i}} \right)^{x^\one_{u_i}}
	= \prod_{u_i \in \support(x^\one)} \frac1{\mu_{s_i}},
	\quad \text{for each } x^\one \in \{0, 1\}^n.
\end{align}

The rate function~$\gamma^{\two, \alis}$ of the \gls{oi} queue in part~$\two$
is generated by $G^{\two, \alis} = (\cU, \cT, \cE^{\two, \alis})$ and~$\lambda$,
where $\{u_i, t_k\} \in \cE^{\two, \alis}$
if and only if $\{t_k, s_i\} \in \cE^\sbqs$
and $\lambda = (\lambda_{t_1}, \lambda_{t_2}, \ldots, \lambda_{t_m})$, i.e.
\begin{align} \label{eq:alis-mutwo}
	\gamma^{\two, \alis}(c^\two)
	&= \sum_{t_k \in \cT} \lambda_{t_k} \ind \left\{ \sum_{u_i \in \cN^{G^{\two, \alis}}_{t_k}} |c^\two|_{u_i} > 0 \right\},
	\quad \text{for each $c^\two \in \cC^{\two, \alis}$},
\end{align}
Background about graph-based rate functions in the context of \gls{oi} and \gls{pands} queues can be found in Appendix~\ref{sec:o-graph-based-rate-functions}.
It follows that,
for each $(c^\two_1, \ldots, c^\two_{\ell^\two}, u_i) \in \cC^{\two, \alis}$,
\begin{align*}
	\Delta\gamma^{\two, \alis}(c^\two_1, \ldots, c^\two_{\ell^\two}, u_i)
	&= \sum_{t_k \in \cN^{G^{\two, \alis}}_{u_i}} \lambda_{t_k}
	\ind \left\{ \sum_{u_j \in \cN^{G^{\two, \alis}}_{t_k}} |c^\two|_{u_j} = 0 \right\}.
\end{align*}
The definition of~$\gamma^{\two, \alis}$
is consistent with the ALIS mechanism:
since token $u_i = c^\two_1$ has been available the longest,
it is seized by any incoming job compatible with server~$s_i$,
thus at rate $\sum_{t_k \in \cN^{G^{\two, \alis}}_{u_i}} \lambda_{t_k}$;
then token $u_j = c^\two_2$ is seized by any incoming job
compatible with server~$s_j$ but not with server~$s_i$,
thus at rate $\sum_{t_k \in \cN^{G^{\two, \alis}}_{u_j} \setminus \cN^{G^{\two, \alis}}_{u_i}} \lambda_{t_k}$;
etc.
The corresponding balance function is
\begin{align} \label{eq:alis-Pi}
	\Gamma^{\two, \alis}(c^\two)
	&= \prod_{p = 1}^{\ell^\two} \frac1{\gamma^{\two, \alis}(c^\two_1, \ldots, c^\two_p)},
	\quad \text{for each $c^\two \in \cC^{\two, \alis}$}.
\end{align}

\paragraph*{Stationary distribution}

The following result is a direct consequence of \Cref{theo:pw-stationary}.

\begin{corollary}
	The \gls{ctmc}
	describing the evolution of the state of \textsc{nq}-{\small $\emptyset$}-\textsc{alis}
	is irreducible, and its stationary distribution is given by
	\begin{align} \label{eq:alis-stationary}
		\pialis(x^\one, c^\two)
		&= \frac1{\Aalis}
		\left( \prod_{u_i \in \cU} \left( \frac1{\mu_{s_i}} \right)^{x^\one_{u_i}} \right)
		\Gamma^{\two, \alis}(c^\two),
		\quad \text{for each $(x^\one, c^\two) \in \spacealis$},
	\end{align}
	where $\Aalis$ is a normalizing constant.
\end{corollary}

This stationary distribution looks different from that derived in
\cite[Equation~(1) and Theorem~1]{AW12} (shown in~\eqref{eq:alis-equivalence} below)
because \cite{AW12} uses a different normalizing constant,
as specified below.
Equation~\eqref{eq:alis-equivalence}
is obtained more directly in~\cite{AW12} by casting
\textsc{nq}-{\small $\emptyset$}-\textsc{alis} as a loss \gls{oi} queue; in the following proposition, we show that~\eqref{eq:alis-stationary} and~\eqref{eq:alis-equivalence} are equivalent.

\begin{proposition} \label{prop:alis-equivalence}
	For each $(x^\one, c^\two) \in \spacealis$, we have
	\begin{align} \label{eq:alis-equivalence}
		\pialis(x^\one, c^\two)
		&= \frac1{\Balis} \prod_{p = 1}^{\ell^\two} \frac{\mu_{c^\two_p}}{\gamma^{\two, \alis}(c^\two_1, \ldots, c^\two_p)},
	\end{align}
	where $\Balis$ is a normalizing constant.
	Here, we make a slight abuse of notation by writing $\mu_{u_i}$ for $\mu_{s_i}$, for each $u_i \in \cU$.
\end{proposition}

\begin{proof}
	See Appendix~\ref{app:alis-equivalence}.
\end{proof}

\subsection{\normalfont \textsc{nq}-{\small $\emptyset$}-\textsc{rais}} \label{sec:rand}

We now turn to \textsc{nq}-{\small $\emptyset$}-\textsc{rais} (\Cref{sys:rais}).
This system also
follows the generic structure of \Cref{sys:skill-based}, with the additional rules that (i) a job finding no idle compatible server is rejected, and (ii) a job finding multiple idle compatible servers is assigned to one of these servers at random, according to state-dependent routing probabilities that will be specified later.
We now 
show that \textsc{nq}-{\small $\emptyset$}-\textsc{rais}
can be described by a \textsc{w}-\textsc{w} model
that is equivalent (in the sense of
\Cref{prop:universal-equivalence} and \Cref{theo:equivalence})
to the \textsc{w}-\textsc{oi} model of \Cref{sec:alis}.
The first part of the presentation (token classes, swapping graph, Whittle network in part~$\one$)
is identical to \Cref{sec:alis}, so we are brief.
In the equations in this section
we replace
the \textsc{\textsc{w}-\textsc{w}} exponent with \rais{} to highlight results that are specific to
\textsc{nq}-{\small $\emptyset$}-\textsc{rais}.
Some of our equivalence results
are
special cases of \cite{C19-1,C19-2}.

\paragraph*{Model definition}

Consider a \textsc{w}-\textsc{w} model with a set $\cU = \{u_1, u_2, \ldots, u_n\}$ of token classes.
For each $u_i \in \cU$, there is a single class-$u_i$ token called token~$u_i$.
The interpretation of token~$u_i$ is the same as in \Cref{sec:alis},
namely, it is a usage token held by jobs while they are being served by server~$s_i$.
The swapping graph of the \textsc{w}-\textsc{w} model is again empty,
so that by \Cref{def:adherence} and~\eqref{eq:state-space},
the state space is given by
$\spacerais = \{(x^\one, x^\two) \in \bN^n \times \bN^n:
x^\one_{u_i} + x^\two_{u_i} = 1 \text{ for each } u_i \in \cU\}$.
In addition, $\cX^{\one, \rais} = \cX^{\two, \rais} = \{0, 1\}^n$
are in bijection with the subsets of $\cU$.

The service rates in the Whittle network in part~$\one$
are the same as in \Cref{sec:alis}:
we again have $\overline\gamma^{\one, \rais}_{u_i}(x^\one) = \mu_{s_i}$ if $x^\one_{u_i} = 1$
and $\overline\gamma^{\one, \rais}_{u_i}(x^\one) = 0$ if $x^\one_{u_i} = 0$
for each $x^\one \in \{0, 1\}^n$,
so that $\overline\gamma^{\one, \rais}$ is balanced
by the function $\overline\Gamma^{\one, \rais} = \overline\Gamma^{\one, \alis}$ as specified in~\eqref{eq:gamma-bar-alis}.

Let us now specify the service rates in the Whittle network in part~$\two$.
For each $t_k \in \cT$, $u_i \in \cU$, and $x^\two \in \cX^{\two, \rais}$,
let $p_{t_k, u_i}(x^\two) \in [0, 1]$
denote the probability that
an incoming type-$t_k$ job is routed to server~$s_i$ upon arrival.
To fulfill the assumptions of our extended Whittle network definition in \Cref{sec:pw},
we assume that,
for each $x^\two \in \{0, 1\}^n$
and $t_k \in \cT$,
with $\cV = \{u_i \in \cU: s_i \in \cS \text{ and } \{t_k, s_i\} \in \cE^\sbqs\}$,
we have $p_{t_k, u_i}(x^\two) > 0$
if and only if
$u_i \in \cV \cap \support(x^\two)$,
and
$\sum_{u_i \in \cU \cap \support(x^\two)} p_{t_k, u_i}(x^\two) = 1$
if $\cV \cap \support(x^\two) \neq \emptyset$.
Given probabilities $p_{t_k, u_i}(x^\two)$, for all $t_k \in \cT$, $u_i \in \cU$, and $x^\two \in \cX^{\two, \rais}$, the function~$\overline\gamma^{\two, \rais}$
is given by
\begin{align*}
	\overline\gamma^{\two, \rais}_{u_i}(x^\two)
	&= \sum_{t_k \in \cT} \lambda_{t_k} p_{t_k, u_i}(x^\two),
	\quad \text{for each } u_i \in \cU, x^\two \in \{0, 1\}^n.
\end{align*}
However, as observed in~\cite{AHW10}, not all routing probabilities and corresponding rate functions will result in product-form stationary distributions.
In fact, as we see below, the rate function is uniquely determined by (i) the balance condition, and (ii) the prescribed total arrival rate. Routing probabilities producing that rate function
need not be unique.
Because the requisite rate function can be derived from the target stationary distribution, a natural approach is to first determine the rate function, then identify routing probabilities that yield the rate function. Adan et al.~\cite{AHW10} adopt this approach, showing that suitable routing probabilities can be found as the solution to a particular network flow problem. Theirs is an algorithmic approach that allows one to compute the routing probabilities for any given system, but
does not yield an explicit form in general. 
Our approach is similar to that of Adan et al.~\cite{AHW10} in that we begin by specifying a target rate function $\overline\gamma^{\two,\rais}$ that yields a product-form stationary distribution. However, our method to show the existence of the routing probabilities differs: we derive an explicit form using an equivalence between the closed networks describing \textsc{nq}-{\small $\emptyset$}-\textsc{alis} and \textsc{nq}-{\small $\emptyset$}-\textsc{rais}.

We now proceed to identify the target rate function $\overline\gamma^{\two, \rais}$.
We choose the rate function to be
balanced in the sense of \Cref{def:ww-balance},
so that the Whittle product-form result applies.
It must also satisfy
for each $x^\two \in \{0, 1\}^n$
and $\cV \subseteq \support(x^\two)$,
\begin{align}
	\label{eq:rais-leq}
	\sum_{u_i \in \cV} \overline\gamma^{\two, \rais}_{u_i}(x^\two)
	&\le
	\sum_{t_k \in \cT}
	\lambda_{t_k}
	1 \left\{
	\sum_{u_i \in \cN^{G^{\two, \rais}}_{t_k} \cap \cV}
	x^\two_{u_i}
	> 0
	\right\}
	\quad \text{if } \cV \subsetneq \support(x^\two), \\
	\label{eq:rais-eq}
	\sum_{u_i \in \cV} \overline\gamma^{\two, \rais}_{u_i}(x^\two)
	&=
	\sum_{t_k \in \cT}
	\lambda_{t_k}
	1 \left\{
	\sum_{u_i \in \cN^{G^{\two, \rais}}_{t_k} \cap \cV}
	x^\two_{u_i}
	> 0
	\right\}
	\quad \text{if } \cV = \support(x^\two).
\end{align}
where $G^{\two, \rais} \triangleq G^{\two, \alis}$;
recall that
$G^{\two, \alis} = (\cU, \cT, \cE^{\two, \alis})$
with $\{u_i, t_k\} \in \cE^{\two, \alis}$
if and only if $\{t_k, s_i\} \in \cE^\sbqs$.
Equation~\eqref{eq:rais-leq} guarantees that
the arrival rate to any given subset of idle servers
does not exceed the arrival rate of jobs that are compatible
with at least one of those servers.
Equation~\eqref{eq:rais-eq} says that
we do not reject a job if there is an idle compatible server: the left-hand side is the rate of accepted jobs, and the right-hand side is the arrival rate of jobs; the fact that both coincide shows that no job is rejected.

The existence of a balanced rate function that satisfies \eqref{eq:rais-leq}--\eqref{eq:rais-eq} is proved in \cite[Section~3]{AHW10}.
Alternatively,
\Cref{def:w-compatibility-graph}
and \Cref{prop:w-compatibility-graph} in Appendix~\ref{sec:w-examples},
allow us to see
directly that~\eqref{eq:rais-leq}
and~\eqref{eq:rais-eq}
are satisfied by
the $\overline\Gamma^{\two, \rais}$-balanced
rate function,
generated by
$G^{\two, \rais}$ and
$\lambda = (\lambda_{t_1}, \lambda_{t_2}, \ldots, \lambda_{t_m})$,
and given by the following recursion:
$\overline\Gamma^{\two, \rais}(0) = 1$, and
\begin{align} \label{eq:rais-overlinePitwo}
	\overline\Gamma^{\two, \rais}(x^\two)
	&= \frac
	{\displaystyle \sum_{u_i \in \support(x^\two)} \overline\Gamma^{\two, \rais}(x^\two - e_{u_i})}
	{\displaystyle \sum_{t_k \in \cT} \lambda_{t_k} 1 \left\{ \sum_{u_i \in \cN^{G^{\two, \rais}}_{t_k}}
		x^\two_{u_i} %x_{u_i}
		> 0 \right\}}
	\quad \text{for each } x^\two \in \{0, 1\}^n \setminus \{0\}.
\end{align}
It remains to show that there exist routing probabilities
that yield the rate function~$\overline\gamma^{\two, \rais}$.
As observed earlier,
existence of these routing probabilities
was shown indirectly in \cite{AHW10}
by solving a network flow problem.
We provide an alternative proof of
this statement
in \Cref{sec:alis-rais-equivalence}.

\paragraph*{Stationary distribution}

We now derive the stationary distribution
of the \textsc{w}-\textsc{w} model describing \textsc{nq}-{\small $\emptyset$}-\textsc{rais}.
The following result is a direct consequence of \Cref{theo:ww-stationary}.

\begin{corollary}
	The \gls{ctmc}
	describing the evolution of the state of \textsc{nq}-{\small $\emptyset$}-\textsc{rais}
	is irreducible and time-reversible,
	and its stationary distribution is given by
	\begin{align}
		\pirais(x^\one, x^\two)
		&= \frac1{\Arais}
		\left( \prod_{u_i \in \cU} \left( \frac1{\mu_{s_i}} \right)^{x^\one_{u_i}} \right)
		\overline\Gamma^{\two, \rais}(x^\two),
		\quad \text{ for each } (x^\one, x^\two) \in \spacerais,
	\end{align}
	where $\Arais$ is a normalizing constant.
\end{corollary}

As we did for \textsc{nq}-{\small $\emptyset$}-\textsc{alis},
we observe that
this stationary distribution looks different
from that of \cite[Equation~(4)]{AHW10} (shown in~\eqref{eq:rais-equivalence} below).
This is again due to a difference in the definition of the normalizing constant,
as shown in the next proposition.
Equation~\eqref{eq:rais-equivalence}
can also be derived more directly
by casting \textsc{nq}-{\small $\emptyset$}-\textsc{rais}
as a loss Whittle network.

\begin{proposition}
	For each $(x^\one, x^\two) \in \spacerais$, we have
	\begin{align} \label{eq:rais-equivalence}
		\pirais(x^\one, x^\two)
		&= \frac1\Brais
		\left( \prod_{u_i \in \support(x^\two)} \mu_{s_i} \right)
		\overline\Gamma^{\two, \rais}(x^\two),
	\end{align}
	where $\Brais$ is a normalizing constant.
\end{proposition}

\begin{proof}
	The proof is similar to that of \Cref{prop:alis-equivalence},
	hence it is omitted.
\end{proof}

\subsection{Equivalence of {\normalfont \textsc{nq}-{\small $\emptyset$}-\textsc{alis}} and {\normalfont \textsc{nq}-{\small $\emptyset$}-\textsc{rais}}} \label{sec:alis-rais-equivalence}

The purpose of this section is twofold.
First, we state formally that the \textsc{w}--\textsc{oi} model associated with the ALIS mechanism
and the \textsc{w}-\textsc{w} model associated with the RAIS mechanism
are equivalent,
in the sense of \Cref{prop:universal-equivalence} and \Cref{theo:equivalence}.
Second, we use this equivalence to
(i) construct routing probabilities for the RAIS mechanism,
and (ii) provide an alternative proof
that the rate function~$\overline\gamma^{\two, \rais}$
satisfies the inequality constraints~\eqref{eq:rais-leq}.

\begin{proposition} \label{prop:alis-rais-equivalence}
	The \textsc{w}-\textsc{oi} model associated with \textsc{nq}-{\small $\emptyset$}-\textsc{alis}
	and the \textsc{w}-\textsc{w} model associated with
	\textsc{nq}-{\small $\emptyset$}-\textsc{rais}
	are equivalent in the sense that
	they satisfy~\eqref{eq:universal-equivalence-mu}
	for each $\tq \in \{\one, \two\}$.
\end{proposition}

\begin{proof}
	See Appendix~\ref{app:alis-rais-equivalence}.
\end{proof}

\begin{theorem} \label{prop:rais-equivalence-alis}
	For each $u_i \in \cU$
	and $x^\two \in \{0, 1\}^n$, we have
	\begin{align} \label{eq:rais-routing}
		\overline\gamma^{\two, \rais}_{u_i}(x^\two)
		= \sum_{t_k \in \cT} \lambda_{t_k} p_{t_k, u_i}(x^\two),
	\end{align}
	where, for each $t_k \in \cT$, $u_i \in \cU$, and $x^\two \in \{0, 1\}^n$,
	\begin{align} \label{eq:rais-p_tk_ui}
		p_{t_k, u_i}(x^\two)
		&\triangleq \sum_{c^\two \in \cC^{\two, \alis}_{x^\two}}
		\frac{\pialis(x^\one, c^\two)}{\pirais(x^\one, x^\two)}
		\sum_{p = 1}^{\ell^\two}
		\ind \left\{ c^\two_p = u_i, t_k \in \cN^{G^{\two, \alis}}_{u_i} \setminus \bigcup_{q = 1}^{p-1} \cN^{G^{\two, \alis}}_{c^\two_q} \right\}.
	\end{align}
	Furthermore, the rate function~$\overline\gamma^{\two, \rais}$
	satisfies the inequality conditions~\eqref{eq:rais-leq}.
\end{theorem}

\begin{proof}
	See Appendix~\ref{app:rais-equivalence-alis}.
\end{proof}

\section{Finite-queue systems} \label{sec:fa-fr}

We again consider a load-balancing setting in which
each incoming job is routed to a single (idle compatible) server upon arrival,
but unlike \Cref{sec:alis-rais},
we also add a queue with finite buffer size for jobs that find no
idle compatible
server upon arrival.
With the introduction of this queue, we now also need to specify a scheduling rule that
defines
the order in which each server processes its compatible waiting jobs.
We employ FCFS scheduling and study \textsc{fq}-\textsc{fcfs}-\textsc{alis} and \textsc{fq}-\textsc{fcfs}-\textsc{rais}, i.e., SBQS~\ref{sys:fcfs-alis} and SBQS~\ref{sys:fcfs-rais},
using the framework of \Cref{sec:closed-models}.

\subsection{\normalfont \textsc{fq}-\textsc{fcfs}-\textsc{alis}} \label{sec:fa}

We first consider
\textsc{fq}-\textsc{fcfs}-\textsc{alis} (\Cref{sys:fcfs-alis}).
Recall that this system follows the generic structure of \Cref{sys:skill-based}, with the additional rules that (i) a type-$t_k$ job finding no idle compatible server is added to the queue as a waiting type-$t_k$ job if there are fewer than $h_{t_k}$ type-$t_k$ jobs waiting, (ii) a job finding multiple idle compatible servers is routed to the longest idling server, and (iii) if a server becomes idle and finds several compatible jobs waiting, it begins processing the compatible job that has been waiting the longest.
We recall the result of \cite[Section~6.1.1]{CD21}, that
\textsc{fq}-\textsc{fcfs}-\textsc{alis}
can be analyzed
using the \textsc{p{\small\&}s}-\textsc{p{\small\&}s} model.
In the following equations,
we replace
the $\pands-\pands$ superscript with \fcfsalis~to highlight results that are specific to \textsc{fq}-\textsc{fcfs}-\textsc{alis}.

\paragraph*{Model}

The system designated as \textsc{fq}-\textsc{fcfs}-\textsc{alis}
is described by a \textsc{p{\small\&}s}-\textsc{p{\small\&}s} model
with a set $\cW \cup \cU$ of token classes,
where $\cW = \{w_1, w_2, \ldots, w_m\}$
corresponds to waiting tokens,
and $\cU = \{u_1, u_2, \ldots, u_n\}$ to usage tokens.
There are $h_{w_k}$ class-$w_k$ tokens,
for each $w_k \in \cW$,
and $h_{u_i} = 1$ class-$u_i$ token
(called token~$u_i$), for each $u_i \in \cU$.
A type-$t_k$ job holds a class-$w_k$ token when it is waiting, prior to assignment to a server,
and a job holds token $u_i$
when it is being served by server~$s_i$.

The swapping graph is given by $G^\swapping = (\cW \cup \cU, \cE^\swapping)$ where $\cE^\swapping = \{\{w_k, u_i\}:$ $w_k \in \cW$, $u_i \in \cU$, and type-$t_k$ jobs are compatible with server~$s_i$$\}$.
In part~$\one$, we have $u_i \prec^\one w_k$
whenever job-type $t_k$ is compatible with server~$s_i$
in the sense that $\{t_k, s_i\} \in \cE^\sbqs$,
meaning that a server cannot become idle
if there are compatible jobs waiting.
Conversely, in part~$\two$, we have $w_k \prec^\two u_i$
whenever job-type $t_k$ is compatible with server~$s_i$,
meaning that a job cannot be kept waiting
if there are compatible servers idle.
For example, \Cref{fig:hasse} shows the placement order
associated with the M-system of \Cref{sys:skill-based},
upon relabeling classes $w_1, w_2, u_1, u_2, u_3$.
The microstate and macrostate spaces are thus:
\begin{align*}
	\Sigma^\fcfsalis
	&= \bigcup_{x^\one \in \cX^{\one, \fcfsalis}}
	(\cC^{\one, \fcfsalis}_{x^\one} \times \cC^{\two, \fcfsalis}_{h - x^\one}),
	&
	\cX^\fcfsalis
	&= \{(x^\one, h - x^\one): x^\one \in \cX^{\one, \fcfsalis} \},
\end{align*}
where $h = (h_{w_1}, \ldots, h_{w_m}, h_{u_1}, \ldots, h_{u_n})$, and
\begingroup
\allowdisplaybreaks
\begin{align}
	\label{eq:fcfs-alis-cXa}
	\cX^{\one, \fcfsalis} &= \left\{
	x^\one \in \bN^{n + m}:
	\begin{aligned}
		&\text{\small $x^\one_{u_i} \le 1$ for each $u_i \in \cU$;
		$x^\one_{w_k} \le h_{w_k}$ for each $w_k \in \cW$;} \\
		&\text{\small and $x^\one_{w_k} > 0$ implies $x^\one_{u_i} = 1$
		whenever $\{t_k, s_i\} \in \cE^\sbqs$}
	\end{aligned}
	\right\}, \\
	\label{eq:fcfs-alis-cXb}
	\cX^{\two, \fcfsalis} &= \left\{
	x^\two \in \bN^{n + m}:
	\begin{aligned}
		&\text{\small $x^\two_{u_i} \le 1$ for each $u_i \in \cU$;
		$x^\two_{w_k} \le h_{w_k}$ for each $w_k \in \cW$;} \\
		&\text{\small and $x^\two_{u_i} = 1$ implies $x^\two_{w_k} = h_{w_k}$ whenever $\{t_k, s_i\} \in \cE^\sbqs$}
	\end{aligned}
	\right\}, \\
	\label{eq:fcfs-alis-cCa}
	\cC^{\one, \fcfsalis}_{x^\one} &= \left\{
	c^\one \in (\cW \cup \cU)^*:
	\begin{aligned}
		&\text{\small $|c^\one| = x^\one$; $c^\one_p = u_i$ and $c^\one_q = w_k$ implies} \\
		&\text{\small $p < q$ whenever $\{t_k, s_i\} \in \cE^\sbqs$}
	\end{aligned}
	\right\}, \\
	\label{eq:fcfs-alis-cCb}
	\cC^{\two, \fcfsalis}_{x^\two} &= \left\{
	c^\two \in (\cW \cup \cU)^*:
	\begin{aligned}
		&\text{\small $|c^\two| = x^\two$; $c^\two_p = u_i$ and $c^\two_q = w_k$ implies} \\
		&\text{\small $p > q$ whenever $\{t_k, s_i\} \in \cE^\sbqs$}
	\end{aligned}
	\right\}.
\end{align}
\endgroup
For instance, the last condition
in the definition of~$\cX^{\one, \fcfsalis}$
captures the fact that,
if there are jobs of a given type waiting,
then all compatible servers are necessarily busy.
The second condition in the definition of~$\cC^{\one, \fcfsalis}_{x^\one}$
says that, in part~$\one$,
the usage tokens of a server
have to precede all compatible waiting tokens.

The rate function~$\gamma^{\one, \fcfsalis}$
of the \gls{pands} queue in part~$\one$
is generated by the bipartite graph $G^{\one, \fcfsalis}$ and an $n$-dimensional vector $\mu$, where
$G^{\one, \fcfsalis}
= (\cW \cup \cU, \cS, \cE^{\one, \fcfsalis})$
is such that
$\cN^{G^{\one, \fcfsalis}}_{w_k} = \cN^{G^\sbqs}_{t_k}$
for each $w_k \in \cW$
and $\cN^{G^{\one, \fcfsalis}}_{u_i} = \{s_i\}$
for each $u_i \in \cU$,
and $\mu = (\mu_{s_1}, \mu_{s_2}, \ldots, \mu_{s_n})$.
We obtain
\begin{multline} \label{eq:fcfs-alis-mua}
	\gamma^{\one, \fcfsalis}(c^\one)
	= \sum_{s_i \in \cS} \mu_{s_i} 1 \left\{
	|c^\one|_{u_i}
	+ \sum_{w_k \in \cN^{G^{\one, \fcfsalis}}_{s_i} \cap \cW} |c^\one|_{w_k}
	> 0
	\right\}
	= \sum_{s_i \in \cS} \mu_{s_i} |c^\one|_{u_i} \\
	\quad \text{for each $c^\one \in \cC^{\one, \fcfsalis}$}.
\end{multline}
The first expression is an immediate application
of \Cref{def:o-compatibility-graph} in Appendix~\ref{sec:o-graph-based-rate-functions}.
The second expression follows
by applying the definition of~$\cC^{\one, \fcfsalis}$.
It says that the departure rate from part~$\one$
is the sum of the speeds of the busy servers.

The rate function of the \gls{pands} queue in part~$\two$
is defined symmetrically, with the roles of
job types (resp.\ waiting tokens) and servers (resp.\ usage tokens) exchanged.
The rate function $\gamma^{\two, \fcfsalis}$ of the \gls{pands} queue in part~$\two$ is generated by $G^{\two, \fcfsalis}$ and $\lambda$, where $G^{\two, \fcfsalis} = (\cW \cup \cU, \cT, \cE^{\two, \fcfsalis})$
is such that $\cN^{G^{\two, \fcfsalis}}_{u_i} = \cN^{G^\sbqs}_{s_i}$
for each $u_i \in \cU$,
and $\cN^{G^{\two, \fcfsalis}}_{w_k} = \{t_k\}$
for each $w_k \in \cW$,
and $\lambda = (\lambda_{t_1}, \lambda_{t_2}, \ldots, \lambda_{t_m})$.
We obtain
\begin{align} \label{eq:fcfs-alis-mub}
	\gamma^{\two, \fcfsalis}(c^\two)
	&= \sum_{t_k \in \cT} \lambda_{t_k} 1\left\{
	|c^\two|_{w_k}
	+ \sum_{u_i \in \cN^{G^{\two, \fcfsalis}}_{t_k}} |c^\two|_{u_i}
	> 0
	\right\}
	= \sum_{t_k \in \cT} \lambda_{t_k} 1\left\{
	|c^\two|_{w_k} > 0
	\right\},
\end{align}
for each $c^\two \in \cC^{\two, \fcfsalis}$.
The first expression is again an immediate application
of \Cref{def:o-compatibility-graph}.
The second expression follows
by applying the definition of~$\cC^{\two, \fcfsalis}$.
It says that the total departure rate from part~$\two$ is the arrival rate in the SBQS of the job types with at least one available waiting token.

\paragraph*{Stationary distribution}

The stationary distribution follows directly
from \Cref{theo:pp-stationary}.

\begin{corollary}
	Assuming irreducibility, the stationary distribution of
	the \gls{ctmc} describing the dynamics of the microstate
	of the \textsc{p{\small\&}s}-\textsc{p{\small\&}s} model associated with
	\textsc{fq}-\textsc{fcfs}-\textsc{alis}
	is given by
	\begin{align} \label{eq:fcfs-alis-micro}
		\pifcfsalis(c)
		&= \frac1\Afcfsalis \Gamma^{\one, \fcfsalis}(c^\one) \Gamma^{\two, \fcfsalis}(c^\two),
		\quad \text{for each $c = (c^\one, c^\two) \in \Sigma^{\fcfsalis}$},
	\end{align}
	where $\Afcfsalis$ is a normalizing constant and, for each $\tq \in \{\one, \two\}$,
	the balance function~$\Gamma^{\tq, \fcfsalis}$ is defined on~$\cC^{\tq, \fcfsalis}$ as follows,
	with $\gamma^{\tq, \fcfsalis}$ given here by \eqref{eq:fcfs-alis-mua} and~\eqref{eq:fcfs-alis-mub}:
	\begin{align} \label{eq:fcfs-alis-Pi}
		\Gamma^{\tq, \fcfsalis}(c^\tq)
		= \prod_{p = 1}^{\ell^\tq} \frac1{\gamma^{\tq, \fcfsalis}(c^\tq_1, \ldots, c^\tq_p)},
		\quad \text{for each $c^\tq \in \cC^{\tq, \fcfsalis}$}.
	\end{align}
\end{corollary}

This distribution looks different from the one
derived in \cite[Theorem~2.3]{AKRW18}, where \textsc{iq}-\textsc{fcfs}-\textsc{alis} was introduced.
This is because \cite{AKRW18} considers a different state descriptor, which we refer to as the \emph{mesostate}
because it can be seen as an intermediate level of aggregation
between the microstate and the macrostate.
Compared to the microstate, the mesostate
forgets the positions of the server-usage tokens in part~$\one$
and of the waiting tokens in part~$\two$. 
One advantage of the mesostate is that because it does not track 
the waiting tokens in part~$\two$, 
the system can effectively contain
arbitrarily many tokens, thereby eliminating the need for a finite buffer in part~$\one$.
On the other hand, eliminating the positions of the server-usage tokens in part~$\one$ restricts the service process (i.e. the rate function in part~$\one$) by requiring
the departure rate of each token to be independent of its position in the queue, provided that the corresponding microstate is feasible.

To express the mesostate using the notation of this paper, we define $\res^\cW(c^\one)$ to be the restriction of the sequence~$c^\one$ to the classes in~$\cW$ for part $\one$, and $\res^\cU(c^\two)$ is defined similarly for part $\two$,
Thus, given a microstate $(c^\one, c^\two) \in \Sigma^\fcfsalis$,
the corresponding mesostate is given by $(d^\one, d^\two)$,
where $d^\one = \res^\cW(c^\one)$
and $d^\two = \res^\cU(c^\two)$. For each $w_k \in \cW$,
the number of class-$w_k$ %$t_k$
tokens in part~$\two$
is given implicitly by $h_{w_k} - |d^\one|_{w_k}$.
Similarly, for each $u_i \in \cU$,
the number of class-$u_i$ tokens (either 0 or 1) in part~$\one$
is given implicitly by $1 - |d^\two|_{u_i}$.
Thus, the mesostate contains enough information to recover the macrostate.
The state space of the mesostate can be derived
either from that of the microstate,
or from that of the macrostate:
\begin{align*}
	\spacemeso
	&= \left\{
	(d^\one, d^\two) \in \cW^* \times \cU^*:
	\begin{aligned}
		&\text{there exists $(c^\one, c^\two) \in \spacepp$ such that} \\
		&\text{$d^\one = \res^\cW(c^\one)$ and $d^\two = \res^\cU(c^\two)$}
	\end{aligned}
	\right\}, \\
	&= \bigcup_{(x^\one, x^\two) \in \cX^\fcfsalis}
	\left( \cD^{\one, \meso}_{x^\one} \times \cD^{\two, \meso}_{x^\two} \right),
\end{align*}
where
\begin{align*}
	\cD^{\one, \meso}_{x^\one}
	&= \left\{ d^\one \in \cW^*: |d^\one|_{w_k} = x^\one_{w_k} \text{ for each } w_k \in \cW \right\},
	&& \text{for each $x^\one \in \cX^{\one, \fcfsalis}$}, \\
	\cD^{\two, \meso}_{x^\two}
	&= \left\{ d^\two \in \cU^*: |d^\two|_{u_i} = x^\two_{u_i} \text{ for each } u_i \in \cU \right\},
	&& \text{for each $x^\two \in \cX^{\two, \fcfsalis}$}.
\end{align*}
By \cite[Theorem~2.3]{AKRW18}, the \gls{ctmc}
defined by the mesostate is irreducible
and has the following stationary distribution:
for each $(d^\one, d^\two) \in \spacemeso$,
\begin{align} \label{eq:fcfs-alis-meso}
	\pimeso(d^\one, d^\two)
	&= \frac1\Ameso \Gamma^{\one, \fcfsalis}(d^\one) \Gamma^{\two, \fcfsalis}(d^\two)
	\prod_{w_k \in \cW} {\lambda_{t_k}}^{|d^\one|_{w_k}}
	\prod_{u_i \in \cU} {\mu_{s_i}}^{|d^\two|_{u_i}}.
\end{align}
where $\Ameso$ is a normalizing constant.
\Cref{prop:fcfs-alis-micro-meso} below shows the relationship between
the stationary distribution of the microstate
and that of the mesostate.

\begin{remark}
	\Cref{prop:fcfs-alis-micro-meso} states that the stationary probability of mesostate $(d^{\one},d^{\two})$ is equal to the sum of the stationary probabilities of all microstates $(c^{\one},c^{\two})$ that are consistent with that mesostate. While this result may seem intuitively clear, the proof is surprisingly intricate. The challenge arises for two main reasons. First, there is a combinatorial explosion of the number of microstates consistent with a particular mesostate. Second, computing the sum is not merely a matter of counting this number of microstates, because the form of the balance functions $\Gamma^{\one, \fcfsalis}(c^\one)$ and $\Gamma^{\two, \fcfsalis}(c^\two)$ depend on the particular interleaving, in the microstate, of the tokens that are missing in the mesostate. The key insight that allows us to overcome the latter challenge is that we can reframe the microstate as the result of
	a sequence of insertions of tokens into the mesostate (Steps 1 and 2 of the proof). By indexing the tokens according to the order in which they are inserted into the mesostate, rather than the order in which they ultimately appear in the mesostate, we can then
	perform induction on the number of tokens that are inserted (Step 3 of the proof).
\end{remark}\

\begin{proposition} \label{prop:fcfs-alis-micro-meso}
	For \textsc{fq}-\textsc{fcfs}-\textsc{alis}, we have, for each $(d^\one, d^\two) \in \spacemeso$,
	\begin{align} \label{eq:fcfs-alis-micro-meso}
		\sum_{\substack{c \in \Sigma^\fcfsalis: \res^{\cW}(c^\one) = d^\one \\
				\text{and } \res^{\cU}(c^\two) = d^\two}}
		\pifcfsalis(c^\one, c^\two)
		&= \pimeso(d^\one, d^\two).
	\end{align}
\end{proposition}

\begin{proof}
	See Appendix~\ref{app:fcfs-alis-micro-meso}.
\end{proof}

\subsection{\normalfont \textsc{fq}-\textsc{fcfs}-\textsc{rais}} \label{sec:fr}

We now turn to \textsc{fq}-\textsc{fcfs}-\textsc{rais}  (\Cref{sys:fcfs-rais}).
Recall that this system
follows the generic structure of \Cref{sys:skill-based}, with the additional rules that (i) a type-$t_k$ job finding no compatible idle server is added to the queue as a waiting type-$t_k$ job if there are fewer than $h_{t_k}$ type-$t_k$ jobs waiting, (ii) a job finding multiple idle compatible servers is routed to one of these servers at random, according to state-dependent routing probabilities to be specified, and (iii) if a server becomes idle and finds several compatibles waiting, it begins processing the compatible job that has been waiting the longest.
While \textsc{iq}-\textsc{fcfs}-\textsc{rais} has been studied previously in the literature, our work is the first to show that \textsc{fq}-\textsc{fcfs}-\textsc{rais}
can be analyzed using a \textsc{p{\small\&}s}-\textsc{w} model.
We use this observation to show that
\textsc{fq}-\textsc{fcfs}-\textsc{rais}
is equivalent to
\textsc{fq}-\textsc{fcfs}-\textsc{alis},
where \textit{equivalence} is meant in the sense of \Cref{prop:universal-equivalence} and \Cref{theo:equivalence}.
We also use this observation to provide alternative proofs for some existing results, as well as extensions of \textsc{fq}-\textsc{fcfs}-\textsc{rais}.

\paragraph*{Model}

\textsc{fq}-\textsc{fcfs}-\textsc{rais} is described by
a \textsc{p{\small\&}s}-\textsc{w} model with
a set $\cW \cup \cU$ of token classes,
where $\cW = \{w_1, w_2, \ldots, w_m\}$
corresponds to waiting tokens,
and $\cU = \{u_1, u_2, \ldots, u_n\}$
to usage tokens.
There are again $h_{w_k}$ tokens of each class~$w_k \in \cW$,
held by type-$t_k$ jobs when they are waiting,
and $h_{u_i} = 1$ token of each class~$u_i \in \cU$,
held by a job when it is
being served by server~$s_i$.
The swapping graph and placement order
are the same as in \Cref{sec:fa}:
$u_i \prec^\one w_k$ and $u_i \succ^\two w_k$
for each $w_k \in \cW$ and $u_i \in \cU$
such that server~$s_i$ can serve type-$t_k$ jobs.

Recall that the state of a \textsc{p{\small\&}s}-\textsc{w} model
is described by a pair $(c^\one, x^\two)$,
where $c^\one = (c^\one_1, \ldots, c^\one_{\ell^\one}) \in (\cW \cup \cU)^*$
is the microstate of the \gls{pands} queue in part~$\one$,
and $x^\two = (x^\two_{w_1}, \ldots, x^\two_{w_m},$
$x^\two_{u_1}, \ldots, x^\two_{u_n}) \in \bN^{m + n}$
is the macrostate of the Whittle network in part~$\two$.
Since the \textsc{p{\small\&}s}-\textsc{w} model of this section
has the same placement order as the \textsc{p{\small\&}s}-\textsc{p{\small\&}s} model
associated with \textsc{fq}-\textsc{fcfs}-\textsc{alis},
the state spaces of the two systems are consistent.
The state space $\Sigma^\fcfsrais$ and the macrostate space $\cX^\fcfsrais$
are given by:
\begin{align*}
	\Sigma^\fcfsrais
	&= \bigcup_{x^\two \in \cX^{\two, \fcfsrais}}
	\cC^{\one, \fcfsrais}_{h - x^\two} \times \{x^\two\},
	&
	\cX^\fcfsrais
	&\triangleq \cX^\fcfsalis
	= \{(h - x^\two, x^\two): x^\two \in \cX^{\two, \fcfsrais}\},
\end{align*}
where $h = (h_{w_1}, \ldots, h_{w_m}, h_{u_1}, \ldots, h_{u_n})$, and
\begin{align*}
	\cC^{\one, \fcfsrais}_{x^\one}
	&\triangleq \cC^{\one, \fcfsalis}_{x^\one}
	= \left\{
	c^\one \in (\cW \cup \cU)^*:
	\begin{aligned}
		&\text{\footnotesize $|c^\one| = x^\one$; $c^\one_p = u_i$ and $c^\one_q = w_k$ implies} \\
		&\text{\footnotesize $p < q$ whenever $\{t_k, s_i\} \in \cE^\sbqs$}
	\end{aligned}
	\right\}, \\
	\cX^{\two, \fcfsrais}
	&\triangleq \cX^{\two, \fcfsalis}
	= \left\{
	x^\two \in \bN^{n + m}:
	\begin{aligned}
		&\text{\footnotesize $x^\two_{u_i} \le 1$ for each $u_i \in \cU$,
		$x^\two_{w_k} \le h_{w_k}$ for each $w_k \in \cW$,} \\
		&\text{\footnotesize and $x^\two_{u_i} = 1$ implies $x^\two_{w_k} = h_{w_k}$ whenever $\{t_k, s_i\} \in \cE^\sbqs$}
	\end{aligned}
	\right\}.
\end{align*}
It will be convenient to observe for later that, for each $x^\two \in \cX^{\two, \fcfsrais}$, we have by definition of $\prec^\two$ that $\dep^\two(x^\two) \cap \cU = \support(x^\two) \cap \cU$ (in particular, any element of $\cU$ that belongs to the support of $x^\two$ is necessarily maximal for $\prec^\two$), so that
\begin{align} \label{eq:support}
	\dep^\two(x^\two)
	&= \left( \support(x^\two) \cap \cU \right)
	\cup \left( \dep^\two(x^\two) \cap \cW \right).
\end{align}

The \gls{pands} queue in part~$\one$
is identical to the \gls{pands} queue
in part~$\one$ of the \textsc{p{\small\&}s}-\textsc{p{\small\&}s} model
describing
\textsc{fq}-\textsc{fcfs}-\textsc{alis}.
In particular, its rate function is again given by~\eqref{eq:fcfs-alis-mua}, capturing FCFS scheduling.

Let us now describe the departure process from part~$\two$.
Similarly to 
\textsc{nq}-{\small $\emptyset$}-\textsc{rais} in \Cref{sec:rand},
we proceed by first defining
a target departure rate function $\overline\gamma^{\two, \fcfsrais}$
that yields a product-form stationary distribution,
and then we specify routing 
probabilities that achieve this rate function.
We are looking for a balanced rate function $\overline\gamma^{\two, \fcfsrais}$
that satisfies the following:
for each $x^\two \in \cX^{\two, \fcfsrais}$,
%we have
\begin{align} \label{eq:fcfs-rais-t_k}
	\overline\gamma^{\two, \fcfsrais}_{w_k}(x^\two)
	&= \lambda_{t_k}
	\quad \text{for each $w_k \in \dep^\two(x^\two) \cap \cW$},
\end{align}
and for each $\cV \subseteq \support(x^\two) \cap \cU$,
\begin{align}
	\label{eq:fcfs-rais-leq}
	\sum_{u_i \in \cV} \overline\gamma^{\two, \fcfsrais}_{u_i}(x^\two)
	&\le
	\sum_{t_k \in \cT}
	\lambda_{t_k}
	1 \left\{
	\sum_{\substack{u_i \in \cV: \\ \{t_k, s_i\} \in \cE^\sbqs}}
	x^\two_{u_i} > 0
	\right\}
	\quad \text{if $\cV \subsetneq \support(x^\two) \cap \cU$}, \\
	\label{eq:fcfs-rais-eq}
	\sum_{u_i \in \cV} \overline\gamma^{\two, \fcfsrais}_{u_i}(x^\two)
	&=
	\sum_{t_k \in \cT}
	\lambda_{t_k}
	1 \left\{
	\sum_{\substack{u_i \in \cV: \\ \{t_k, s_i\} \in \cE^\sbqs}}
	x^\two_{u_i}
	> 0
	\right\}
	\quad \text{if $\cV = \support(x^\two) \cap \cU$}.
\end{align}
\Cref{prop:fcfs-rais-equivalence-rais}
and \Cref{coro:fcfs-rais-equivalence-rais}
below
show that the unique balanced
rate function~$\overline\gamma^{\two, \fcfsrais}$
that satisfies~\eqref{eq:fcfs-rais-t_k}, \eqref{eq:fcfs-rais-leq}, and \eqref{eq:fcfs-rais-eq}
is the rate function balanced by the function~$\overline\Gamma^{\two, \fcfsrais}$ defined as follows:
\begin{align} \label{eq:fcfs-rais-Pitwo}
	\overline\Gamma^{\two, \fcfsrais}(x^\two)
	&\triangleq \overline\Gamma^{\two, \rais}(\res^\cU(x^\two))
	\prod_{w_k \in \cW} \left( \frac1{\lambda_{t_k}} \right)^{x^\two_{w_k}},
	\quad \text{for each } x^\two \in \cX^{\two, \fcfsrais}.
\end{align}
Here, $\overline\Gamma^{\two, \rais}$ is the balance function
of part~$\two$ in the \textsc{w}-\textsc{w} model associated with
\textsc{nq}-{\small $\emptyset$}-\textsc{rais},
as defined in~\eqref{eq:rais-overlinePitwo},
and $\res^\cU(x^\two) \triangleq (x^\two_{u_1}, \ldots, x^\two_{u_n})$
for each \footnote{Observe that we overload the $\res^\cU$ function notation: in \Cref{sec:fa} it was applied to a microstate, while here it is applied to a macrostate; notation is consistent in the sense that $\res^\cU(x^\two) = |\res^\cU(c^\two)|$ for each $x^\two \in \cX^{\two, \fcfsrais}$ and $c^\two \in \cC^{\two, \fcfsalis}$ such that $x^\two = |c^\two|$.
	Also note that $\res^\cU(x^\two) \in \cX^{\two, \rais}$ for each $x^\two \in \cX^{\two, \fcfsrais}$,
	and conversely, for each $y^\two \in \cX^{\two, \rais}$,
	there exists $x^\two \in \cX^{\two, \fcfsrais}$ such that $y^\two = \res^\cU(x^\two)$;
	for instance, we can take $x^\two_{u_i} = y^\two_{u_i}$ for each $u_i \in \cU$
	and $x^\two_{w_k} = h_{w_k}$ for each $w_k \in \cW$.} $x^\two \in \cX^{\two, \fcfsrais}$.
\Cref{prop:fcfs-rais-equivalence-rais}
shows in particular that the rate function of
\textsc{fq}-\textsc{fcfs}-\textsc{rais}
is consistent with that of
\textsc{nq}-{\small $\emptyset$}-\textsc{rais}.
We deduce in \Cref{coro:fcfs-rais-equivalence-rais}
that~$\overline\gamma^{\two, \fcfsrais}$
satisfies the constraints~\eqref{eq:fcfs-rais-t_k}--\eqref{eq:fcfs-rais-eq},
and we also provide routing probabilities.

\begin{proposition} \label{prop:fcfs-rais-equivalence-rais}
	Let $\overline\gamma^{\two, \fcfsrais}$ denote
	the $\overline\Gamma^{\two, \fcfsrais}$-balanced
	rate function,
	where $\overline\Gamma^{\two, \fcfsrais}$
	is given by~\eqref{eq:fcfs-rais-Pitwo}. Then, for
	%For
	each $x^\two \in \cX^{\two, \fcfsrais}$, we have
	\begin{align}
		\label{eq:fcfs-rais-equivalence-rais-1}
		\overline\gamma^{\two, \fcfsrais}_{u_i}(x^\two)
		&= \overline\gamma^{\two, \rais}_{u_i}(\res^\cU(x^\two)),
		&& \text{for each } u_i \in \support(x^\two) \cap \cU, \\
		\label{eq:fcfs-rais-equivalence-rais-2}
		\overline\gamma^{\two, \fcfsrais}_{w_k}(x^\two)
		&= \lambda_{t_k},
		&& \text{for each } w_k \in \dep^\two(x^\two) \cap \cW.
	\end{align}
\end{proposition}

\begin{proof}
	See Appendix~\ref{app:prop-fcfs-rais-equivalence-rais}.
\end{proof}

\begin{corollary} \label{coro:fcfs-rais-equivalence-rais}
	Let $\overline\gamma^{\two, \fcfsrais}$ denote
	the $\overline\Gamma^{\two, \fcfsrais}$-balanced
	rate function,
	where $\overline\Gamma^{\two, \fcfsrais}$
	is given by~\eqref{eq:fcfs-rais-Pitwo}.
	The rate function~$\overline\gamma^{\two, \fcfsrais}$ satisfies the constraints
	\eqref{eq:fcfs-rais-t_k}--\eqref{eq:fcfs-rais-eq}.
	Furthermore, for each $x^\two \in \cX^{\two, \fcfsrais}$,
	we have
	\begin{align} \label{eq:fcfs-rais-routing}
		\overline\gamma^{\two, \fcfsrais}_{u_i}(x^\two)
		&= \sum_{t_k \in \cT} \lambda_{t_k} p_{t_k, u_i}(\res^\cU(x^\two)),
		\quad \text{for each } u_i \in \support(x^\two) \cap \cU,
	\end{align}
	where the functions $p_{t_k, u_i}$ for $t_k \in \cT$ and $u_i \in \cU$
	are as defined in~\eqref{eq:rais-p_tk_ui}.
\end{corollary}

\begin{proof}
	See Appendix~\ref{app:fcfs-rais-equivalence-rais}.
\end{proof}

\paragraph*{Stationary distribution}

We can now derive the stationary distribution
of the \textsc{p{\small\&}s}-\textsc{w} model describing
\textsc{fq}-\textsc{fcfs}-\textsc{rais}
from \Cref{theo:pw-stationary},
the general result about the \textsc{p{\small\&}s}-\textsc{w} model.

\begin{corollary}
	The \gls{ctmc} describing the dynamics of \textsc{fq}-\textsc{fcfs}-\textsc{rais}
	is irreducible, and its stationary distribution is given by
	\begin{align} \label{eq:fcfsrais-stationary}
		\pi^\fcfsrais(c^\one, x^\two)
		&= \frac1{K^\fcfsrais}
		\Gamma^{\one, \fcfsrais}(c^\one)
		\overline\Gamma^{\two, \fcfsrais}(x^\two),
		\quad \text{for each $(c^\one, x^\two) \in \Sigma^{\fcfsrais}$},
	\end{align}
	where
	$\Gamma^{\one, \fcfsrais}
	= \Gamma^{\one, \fcfsalis}$
	is given by~\eqref{eq:fcfs-alis-Pi},
	$\overline\Gamma^{\two, \fcfsrais}$
	is given by~\eqref{eq:fcfs-rais-Pitwo},
	and $K^\fcfsrais$ is the normalizing constant,
	given by
	\begin{align*}
		K^\fcfsrais
		&= \sum_{(c^\one, x^\two) \in \Sigma^{\fcfsrais}}
		\Gamma^{\one, \fcfsrais}(c^\one)
		\overline\Gamma^{\two, \fcfsrais}(x^\two).
	\end{align*}
\end{corollary}

Due to space constraints,
we omit the question of relating explicitly
the stationary distribution in~\eqref{eq:fcfsrais-stationary}
with the expression obtained in \cite[Theorem~2]{VAW12}
for a different state descriptor.

\subsection{Equivalence of {\normalfont \textsc{fq}-\textsc{fcfs}-\textsc{alis}} and {\normalfont \textsc{fq}-\textsc{fcfs}-\textsc{rais}}} \label{sec:fa-fr-equivalence}

As the reader may expect by now,
the \textsc{p{\small\&}s}-\textsc{p{\small\&}s} model
describing \textsc{fq}-\textsc{fcfs}-\textsc{alis}
and the \textsc{p{\small\&}s}-\textsc{w} model
describing \textsc{fq}-\textsc{fcfs}-\textsc{rais}
are equivalent,
in the sense of \Cref{prop:universal-equivalence} and \Cref{theo:equivalence}.
We prove this in \Cref{prop:fcfsalis-fcfsrais-equivalence} below.

\begin{proposition} \label{prop:fcfsalis-fcfsrais-equivalence}
	The \textsc{p{\small\&}s}-\textsc{p{\small\&}s} model
	associated with \textsc{fq}-\textsc{fcfs}-\textsc{alis}
	and the \textsc{p{\small\&}s}-\textsc{w} model
	associated with \textsc{fq}-\textsc{fcfs}-\textsc{rais}
	are equivalent in the sense that
	they satisfy
	$\gamma^{\one, \fcfsalis} = \gamma^{\one, \fcfsrais}$
	and~\eqref{eq:universal-equivalence-mu}
	for $\tq = \two$.
\end{proposition}

\begin{proof}
	See Appendix~\ref{app:fcfsalis-fcfsrais-equivalence}.
\end{proof}

\section{Extensions} \label{sec:extensions}

In this paper, we have shown that several core
systems (\textsc{nq}-{\small $\emptyset$}-\textsc{alis}, \textsc{nq}-{\small $\emptyset$}-\textsc{rais}, \textsc{fq}-\textsc{fcfs}-\textsc{alis}, and \textsc{fq}-\textsc{fcfs}-\textsc{rais}) can be analyzed using closed tandem combinations of \gls{pands} queues and Whittle networks. The present section concludes the paper and shows how 
our framework captures many SBQSs that generalize
the above-mentioned core systems
along several dimensions. Many of these extensions have not been covered by the literature so far, and we note that any combination of the extensions below can also be handled within the framework of this paper.

\paragraph*{Generalizing the service process}

The closed tandems considered in Sections~\ref{sec:alis-rais} and \ref{sec:fa-fr} are geared for modeling SBQSs in which
servers process jobs sequentially at a constant, server-specific rate. This assumption
can, however, be relaxed while retaining a product-form stationary distribution. Indeed, instead of serving jobs sequentially, servers may process jobs in parallel according to an extension of
BF,
leading to an extended Whittle network in part~$\one$, instead of the \gls{pands} queue used for FCFS. Alternatively, as we explore now, instead of server-specific rates, the closed tandem can employ any service rates that follow the order-independent conditions stipulated by \Cref{prop:rais-equivalence-alis}. An example of such a SBQS is the token-based central queue.

\begin{system}[Token-based central queue] 
	The token-based central queue introduced by \cite{ABDV21} is an \textsc{iq}-\textsc{fcfs}-\textsc{rais} system. Its distinctive feature is that servers (referred to as tokens in that paper) render service to jobs at rates that may depend on (i) the set of busy servers, and (ii) the order in which they became busy. Thus, the service rate function considered in~\cite{ABDV21} is not as simple as those considered in Sections~\ref{sec:alis-rais} and \ref{sec:fa-fr}, but still satisfies the more general order-independent service-rate conditions of Appendix~\ref{sec:o-definition} and \Cref{rem:oi-extension}.
	The analysis of \cite{ABDV21} showed that this SBQS leads to a product form.\hfill$\triangleleft$
\end{system}

This result is unsurprising in light of the present work, as finite-queue and no-queue variants of the token-based central queue each are amenable to modeling as a closed tandem of \gls{pands} queues and/or Whittle networks. Indeed, when  part-$\one$ is taken to constitute a \gls{pands} queue, one need not choose the rate function according to \eqref{eq:fcfs-alis-mua}, but may choose any rate function that satisfies the order-independent conditions imposed by the \gls{pands} queue. Therefore, finite-queue or no-queue variants of the token-based central queue fit within the framework of this paper. Moreover, while the token-based central queue is a RAIS-based system, a variant with an ALIS assignment regime is also covered in this framework, by having part $\two$ consist of a \gls{pands} queue rather than a Whittle network. To the best of our knowledge, these variants have not been studied in the literature so far. Through these extensions, the framework covers a variety of SBQSs with order-independent service rates, such as redundancy scheduling models with a cancel-on-complete mechanism (cf. \cite{G15}).

\paragraph*{Generalizing the arrival process}

In all SBQSs considered thus far, we assume that jobs of each type $t_k \in \cT$ arrive  according to an independent Poisson process. We considered both no-queue systems (Section~\ref{sec:alis-rais}) and finite-queue systems. As explained previously, one can convert a no-queue system into a finite-queue system by introducing additional tokens, namely waiting tokens, into the closed tandem of relevant queues. In the same vein, the  maximum allowable queue length is governed by the number of waiting tokens introduced.

For the ALIS models, the fixed arrival rates per job type in the SBQS are incorporated into the rate function of the OI or \gls{pands} queue in part~$\two$ of the closed tandem. Indeed, for the model with no queue, \eqref{eq:alis-mutwo} aggregates the arrival rates of all job types for which a corresponding usage token is present in part~$\two$ of the tandem (i.e., for which a compatible server is available so that an arrival can be accommodated). For the finite-queue model, \eqref{eq:fcfs-alis-mub} essentially does the same, but aggregates not only the arrival rates of job types for which a corresponding usage token is present in part~$\two$, but also those for which a waiting token is present in part~$\two$ (i.e., for which a waiting spot is available). The current framework however, also allows for the modeling of SBQSs with more general arrival processes, such as the following system.

\begin{system}[Level-dependent arrival rates]
	An SBQS with \emph{level-dependent arrival rates}  adheres to the properties of either \textsc{nq}-{\small $\emptyset$}-\textsc{alis} or \textsc{fq}-\textsc{fcfs}-\textsc{alis}. Compared to the \glspl{sbqs} studied in our paper,
	the per-type arrival rates may depend on the
	numbers of waiting tokens and compatible servers.
	For example, the arrival rate of a job type may decrease as the availability of waiting capacity or compatible servers decreases.\hfill$\triangleleft$
\end{system}

An SBQS with level-dependent arrival rates fits within the current framework. Indeed, the rate function in part~$\two$ of the closed tandem may be generalized while the product-form nature of the system is preserved, provided that they satisfy the order-independent conditions as given in Appendix~\ref{sec:o} for the \gls{oi} queue or \gls{pands} queue. Therefore, not only does the the current framework cover an SBQS with level-dependent arrival rates, but also covers many other ALIS-based SBQSs with state-dependent arrival rates, so far unstudied in the literature. 

Establishing the product-form nature of SBQSs with a RAIS mechanism and generalized state-dependent arrival rates is, however, more intricate. For the RAIS models with constant per-type arrival rates considered in this paper, to ensure the product-form nature of the SBQS, we found that routing probabilities $p_{t_k, u_i}(x^\two)$ can be found such that \eqref{eq:rais-leq} and \eqref{eq:rais-eq} 
(resp.\ \eqref{eq:fcfs-rais-leq} and \eqref{eq:fcfs-rais-eq}) are satisfied for the no-queue (resp.\ finite-queue) variant.
Generalizing this analysis to RAIS models with state-dependent arrival rates would require modifying the right-hand sides of these equations, which would then depend on $x^\two$ in more ways than just through $\cV$. One would subsequently need to establish the existence of routing probabilities along the lines of \Cref{prop:rais-equivalence-alis}. While this should be possible in many cases, it will not be possible for every conceivable state-dependent arrival-rate function. This is unsurprising, since in the ALIS case, the product-form nature may not be retained either if %in case 
the rate function in part $\two$ does not satisfy the OI conditions.

\paragraph*{Generalizing the token dynamics}
In the \gls{pands} queues of \Cref{sec:alis-rais,sec:fa-fr}, either zero swaps could occur (then the \gls{pands} queues degenerate to OI queues), or at most one swap could occur.
The former case captures no-queue
systems, the modeling of which only requires usage tokens, whereas the latter captures finite-queue systems,
where waiting tokens and usage tokens need to be distinguished. However, the
framework presented in this paper permits the use of \gls{pands} queues with any number of swaps per transition. Therefore, our framework can be used to model other SBQSs with more intricate mechanisms, such as the following.

\begin{system}[Multi-stage waiting approach]
	In contrast to the systems
	considered thus far, which have a single buffer for all jobs, a SBQS may have a multi-stage waiting approach.
	A SBQS with a two-stage waiting approach, for example, is one in which all jobs first join a general queue,  and when a job reaches the front of this queue, it is then assigned to a server-specific queue according to its compatibility constraints. Such a mechanism may occur, e.g., in a service system where the  compatibility constraints of jobs are not known upon arrival,
	but are instead revealed throughout the waiting process. The number of ``assignment layers'' need not be restricted to two. For instance, an SBQS with a three-stage waiting approach is one where, after the general buffer, a job waits in a buffer specific to a server subcluster before joining a server-specific buffer.
	\hfill$\triangleleft$
\end{system}

The SBQS with a two-stage waiting approach may still be modeled with a single swap per \gls{pands} transition by introducing multiple usage tokens per server, such that a server always works on the oldest
job holding a usage token corresponding to that server. All other jobs holding usage tokens of the same type are then understood to have joined that server's specific buffer. 

When considering a SBQS with $n>2$ waiting stages,  the model also requires at least $n$ token classes.
The resulting \gls{pands} queue has an $n$-partite swapping graph, where part~$i$ of the swapping graph is connected to parts~$i-1$ and $i+1$, for each $i \in \{2, \ldots, n-1\}$.
When all buffers in the system are fully occupied, this will lead to a \gls{pands} transition with $n-1$ swaps as a server releases a server-specific token, which is then taken by a job holding a subcluster-specific token. The release of this subcluster-specific token then propagates further, eventually releasing a general waiting buffer token to part $\two$ of the closed tandem. This idea is exploited, for example, in the distributed-processing protocols studied in \cite[Section 6.2]{CD21}.

Generalization along the dimension of token dynamics is not limited the extension of multi-stage waiting approaches, but can be applied to many more extensions, such as the following system.

\begin{system}[Priority mechanism]
	In a SBQS where there are servers with equal sets of compatible job types,
	one may differentiate the servers in terms of priority. For example, for two such servers, one may distinguish between a primary server and a secondary server, where the secondary server is the one idling whenever there is only work for one of the two servers. If both servers are busy and the primary server completes its current job, it will take over service of the job currently at the secondary server. The secondary server may then take a new job into service if there is one available, or start idling. This mechanism can be applied to any number of servers.\hfill$\triangleleft$
\end{system}

The closed-tandem framework of this paper allows us to model SBQSs with a priority mechanism by altering the edges in the swapping graph of the \gls{pands} queues in the closed tandem. For two servers with the same sets of compatible job types,
we add an edge between the usage token types of the primary server and the secondary server in the swapping graph of part $\one$, so that when the primary server completes service, the (usage token of the) primary server takes the position of the (usage token of the) secondary server, if the latter is in service. This mechanism ensures that the secondary server becomes idle before the primary server. If part $\two$ is also a \gls{pands} queue, the reverse occurs, ensuring that the primary server becomes busy before the secondary server.

\paragraph*{Infinite-queue (IQ) systems}

A natural direction for future work is to extend our results to IQ systems. Indeed, our focus throughout the paper has been on NQ systems (\textsc{nq}-{\small $\emptyset$}-\textsc{alis} and \textsc{nq}-{\small $\emptyset$}-\textsc{rais}) and FQ systems (\textsc{fq}-\textsc{fcfs}-\textsc{alis} and \textsc{fq}-\textsc{fcfs}-\textsc{rais}), while several related works have addressed IQ systems; see for instance~\cite{AW14,AKRW18} for \textsc{iq}-\textsc{fcfs}-\textsc{alis} and \cite{VAW12} for \textsc{iq}-\textsc{fcfs}-\textsc{rais}. A priori, our closed-tandem-network structure in \Cref{sec:closed-models} precludes the analysis of IQ systems, as a closed network contains finitely many customers/tokens. However, we believe that the mesostate representation of \Cref{sec:fa} can be generalized to other systems: the key idea is to avoid explicitly counting the waiting tokens in part $\two$, which may be present in infinite numbers, while still capturing the rest of the customers using the classical state descriptor. If the customers present in infinite numbers satisfy specific conditions regarding the placement order (they are maximal for $\preceq^\one$, i.e., minimal for $\preceq^\two$) and the rate function (their service rate) is the same in all achievable states, we can define an equivalent of the mesostate so that the dynamics remain Markovian and, under an appropriate positive-recurrence condition, the stationary distribution has a product form extending those of~\cite{AW14,AKRW18,VAW12}. The added value of our closed-tandem-network viewpoint, compared to the literature, is that it provides a principled way of generalizing the \textsc{fq}/\textsc{iq}-\textsc{fcfs}-\textsc{alis} and \textsc{fq}/\textsc{iq}-\textsc{fcfs}-\textsc{rais} systems.

%\bibliography{paper}

\appendix

\section{Primer on open queueing models} \label{app:primer}

The analysis in the present paper has three important open queueing models as buiding blocks:  Order-Independent (OI) queues, Pass-and-swap (P\&S) queues, and Whittle networks. Each of these models has been shown in the literature to have a product-form stationary measure. Here, we give an overview of the main results known in literature for these models. This section follows the notation of Section \ref{sec:notation}.

\subsection{Order-independent (OI) queues} \label{sec:o}

The first model we consider is an \gls{oi} queue. As we will see soon, the name ``order-independent'' refers to the fact that the total departure rate from the queue is independent of the arrival order of customers that are currently in the queue.
For a more comprehensive reference about \gls{oi} queues, see \cite{K11}.

\subsubsection{Definition} \label{sec:o-definition}

In an \gls{oi} queue,
the evolution over time of the microstate defines a \gls{ctmc}, while the stochastic process defined by the macrostate does not have the Markov property in general.
As detailed below, the \gls{ctmc} corresponding to the evolution of the microstate has the following transitions out of each microstate $c = (c_1, c_2, \ldots, c_\ell) \in \cU^*$:
\begin{align*}
	c \mapsto \begin{cases}
		(c_1, \ldots, c_\ell, u_i)
		&\text{at rate $\lambda_{u_i}$, for each $u_i \in \cU$}, \\
		(c_1, \ldots, c_{p-1}, c_{p+1}, \ldots, c_\ell)
		&\text{at rate $\Delta\gamma(c_1, \ldots, c_p)$,
			for each $p \in \{1, 2, \ldots, \ell\}$}.
	\end{cases}
\end{align*}
The first case in this equation says that
class-$u_i$ customers arrive to the queue
according to a Poisson process with rate $\lambda_{u_i}$,
where it is assumed that $\lambda_{u_i} > 0$.
The second case says that
the departure rate of the customer in position~$p$ in microstate~$(c_1, c_2, \ldots, c_\ell)$
is given by $\Delta\gamma(c_1, \ldots, c_p)$,
where the function $\Delta\gamma: \cU^* \to [0, +\infty)$
satisfies some properties listed in the next paragraph.

For each $c = (c_1, c_2, \ldots, c_\ell) \in \cU^*$,
let $\gamma(c)$ denote the total departure rate in microstate~$c$, that is,
\begin{align*}
	\gamma(c_1, c_2, \ldots, c_\ell)
	&= \sum_{p = 1}^\ell \Delta\gamma(c_1, c_2, \ldots, c_p),
	\quad \text{for each $c \in \cU^*$}.
\end{align*}
The function~$\gamma: \cU^* \to [0, +\infty)$ is called the \emph{rate} function.
In order for the queue to be called \gls{oi},
the functions~$\gamma$ and~$\Delta\gamma$ have to satisfy
the following three properties:
\begin{enumerate}
	\item As already highlighted by notation,
	the completion rate of the customer in position~$p$
	does not depend on the customers in position~$p+1$ or beyond,
	and is thus given by
	\begin{align*}
		\Delta\gamma(c_1, \ldots, c_p)
		&= \gamma(c_1, \ldots, c_p) - \gamma(c_1, \ldots, c_{p-1}),
		~ \text{for each $c \in \cU^*$ and $p \in \{1, 2, \ldots \ell\}$,}
	\end{align*}
	with the convention that
	$(c_1, \ldots, c_{p-1}) = \varnothing$ if $p = 1$.
	In particular, the function~$\Delta\gamma$
	is entirely specified by the rate function~$\gamma$.
	\item The rate function~$\gamma$
	is \emph{order-independent} in the sense that
	\begin{align}
		\label{eq:o-oi-condition}
		\text{$\gamma(c) = \gamma(d)$ for each $c, d \in \cU^*$
			such that $|c| = |d|$}.
	\end{align}
	That is, two microstates associated with the same macrostate lead to the same total completion rate. Said differently, the total completion rate in the queue may depend on the number of customers of each class, but not on their arrival order.
	\item $\gamma(\varnothing) = 0$,
	and $\gamma(c) > 0$ for each $c \in \cU^* \setminus \{\varnothing\}$.
\end{enumerate}
Combining properties~1 and~2, we obtain that
the completion rate $\Delta\gamma(c_1, c_2, \ldots, c_p)$
of the customer in position~$p$
only depends on its own class~$c_p$
and on the number of customers of each class
in positions~$1$ to~$p-1$,
but not on their arrival order.

\subsubsection{Stationary distribution}

\Cref{prop:o-stationary} below establishes
the product-form nature of the \gls{oi} queue.

\begin{proposition}[Theorem~2.2 in \cite{K11}] \label{prop:o-stationary}
	The \gls{ctmc} defined by the evolution over time of the microstate of the \gls{oi} queue admits the following product-form stationary measures:
	\begin{align}
		\label{eq:o-stationary}
		\pio(c)
		&= \pio(\varnothing) \Gamma(c) \prod_{u_i \in \cU} {\lambda_{u_i}}^{|c|_{u_i}},
		\quad \text{for each $c \in \cU^*$},
	\end{align}
	where $\pio(\varnothing)$ is a positive real number,
	and the so-called \emph{balance function} $\Gamma: \cU^* \to (0, +\infty)$ is given by
	\begin{align}
		\label{eq:o-balance-function}
		\Gamma(c)
		&= \prod_{p = 1}^\ell \frac1{\gamma(c_1, \ldots, c_p)},
		\quad \text{for each $c \in \cU^*$},
	\end{align}
	with the convention that $\Gamma(\varnothing) = 1$.
	This Markov chain is positive recurrent
	if and only if
	\begin{align}
		\Ao &\triangleq \sum_{c \in \cU^*} \Gamma(c)
		\prod_{u_i \in \cU} {\lambda_{u_i}}^{|c|_{u_i}} < +\infty,\label{eq:Go}
	\end{align}
	in which case its stationary distribution is given by~\eqref{eq:o-stationary} with $\pio(\varnothing) = \frac1{\Ao}$.
\end{proposition}

\subsubsection{Graph-based rate functions} \label{sec:o-graph-based-rate-functions}

In \Cref{def:o-compatibility-graph} below,
we introduce a broad family of rate functions
that will play a fundamental role throughout the paper.
Each such rate function is characterized by a $(G, \phi)$ pair,
where $G$ is a bipartite graph and $\phi$ a vector.
\Cref{def:o-compatibility-graph} aims to formalize
a pattern
found in several works from the literature;
its practical meaning should become clear in \Cref{ex:o1,ex:o2} below,
which go through two applications from the literature.

\begin{definition} \label{def:o-compatibility-graph}
	Let $G = (\cU, \cV, \cE)$ be a bipartite graph,
	with $\cU = \{u_1, u_2, \ldots, u_n\}$ and
	$\cV = \{v_1, v_2, \ldots, v_m\}$,
	such that $\cN^G_{u_i} \neq \emptyset$ for each $u_i \in \cU$
	Also let $\phi = (\phi_{v_k})_{v_k \in \cV} \in (0, +\infty)^m$ be a vector.
	We define the rate function $\gamma^{G, \phi}: \cU^* \to [0, +\infty)$
	generated by $G$ and $\phi$ as follows:
	for each $c = (c_1, c_2, \ldots, c_\ell) \in \cU^*$,
	\begin{align} \label{eq:o-compatibility-graph}
		\gamma^{G, \phi}(c_1, c_2, \ldots, c_\ell)
		&= \sum_{v_k \in \bigcup_{p = 1}^\ell \cN^G_{c_p}} \phi_{v_k}
		= \sum_{v_k \in \cV} \phi_{v_k} \ind \left\{ \sum_{u_i \in \cN^G_{v_k}} |c|_{u_i} > 0 \right\}.
	\end{align}
	As a consequence, we have,
	for each $c = (c_1, c_2, \ldots, c_\ell) \in \cU^*$ and $u_i \in \cU$,
	\begin{align*}
		\Delta\gamma^{G, \phi}(c_1, c_2, \ldots, c_\ell, u_i)
		= \sum_{v_k \in \cN^G_{u_i} \setminus \bigcup_{p = 1}^\ell \cN^G_{c_p}} \phi_{v_k}
		= \sum_{v_k \in \cN^G_{u_i}} \phi_{v_k} \ind \left\{ \sum_{u_j \in \cN^G_{v_k}} |c|_{u_j} = 0 \right\}.
	\end{align*}
\end{definition}

\begin{example} \label{ex:o1}
	The following model was introduced in~\cite{G15}
	for an arbitrary compatibility graph.
	Consider the M-system in \Cref{sys:skill-based},
	with job types $\cT = \{t_1, t_2\}$
	and servers $\cS = \{s_1, s_2, s_3\}$.
	Type-$t_k$ jobs arrive according to a Poisson process with rate~$\lambda_{t_k}$,
	for each $t_k \in \{t_1, t_2\}$.
	Each type-$t_1$ job (resp.\ type-$t_2$ job)
	replicates itself over servers~$s_1$ and~$s_2$ (resp.\ $s_2$ and~$s_3$),
	consistently with the edges in the compatibility graph of~\Cref{fig:skill-based}.
	For each $s_i \in \{s_1, s_2, s_3\}$,
	server~$s_i$ processes its replicas in \gls{fcfs} order,
	and the service time of a replica at server~$s_i$
	is exponentially distributed with rate~$\mu_{s_i}$,
	irrespective of the service time of the job's other replica.
	A job is completed whenever one of its replicas is completed,
	in which case all other replicas of this job are immediately canceled.
	This mechanism is called redundancy cancel-on-complete.
	
	This system can be described by an \gls{oi} queue as follows.
	Each customer in the \gls{oi} queue corresponds to a job in the M-system,
	and the set of customer classes in the \gls{oi} queue is $\cT = \{t_1, t_2\}$,
	corresponding to the job types in the M-system.
	The microstate of the \gls{oi} queue gives the sequence of job types in the system,
	ordered by arrival time.
	This \gls{oi} queue has
	its rate function~$\gamma^{G^\M, \mu}$
	generated by~$G^\M$, the M-system's compatibility graph discussed in \Cref{sys:skill-based}, and $\mu = (\mu_{s_1}, \mu_{s_2}, \mu_{s_3})$.
	Applying \Cref{def:o-compatibility-graph}, we obtain,
	for each $(c_1, c_2, \ldots, c_\ell) \in \cT^*$,
	\begin{align}
		\label{eq:o-ex}
		\gamma^{G^\M, \mu}(c_1, c_2, \ldots, c_\ell)
		&= \mu_{s_1} \ind \left\{ |c|_{t_1} > 0 \right\}
		+ \mu_{s_2} \ind \left\{ |c|_{t_1} + |c|_{t_2} > 0 \right\}
		+ \mu_{s_3} \ind \left\{ |c|_{t_2} > 0 \right\}, \\
		\nonumber
		\Delta\gamma^{G^\M, \mu}(c_1, c_2, \ldots, c_\ell, t_1)
		&= \mu_{s_1} \ind \left\{ |c|_{t_1} = 0 \right\}
		+ \mu_{s_2} \ind \left\{ |c|_{t_1} + |c|_{t_2} = 0 \right\}, \\
		\nonumber
		\Delta\gamma^{G^\M, \mu}(c_1, c_2, \ldots, c_\ell, t_2)
		&= \mu_{s_2} \ind \left\{ |c|_{t_1} + |c|_{t_2} = 0 \right\}
		+ \mu_{s_3} \ind \left\{ |c|_{t_2} = 0 \right\}.
	\end{align}
	The first equation says that
	the total departure rate from the queue
	is the sum of the service rates of the servers
	that have at least one replica in their queue.
	The second (resp.\ third) equation says that
	the departure rate of a type-$t_1$ (resp.\ type-$t_2$) job
	is the sum of the service rates of the servers
	where this job has sent a replica,
	but no other job earlier in the queue has.\hfill$\triangleleft$
\end{example}

\begin{example} \label{ex:o2}
	Let us now consider
	the \textsc{nq}-{\small $\emptyset$}-\textsc{alis} system
	introduced in \cite{AW12}
	and already described in \Cref{sys:alis}.
	This system will be discussed
	in full generality in \Cref{sec:alis},
	but for now
	we again focus on the M-system
	with two job types $t_1$, and $t_2$
	and three servers $s_1$, $s_2$, and $s_3$.
	For each $t_k \in \{t_1, t_2\}$,
	type-$t_k$ jobs arrive according to a Poisson process
	with rate $\lambda_{t_k}$.
	The service time of a job at server~$s_i \in \{s_1, s_2, s_3\}$
	is exponentially distributed with rate $\mu_{s_i}$.
	There are two major differences with \Cref{ex:o1}:
	(i) each job is only assigned to one compatible server
	immediately upon arrival (no replication),
	and (ii) if an incoming type-$t_1$ (resp.\ $t_2$) job arrives
	while servers~$s_1$ and~$s_2$ (resp.\ $s_2$ and $s_3$) are both busy,
	this job is rejected and permanently lost.
	If an incoming type-$t_1$ (resp.\ $t_2$) job
	finds servers $s_1$ and~$s_2$ (resp.\ $s_2$ and $s_3$) both idle,
	it is assigned to the server that has been idle the longest
	(hence the name \gls{alis}).
	
	This system can be described by an \gls{oi} \emph{loss} queue as follows.
	Customers in the \gls{oi} queue correspond to \emph{servers} in the M-system.
	The queue microstate describes the sequence of idle servers,
	in the order they became idle.
	Thus a customer leaves the queue if the corresponding server becomes busy,
	and it enters the queue if the corresponding server becomes idle.
	Class-$s_i$ customers arrive according to a Poisson process with rate $\mu_{s_i}$,
	and an incoming class-$s_i$ customer is lost
	if the queue already contains a class-$s_i$ customer;
	this captures the fact that server $s_i$ is already idle and cannot simultaneously be idle a second time.
	Since there are only three servers, we can enumerate the set~$\cC$ of all microstates:
	$\varnothing$,
	$(s_i)$ for $s_i \in \cS = \{s_1, s_2, s_3\}$,
	$(s_i, s_j)$ for $s_i \in \cS$ and $s_j \in \cS \setminus \{s_i\}$,
	and $(s_i, s_j, s_k)$ for $s_i \in \cS$, $s_j \in \cS \setminus \{s_i\}$,
	and $s_k \in \cS \setminus \{s_i, s_j\}$.
	This \gls{oi} queue has the rate
	function~$\gamma^{G^\alis, \lambda}$
	generated by the following graph~$G^\alis$ and vector~$\lambda$:
	$G^\alis = (\cS, \cT, \cE^\alis)$
	with $\cE^\alis = \{ \{s_1, t_1\}, \{s_2, t_1\}, \{s_2, t_2\}, \{s_3, t_2\} \}$,
	and $\lambda = (\lambda_{t_1}, \lambda_{t_2})$.
	Note that, in the definition of~$G^\alis$, the order of $\cS$ and $\cT$ is swapped compared to~$G^\M$ in \Cref{ex:o1}.
	Applying \Cref{def:o-compatibility-graph}, we obtain,
	for each $(c_1, c_2, \ldots, c_\ell) \in \cC$,
	\begin{align*}
		\gamma^{G^\alis, \lambda}(c_1, c_2, \ldots, c_\ell)
		&= \lambda_{t_1} \ind \left\{ |c|_{s_1} + |c|_{s_2} > 0 \right\}
		+ \lambda_{t_2} \ind \left\{ |c|_{s_2} + |c|_{s_3} > 0 \right\}, \\
		\Delta \gamma^{G^\alis, \lambda}(c_1, c_2, \ldots, c_\ell, s_1)
		&= \lambda_{t_1} \ind \left\{ |c|_{s_1} + |c|_{s_2} = 0 \right\}, \\
		\Delta \gamma^{G^\alis, \lambda}(c_1, c_2, \ldots, c_\ell, s_2)
		&= \lambda_{t_1} \ind \left\{ |c|_{s_1} + |c|_{s_2} = 0 \right\}
		+ \lambda_{t_2} \ind \left\{ |c|_{s_2} + |c|_{s_3} = 0 \right\}, \\
		\Delta \gamma^{G^\alis, \lambda}(c_1, c_2, \ldots, c_\ell, s_3)
		&= \lambda_{t_2} \ind \left\{ |c|_{s_2} + |c|_{s_3} = 0 \right\}.
	\end{align*}
	Observe that $|c|_{s_i} \in \{0, 1\}$ for each $c \in \cC$ and $s_i \in \cS$.
	The first equation says that an incoming type-$t_1$ (resp.\ type-$t_2$) job
	enters the system (i.e., begins service) if and only if~$s_1$ or~$s_2$ (resp.\ $s_2$ or $s_3$) is idle.
	The second equation says that
	server~$s_1$ becomes busy
	if a type-$t_1$ job arrives
	and server~$s_2$ has not been idle longer than server~$s_1$;
	the third and fourth equations have a similar interpretation.
	This ALIS model satisfies the customer loss constraints as defined in~\cite{BK96}, and hence its stationary distribution is given by restricting~\eqref{eq:o-stationary} to the truncated state space~$\cC$. In \Cref{sec:alis}, we will give an alternative model for the \gls{alis} system, as a closed tandem of two queues, instead of a single loss queue.\hfill$\triangleleft$
\end{example}

\subsection{Pass-and-swap (P\&S) queues} \label{sec:p}

We now consider an extension of \gls{oi} queues
called \gls{pands} queues~\cite{CD21,DG24}.

\subsubsection{Definition}

Like in Appendix~\ref{sec:o}, we let
$\cU = \{u_1, u_2, \ldots, u_n\}$ denote a finite set of customer classes,
$\lambda_{u_1}, \lambda_{u_2}, \ldots, \lambda_{u_n}$ their arrival rates,
and $\gamma: \cU^* \to [0, +\infty)$ a rate function that is order-independent (i.e., that satisfies~\eqref{eq:o-oi-condition}) and positive everywhere except at $\varnothing$.
The completion rate of the customer in position~$p \in \{1, 2, \ldots, \ell\}$ in microstate $c = (c_1, c_2, \ldots, c_\ell) \in \cU^*$ is again $\Delta\gamma(c_1, c_2, \ldots, c_p)$ but, in general, the service completion of this customer leads to the departure of a \emph{different} customer.
More specifically, the \gls{ctmc} defined by the evolution of the microstate over time has the following transitions out of each state~$c = (c_1, c_2, \ldots, c_\ell) \in \cU^*$:
\begin{align*}
	c \mapsto \begin{cases}
		(c_1, \ldots, c_\ell, u_i)
		&\text{at rate $\lambda_{u_i}$, for each $u_i \in \cU$}, \\
		\stt(c, p)
		&\text{at rate $\Delta\gamma(c_1, \ldots, c_p)$,
			for each $p \in \{1, 2, \ldots, \ell\}$}.
	\end{cases}
\end{align*}
The first case is identical to the \gls{oi} queue.
In the second case,
the function $\Delta\gamma$ satisfies
the same properties as in the \gls{oi} queue,
but the destination microstate $(c_1, \ldots, c_{p-1}, c_{p+1}, \ldots, c_\ell)$
has been replaced with $\stt(c, p)$.
The function~$\stt: \bigcup_{\ell = 1}^{+\infty} (\cU^\ell \times \{1, 2, \ldots, \ell\}) \to \cU^*$, defined in the next paragraph, is such that
$\stt(c, p)$ contains one customer less than microstate~$c$,
i.e., $|\stt(c, p)| = |c| - e_{u_i}$ for some $u_i \in \support(|c|)$.

Consider an undirected graph $G^\swapping = (\cU, \cE^\swapping)$
that we will call the \emph{swapping graph} of the \gls{pands} queue.
For each $u_i, u_j \in \cU$,
we say that classes~$u_i$ and~$u_j$
can be swapped with one another
if and only if $\{u_i, u_j\} \in \cE^\swapping$,
that is, nodes $u_i$ and $u_j$ are neighbors in~$G^\swapping$.
Now, for each $c = (c_1, c_2, \ldots, c_\ell) \in \cU^*$
and $p_1 \in \{1, 2, \ldots, \ell\}$, we let
\begin{align} \label{eq:p-pass-and-swap}
	\begin{aligned}
		\stt(c, p_1)
		=& (c_1, \ldots, c_{p_1 - 1},
		c_{p_1 + 1}, \ldots, c_{p_2 - 1}, c_{p_1},
		c_{p_2 + 1}, \ldots, c_{p_3 - 1}, c_{p_2}, \\
		&\quad c_{p_3 + 1}, \ldots, c_{p_4 - 1}, c_{p_3}, c_{p_4 + 1},
		\ldots,
		c_{p_k - 1}, c_{p_{k-1}}, c_{p_k + 1},
		\ldots, c_{\ell}),
	\end{aligned}
\end{align}
and $\cls(c, p_1) = c_{p_k}$,
where $p_2, p_3, \ldots, p_k$ are defined recursively by
\begin{align*}
	p_{q+1} = \min\left\{ p \in \{p_q + 1, \ldots, \ell\}: \{c_{p_q}, c_p\} \in \cE^\swapping \right\},
	\quad \text{for each $q \in \{1, 2, \ldots, k-1\}$},
\end{align*}
and $k$ denotes the smallest integer such that
$\{c_{p_k}, c_p\} \notin \cE^\swapping$
for each
$p \in \{p_k + 1, \ldots, \ell\}$.
Here, \cls~stands for class, and \stt~for state.
In this way, in a transition from microstate~$c$ to microstate~$\stt(c, p_1)$,
the customer in position~$p_1$ replaces the customer in position~$p_2$,
which is the first customer it can be swapped with after position~$p_1$;
in turn, the customer in position~$p_2$
replaces the customer in position~$p_3$,
which is the first customer it can be swapped with after position~$p_2$;
and so on.
The customer in position~$p_k$, of class $\cls(c, p_1) = c_{p_k}$,
leaves the queue because
it does not find a subsequent customer with which it can be swapped.
Therefore, the integer~$k$ represents the total number of customers
involved into the transition:
$k = 1$ means that the customer originally in position $p_1$
leaves without finding another customer with which to swap,
so that $\stt(c, p_1) = (c_1, \ldots, c_{p_1 - 1}, c_{p_1 + 1}, \ldots, c_\ell)$
and $\cls(c, p_1) = c_{p_1}$;
on the contrary, $k = \ell - p_1 + 1$ means that
all customers starting from position~$p_1$ are involved,
each of them taking the position of the next customer in the queue,
so that the customer in position~$\ell$ eventually leaves,
$\stt(c, p_1) = (c_1, \ldots, c_{\ell-1})$, and
$\cls(c, p_1) = c_{p_k} = c_\ell$.

The name ``pass-and-swap'' comes from the fact that we can see this mechanism as if each customer ``passes'' along the queue until it finds a customer of a compatible class, in which case it ``swaps'' position with this customer.
When the swapping graph is empty, we have $\stt(c, p) = (c_1, c_2, \ldots, c_{p-1}, c_{p+1}, \ldots, c_\ell)$ and $\cls(c, p) = c_p$ for each $c = (c_1, c_2, \ldots, c_\ell) \in \cU^*$ and $p \in \{1, 2, \ldots, \ell\}$, so that the \gls{pands} queue evolves like the original \gls{oi} queue.

\begin{example} \label{ex:p}
	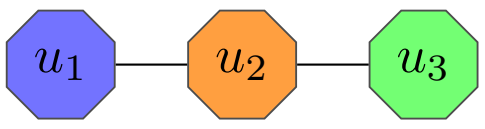
\begin{figure}[ht!]
		\centering
		\begin{tikzpicture}[scale=1.2]
			\node[token, fill=blue!55] (1) at (0, 0) {$u_1$};
			\node[token, fill=orange!75] (2) at (1, 0) {$u_2$};
			\node[token, fill=green!55] (3) at (2, 0) {$u_3$};
			\draw[-] (1) -- (2) -- (3);
		\end{tikzpicture}
		\caption{A swapping graph}
		\label{fig:p-swapping-graph}
	\end{figure}
	Consider a \gls{pands} queue
	with the set~$\cU = \{u_1, u_2, u_3\}$ of customer classes.
	The arrival rates are given by
	$\lambda_{u_1}$, $\lambda_{u_2}$, and $\lambda_{u_3}$.
	Assume that the rate function $\gamma: \cU^* \to [0, +\infty)$
	is such that only the first customer of each class
	receives a positive service rate,
	i.e., $\Delta\gamma(c_1, c_2, \ldots, c_\ell) > 0$
	if and only if $|(c_1, c_2, \ldots, c_{\ell - 1})|_{c_\ell} = 0$.
	In addition, this queue's swapping graph is shown in \Cref{fig:p-swapping-graph}:
	$G^\swapping = (\cU, \cE^\swapping)$
	with $\cE^\swapping = \{ \{u_1, u_2\}, \{u_2, u_3\} \}$;
	i.e.,
	classes~$u_1$ and~$u_3$ can swap with class~$u_2$ but not with one another.
	Thus, the transitions out of microstate
	$c = (u_3, u_2, u_3, u_1, u_1, u_2)$ are as follows:
	\begin{itemize}
		\item There is a transition to state~$(u_3, u_2, u_3, u_1, u_1, u_2, u_i)$ at rate
		$\lambda_{u_i}$,
		for each $u_i \in \{u_1, u_2, u_3\}$.
		\item The first class-$u_3$ customer (in position~$1$) completes service,
		at rate $\Delta\gamma(u_3)$:
		there is a transition to microstate
		$\stt(c, 1) = (u_3, u_2, u_1, u_1, u_3)$
		with a departure of class $\cls(c, 1) = u_2$.
		Indeed, the class-$u_3$ customer that completes service
		replaces the class-$u_2$ customer in position~2,
		which replaces the class-$u_3$ customer in position~3,
		which replaces the class-$u_2$ customer in last position.
		\item The first class-$u_2$ customer (in position~2) completes service,
		at rate $\Delta\gamma(u_3, u_2)$:
		There is a transition to state
		$\stt(c, 2) = (u_3, u_2, u_1, u_1, u_3)$
		with a departure of class $\cls(c, 2) = u_2$.
		\item The first class-$u_1$ customer (in position~4) completes service,
		at rate $\Delta\gamma(u_3, u_2, u_3, u_1)$:
		There is a transition to state
		$\stt(c, 4) = (u_3, u_2, u_3, u_1, u_1)$
		with a departure of class $\cls(c, 4) = u_2$.
	\end{itemize}
	Not all three completion transitions lead to the same state,
	but they all do so via a departure of the same customer
	(the last one, of class~$u_2$).
	Note that this is not necessarily true in general.
	Observe that the rate function~$\gamma$
	may itself be generated by a $(G, \phi)$-pair
	where $G = (\cU, \cV, \cE)$ is a bipartite graph and $\phi$ a vector,
	as in \Cref{def:o-compatibility-graph},
	in which case the swapping graph~$G^\swapping$
	is not to be confused with the graph~$G$.\hfill$\triangleleft$
\end{example}

\begin{remark} \label{rem:oi-extension}
	The definitions of \gls{oi} and \gls{pands} queues are slightly more general: the total departure rate $\gamma(c)$ in microstate~$c$ can be multiplied by a positive factor $\eta(\ell)$ that only depends on the queue length~$\ell$; see \cite{BKK95} and \cite[Remark~1]{CD21}. We decided to ignore this factor to simplify notation and because it does not play a role in the applications of \Cref{sec:alis-rais,sec:fa-fr}, but the results of \Cref{sec:closed-models} and Appendix~\ref{app:primer}
	can be adapted to include this multiplicative factor.
\end{remark}

\subsubsection{Stationary distribution}

\Cref{prop:p-stationary} below shows that the stationary distribution of a \gls{pands} queue is the same as that of the corresponding \gls{oi} queue. In particular, the stationary distribution of a \gls{pands} queue does not depend on its swapping graph.

\begin{proposition}[Theorem~2 in \cite{CD21}] \label{prop:p-stationary}
	The results of \Cref{prop:o-stationary} remain valid if we replace ``\gls{oi} queue'' with ``\gls{pands} queue''.
\end{proposition}

\begin{proof}
	We provide a sketch of the proof, as an intermediary result will be useful in \Cref{sec:closed-models}. The full proof can be found in \cite{CD21}.
	The proposition entails that
	the \gls{ctmc} underlying the evolution of the \gls{pands} queue's microstate over time admits the following product-form stationary measures:
	\begin{align}
		\label{eq:p-stationary}
		\pip(c)
		&= \pip(\varnothing) \Gamma(c) \prod_{u_i \in \cU} {\lambda_{u_i}}^{|c|_{u_i}},
		\quad \text{for each $c \in \cU^*$},
	\end{align}
	where $\Gamma(c) = \prod_{p = 1}^\ell \frac1{\gamma(c_1, \ldots, c_p)}$, so that $\Gamma(\varnothing) = 1$ and $\pip(\varnothing)$ is a positive real number.
	In case the queue is stable, we have that the measure $\pip(c)$
	satisfies
	$\pip(\varnothing) = \frac{1}{\Ap}$, where $\Ap = \Ao$, with $\Ao$ given in \eqref{eq:Go} is the stationary distribution.
	
	Recall that a service completion at position $p$ in any microstate $d$ occurs at rate $\Delta\gamma(d_1,\ldots,d_p) = \gamma(d_1,\ldots,d_p)-\gamma(d_1,\ldots,d_{p-1})$. To establish \eqref{eq:p-stationary}, we show that the
	candidate %given
	stationary measures satisfy the following two sets of partial balance equations for the above-mentioned CTMC:
	\begin{enumerate}
		\item The job departure outflow of any microstate $c=(c_1,\ldots,c_\ell)\in\cU^*$ equals the job arrival inflow:
		\begin{equation}
			\pip(c)\gamma(c)
			= \pip(c_1,\ldots,c_{\ell-1})\lambda_{c_\ell},
			\qquad c\ne\varnothing.
			\label{eq:p-balance-departures}
		\end{equation}
		\item The class-$u_i$ job arrival outflow of any state $c$ equals the class-$u_i$ job departure inflow:
		\begin{equation}
			\pip(c)\lambda_{u_i}
			=
			\sum_{d\in\cU^{\ell+1}}
			\sum_{\substack{p = 1 \\ \stt(d, p) = c, \\ \cls(d, p) = u_i}}^{\ell + 1}
			\pip(d)\Delta\gamma(d_1,\ldots,d_p),
			\qquad u_i\in\cU.
			\label{eq:p-balance-arrivals}
		\end{equation}
	\end{enumerate}
	It is easy to verify that \eqref {eq:p-stationary} satisfies \eqref{eq:p-balance-departures}. To verify \eqref{eq:p-balance-arrivals}, observe that
	$\stt(d, p) = c$ and $\cls(d, p) = u_i$
	implies $|d|=|c|+e_{u_i}$. Hence, substitution of \eqref{eq:p-stationary} and cancellation of the common arrival-rate factors reduce \eqref{eq:p-balance-arrivals} to the identity
	\begin{equation}
		\Gamma(c)
		=
		\sum_{d\in\cU^{\ell+1}}
		\sum_{\substack{p = 1 \\ \stt(d, p) = c, \\ \cls(d, p) = u_i}}^{\ell + 1}
		\Gamma(d)\Delta\gamma(d_1,\ldots,d_p),    
		\label{eq:p-induction-identity}
	\end{equation}
	This identity holds for every $\ell\ge0$ and coincides with
	Equation~(14) of \cite{CD21},
	where our functions $\Gamma$ and $\gamma$ correspond to the functions $\Phi$ and $\mu$ in their notation.
	Appendix~A of \cite{CD21}
	provides an induction proof for this identity. The proof is based on an argument that enumerates incoming transitions by tracing possible swaps  backwards and inducts on the maximum number of customers involved: the base case is the \gls{oi} insertion identity, while the induction step uses the
	order independent property
	of the function~$\gamma$ to reduce to a shorter prefix of the state with one fewer potentially involved job.
	
	Summing \eqref{eq:p-balance-arrivals} over $u_i\in\cU$ and adding \eqref{eq:p-balance-departures} now yields global balance, yielding that $\pip$ is a  stationary measure. Its normalization is unchanged from the \gls{oi} case, giving $\Ap=\Ao$.
\end{proof}

\subsection{Whittle networks} \label{sec:w}

The third and last open model we consider is a Whittle network; for a longer discussion on this model,
see \cite[Chapter~1]{S99}.

\subsubsection{Definition}

We again let $\cU = \{u_1, u_2, \ldots, u_n\}$ denote a finite set.
In this model, each element $u_i \in \cU$ denotes both
a class of customers and a queue,
so that a customer is of class~$u_i$
if and only if it is in queue~$u_i$.
The network state is only described by its macrostate,
that is, by the vector $x = (x_{u_1}, x_{u_2}, \ldots, x_{u_n}) \in \bN^n$
such that $x_{u_i}$ is the number of class-$u_i$ customers
(that is, of customers at queue~$u_i$),
either waiting or in service,
for each $u_i \in \cU$.
As detailed below,
the evolution over time of this macrostate
defines a \gls{ctmc}
with state space~$\bN^n$ and the following transitions
out of each state $x \in \bN^n$:
\begin{align*}
	x \mapsto \begin{cases}
		x + e_{u_i}
		&\text{at rate $\lambda_{u_i}$, for each $u_i \in \cU$}, \\
		x - e_{u_i}
		&\text{at rate $\overline\gamma_{u_i}(x)$, for each $u_i \in \support(x)$.}
	\end{cases}
\end{align*}
Recall that $\support(x) = \{u_i \in \cU: x_{u_i} \ge 1\}$
and $e_{u_i}$ is the $n$-dimensional vector
with one in component~$u_i$ and zero elsewhere.
Here, $\lambda_{u_i} > 0$ is the rate of the Poisson process
according to which customers enter the network at queue~$u_i$ and,
for each $x \in \bN^n$,
$\overline\gamma_{u_i}(x)$ is the departure rate
of class-$u_i$ customers.
The service rate function
$\overline\gamma: \bN^n \to [0, +\infty)^n$
is assumed to be balanced,
in a sense that will be specified in
\Cref{def:w-balance} and \Cref{lem:w-balance} below.
Our definition of a Whittle network
implies that there is no internal routing between queues
(a customer visits exactly one queue),
so that the dynamics of different queues are coupled only
via their service rates,
which may depend on the state of the whole network.
There exists a more general definition of Whittle networks
that includes both static and state-dependent routing
\cite[Chapter~1]{S99},
but we will not need it in this paper.

Following classical work on Whittle networks,
we assume that the rate function~$\overline\gamma$ is such that
$\overline\gamma_{u_i}(x) > 0$ if and only if $x_{u_i} > 0$.
Furthermore, we assume that $\overline\gamma$
satisfies \Cref{def:w-balance} below;
the three parts of this definition
are proved to be equivalent to each other
in \Cref{lem:w-balance}.

\begin{definition} \label{def:w-balance}
	Consider a rate function $\overline\gamma: \bN^n \to [0, +\infty)^{n}$.
	\begin{enumerate}
		\item \label{def:w-balance-1}
		The function~$\overline\gamma$
		is called \emph{balanced} if
		\begin{align*}
			\overline\gamma_{u_i}(x) \overline\gamma_{u_j}(x - e_{u_i})
			&= \overline\gamma_{u_i}(x - e_{u_j}) \overline\gamma_{u_j}(x),
			\quad \text{for each $x \in \bN^n$ and $u_i, u_j \in \support(x)$}.
		\end{align*}
		\item \label{def:w-balance-2}
		Let $\overline\Gamma: \bN^n \to (0, +\infty)$
		so that $\overline\Gamma(0) = 1$.
		The function $\overline\gamma$
		is called \emph{$\overline\Gamma$-balanced} if
		\begin{align} \label{eq:w-balance-2}
			\overline\gamma_{u_i}(x)
			&= \frac{\overline\Gamma(x - e_{u_i})}{\overline\Gamma(x)},
			\quad \text{for each $x \in \bN^n$ and $u_i \in \support(x)$}.
		\end{align}
		\item \label{def:w-balance-3}
		Let $\overline\Gamma: \bN^n \to (0, +\infty)$
		so that $\overline\Gamma(0) = 1$.
		The function $\overline\gamma$
		is called \emph{$\overline\Gamma$-balanced} if
		\begin{align} \label{eq:w-balance-3}
			\overline\Gamma(x)
			= \prod_{p = 1}^{\lVert x \rVert}
			\frac1{\overline\gamma_{c_p}(e_{c_1} + \ldots + e_{c_p})},
			\quad
			\text{for each $x \in \bN^n$
				and $c \in \cU^*$
				such that $|c| = x$.}
		\end{align}
	\end{enumerate}%
\end{definition}

\begin{lemma} \label{lem:w-balance}
	Consider a function
	$\overline\gamma: \bN^n \to [0, +\infty)^{n}$.
	The following statements are equivalent:
	\begin{itemize}
		\item $\overline\gamma$
		is balanced in the sense of \Cref{def:w-balance}.\ref{def:w-balance-1}
		\item There exists
		$\overline\Gamma: \bN^n \to (0, +\infty)$
		such that $\overline\gamma$
		is $\overline\Gamma$-balanced
		in the sense of
		\Cref{def:w-balance}.\ref{def:w-balance-2}.
		\item There exists
		$\overline\Gamma: \bN^n \to (0, +\infty)$
		such that $\overline\gamma$
		is $\overline\Gamma$-balanced
		in the sense of
		\Cref{def:w-balance}.\ref{def:w-balance-3}.
	\end{itemize}
\end{lemma}

\begin{proof}
	This is a classical result in Whittle networks,
	which is shown in a similar way as \Cref{lem:ww-balance} in \Cref{sec:ww}.
\end{proof}

Equations~\eqref{eq:w-balance-2} and~\eqref{eq:w-balance-3} define
a one-to-one mapping
between balanced rate functions and balance functions. More specifically, each balance function $\overline\Gamma$ defines a unique
($\overline\Gamma$-)balanced
rate function~$\overline\gamma$ via~\eqref{eq:w-balance-2}, and conversely, each balanced rate function $\overline\gamma$ defines a unique balance function~$\overline\Gamma$ via~\eqref{eq:w-balance-3}.

\subsubsection{Stationary distribution}

\Cref{prop:w-stationary} below gives the stationary distribution
of the \gls{ctmc} associated with the macrostate.
Note that, while the service rates appear directly in the model's transition rates,
the balance function is useful to express the stationary distribution, as shown in \Cref{prop:w-stationary} below.

\begin{proposition}[Theorem~1.15 in \cite{S99}] \label{prop:w-stationary}
	The \gls{ctmc} defined by the evolution over time of the macrostate of the Whittle network admits the following product-form stationary measures:
	\begin{align} \label{eq:w-stationary}
		\piw(x) &= \piw(0) \overline\Gamma(x) \prod_{u_i \in \cU} {\lambda_{u_i}}^{x_{u_i}},
		\quad \text{for each $x \in \bN^n$},
	\end{align}
	where $\piw(0)$ is a positive real number.
	This Markov chain is positive recurrent if and only if
	\begin{align*}
		\Aw &\triangleq \sum_{x \in \bN^n} \overline\Gamma(x) \prod_{u_i \in \cU} {\lambda_{u_i}}^{x_{u_i}} < +\infty,
	\end{align*}
	in which case its stationary distribution
	is given by~\eqref{eq:w-stationary}
	with $\piw(0) = \frac1{\Aw}$.
\end{proposition}

\subsubsection{Graph-based rate functions} \label{sec:w-examples}

Let us now define a broad family of balanced rate functions
(and their associated balance functions)
that will play a fundamental role throughout the paper.
\Cref{def:w-compatibility-graph} below
can be seen as the natural counterpart
of \Cref{def:o-compatibility-graph}
in the context of Whittle networks.
Some properties of the associated service-rate function
are derived in \Cref{prop:w-compatibility-graph}.
As shown in \Cref{ex:w}, a natural interpretation for
the second part~$\cV$ of the graph~$G$
is as a set of servers
that are compatible with their neighbor classes in~$G$.

\begin{definition} \label{def:w-compatibility-graph}
	Let $G = (\cU, \cV, \cE)$ be a bipartite graph,
	with $\cU = \{u_1, u_2, \ldots, u_n\}$
	and $\cV = \{v_1, v_2, \ldots, v_m\}$,
	such that $\cN^G_{u_i} \neq \emptyset$ for each $u_i \in \cU$.
	Also let $\phi = (\phi_{v_k})_{v_k \in \cV} \in (0, +\infty)^m$ be a vector.
	We define the balance function~$\overline\Gamma^{G, \phi}$
	generated by~$G$ and~$\phi$ recursively as follows:
	$\overline\Gamma^{G, \phi}(0) = 1$, and
	\begin{align} \label{eq:w-compatibility-graph}
		\overline\Gamma^{G, \phi}(x)
		&= \frac
		{\displaystyle \sum_{u_i \in \support(x)} \overline\Gamma^{G, \phi}(x - e_{u_i})}
		{\displaystyle \sum_{v_k \in \cV} \phi_{v_k} 1\left\{ \sum_{u_i \in \cN^G_{v_k}} x_{u_i} > 0 \right\}},
		\quad \text{for each $x \in \bN^n \setminus \{0\}$}.
	\end{align}
	The $\overline\Gamma^{G, \phi}$-balanced service-rate function
	is called the service-rate function generated by $G$ and~$\phi$
	and is denoted by~$\overline\gamma^{G, \phi}$.
\end{definition}

\begin{proposition}[Theorem~3 in \cite{SV15}] \label{prop:w-compatibility-graph}
	Let $G = (\cU, \cV, \cE)$ be a bipartite graph
	with parts $\cU = \{u_1, u_2, \ldots, u_n\}$
	and $\cV = \{v_1, v_2, \ldots, v_m\}$.
	Also let $\phi = (\phi_{v_k})_{v_k \in \cV} \in (0, +\infty)^m$ be a vector.
	The service-rate function~$\overline\gamma^{G, \phi}$
	generated by $G$ and~$\phi$ satisfies the following properties:
	for each $x \in \bN^n$,
	\begin{align}
		\label{eq:w-compatibility-graph-1}
		\sum_{u_i \in \support(x)} \overline\gamma^{G, \phi}_{u_i}(x)
		&= \sum_{v_k \in \cV} \phi_{v_k} 1\left\{ \sum_{u_i \in \cN^G_{v_k}} x_{u_i} > 0 \right\}, \\
		\label{eq:w-compatibility-graph-2}
		\sum_{u_i \in \cA} \overline\gamma^{G, \phi}_{u_i}(x)
		&\le \sum_{v_k \in \cV} \phi_{v_k}
		1 \left\{ \sum_{u_i \in \cN^G_{v_k} \cap \cA} x_{u_i} > 0 \right\},
		\quad \text{for each $\cA \subset \support(x)$}.
	\end{align}
\end{proposition}

We refer the reader to \cite[Theorem~3]{SV15}
for the proof of this result.
Here, we simply highlight that~\eqref{eq:w-compatibility-graph-1}
follows directly by combining~\eqref{eq:w-balance-2}
with~\eqref{eq:w-compatibility-graph},
and that the actual challenge is
to prove~\eqref{eq:w-compatibility-graph-2}.
Furthermore, observe that
the denominator on the right-hand side of~\eqref{eq:w-compatibility-graph}
coincides with the right-hand side of~\eqref{eq:w-compatibility-graph-1},
and that it shows a striking resemblance
with the rate function defined in \Cref{def:o-compatibility-graph}.
In fact, \eqref{eq:o-compatibility-graph}
and \eqref{eq:w-compatibility-graph-1} imply that
$\gamma^{G, \phi}(c) = \sum_{u_i \in \support(|c|)} \overline\gamma^{G, \phi}_{u_i}(|c|)$
for each $c \in \cU^*$.

\begin{example} \label{ex:w}
	Consider the SBQS introduced in \cite{SV15}
	as a model for bandwidth sharing in content-delivery networks.
	Like in \Cref{ex:o1,ex:o2}, we focus on the M-system
	with job types $\cT = \{t_1, t_2\}$
	and servers $\cS = \{s_1, s_2, s_3\}$.
	Jobs of type~$t_1$ (resp.\ $t_2$)
	enter as a Poisson process with rate $\lambda_{t_1}$ (resp.\ $\lambda_{t_2}$)
	and can only be served by servers~$s_1$ and~$s_2$ (resp.\ $s_2$ and~$s_3$).
	Each job requires a total amount of service that is
	exponentially distributed with mean~1.
	For each $s_i \in \{s_1, s_2, s_3\}$,
	server~$s_i$ has a service capacity equal to~$\mu_{s_i}$.
	
	The system is similar to \Cref{ex:o1} in the sense that each job can be in service on its two compatible servers at the same time, but now the capacity of each server $s_i\in\{s_1,s_2,s_3\}$ is also shared among all compatible jobs (e.g., server~$s_1$ shares its capacity among all type-$t_1$ jobs, and server~$s_2$ shares its capacity among all jobs).
	We first give a more formal definition of the resource-sharing policy,
	and then we make explicit the connection with Whittle networks.
	When the system is in macrostate
	$x = (x_{t_1}, x_{t_2}) \in \bN^2$,
	each type-$t_k$ job is served at rate
	$\overline\gamma^{G^\M, \mu}_{t_k}(x) / x_{t_k}$.
	Here, $\overline\gamma^{G^\M, \mu}$
	is the service-rate function generated
	by $G^\M$ and $\mu$,
	where $G^\M$ is the bipartite graph introduced in \Cref{sys:skill-based}, and $\mu = (\mu_{s_1}, \mu_{s_2}, \mu_{s_3})$.
	According to \Cref{prop:w-compatibility-graph},
	we have for each $x \in \bN^2 \setminus \{0\}$,
	\begin{align}
		\label{eq:w-ex-1}
		\overline\gamma^{G^\M, \mu}_{t_1}(x) &= \mu_{s_1} + \mu_{s_2}
		\text{ if $x_{t_1} \ge 1$ and $x_{t_2} = 0$}, &
		\overline\gamma^{G^\M, \mu}_{t_2}(x) &= \mu_{s_2} + \mu_{s_3}
		\text{ if $x_{t_1} = 0$ and $x_{t_2} \ge 1$},
	\end{align}
	and, if $x_{t_1} \ge 1$ and $x_{t_2} \ge 1$,
	\begin{align}
		\label{eq:w-ex-2}
		\overline\gamma^{G^\M, \mu}_{t_1}(x) + \overline\gamma^{G^\M, \mu}_{t_2}(x)
		&= \mu_{s_1} + \mu_{s_2} + \mu_{s_3}, &
		\overline\gamma^{G^\M, \mu}_{t_1}(x)
		&\le \mu_{s_1} + \mu_{s_2}, &
		\text{and } \overline\gamma^{G^\M, \mu}_{t_2}(x)
		&\le \mu_{s_2} + \mu_{s_3}.
	\end{align}
	As shown formally in \cite[Theorem~1]{SV15},
	these equations guarantee that the server capacities
	are used completely (subject to the compatibility constraints),
	and that no server capacity is exceeded.
	The resource allocation defined in this way is called \emph{balanced fairness.}
	Observe that we can interpret this system as a Whittle network with two classes/queues,
	one for type-$t_1$ jobs
	and another for type-$t_2$ jobs. In this Whittle network, the service rate at queue~$t_k$
	is $\overline\gamma^{G^\M, \mu}_{t_k}(x)$
	when the system is in macrostate $x \in \bN^2$.
	Note that \cite{SV15} considers a more general model,
	where the number of job types and servers is arbitrary,
	the mean service requirement of each job can be type-dependent,
	and the service requirements need not be exponentially distributed.\hfill$\triangleleft$
\end{example}

\subsection{Equivalence of the OI, P\&S and Whittle models} \label{sec:w-o-p-equivalence}

Although Whittle networks look a priori
very different from \gls{oi} queues,
\cite[Theorem~3.2]{C19-2} proved
a fundamental relationship
between these two models:
provided that the total departure rate in each state
is the same in the two models (Equation~\eqref{eq:w-o-p-equivalence-1} below),
the stationary measures of their macrostates
are also identical
(Equation~\eqref{eq:w-o-p-equivalence-stationary}).
\Cref{prop:p-stationary} implies that the same holds
if we replace the \gls{oi} queue
with any \gls{pands} queue
having the same rate function~$\gamma$.
One of our main contributions in \Cref{sec:closed-models}
is to derive a variant of this result
for closed queueing models.

\begin{proposition} \label{prop:w-o-p-equivalence}
	Consider an \gls{oi} queue and a \gls{pands} queue
	with a set $\cU = \{u_1, u_2, \ldots, u_n\}$ of classes,
	per-class arrival rates $\lambda_{u_1}$, $\lambda_{u_2}$, \ldots, $\lambda_{u_n}$,
	rate function~$\gamma$,
	and balance function~$\Gamma$.
	Consider a Whittle network
	with the same set $\cU$ of queues,
	per-queue arrival rates $\lambda_{u_1}$, $\lambda_{u_2}$, \ldots, $\lambda_{u_n}$,
	rate function $\overline\gamma$,
	and balance function $\overline\Gamma$.
	The following statements are equivalent:
	\begin{subequations}
		\label{eq:w-o-p-equivalence}
		\begin{align}
			\label{eq:w-o-p-equivalence-1}
			\gamma(c)
			&= \sum_{u_i \in \cU} \overline\gamma_{u_i}(x)
			\quad \text{for each $c \in \cU^*$ and $x \in \bN^n$ such that $|c| = x$}, \\
			\label{eq:w-o-p-equivalence-2}
			\sum_{c \in \cU^*: |c| = x} \Gamma(c)
			&= \overline\Gamma(x),
			\quad \text{for each $x \in \bN^n$}.
		\end{align}
	\end{subequations}
	Now, assume that \eqref{eq:w-o-p-equivalence} is satisfied, and that the \glspl{ctmc} defined by these three queues are positive recurrent. Then,
	the stationary distributions~$\pio$, $\pip$, and $\piw$
	of these \gls{oi} queue, \gls{pands} queue, and Whittle network, respectively, satisfy
	\begin{align} \label{eq:w-o-p-equivalence-stationary}
		\sum_{c \in \cU^*: |c| = x} \pio(c)
		&= \sum_{c \in \cU^*: |c| = x} \pip(c)
		= \piw(x),
		\quad \text{for each $x \in \bN^n$}.
	\end{align}
\end{proposition}

\begin{proof}
	We skip the proof of the equivalence between
	\eqref{eq:w-o-p-equivalence-1}
	and~\eqref{eq:w-o-p-equivalence-2},
	as a similar result will be shown in a more general setting
	in~\Cref{prop:universal-equivalence}.
	The first equality
	in \eqref{eq:w-o-p-equivalence-stationary}
	follows from \Cref{prop:p-stationary}.
	The second equality
	follows from \cite[Theorem~3.2]{C19-2}.
\end{proof}

\begin{example}
	We have already seen a broad family of \gls{oi} queues, \gls{pands} queues, and Whittle networks that satisfy the assumptions of \Cref{prop:w-o-p-equivalence}.
	Indeed, consider a bipartite graph~$G = (\cU, \cV, \cE)$
	with parts
	$\cU = \{u_1, u_2, \ldots, u_n\}$
	and $\cV = \{v_1, v_2, \ldots, v_m\}$,
	and a vector $\phi = (\phi_{v_1}, \phi_{v_2}, \ldots, \phi_{v_m}) \in (0, +\infty)^m$.
	Consider the \gls{oi} queue (or more generally a \gls{pands} queue)
	with set of customer classes~$\cU$,
	per-class arrival rates $\lambda_{u_1}, \lambda_{u_2}, \ldots, \lambda_{u_n}$,
	and service rate function~$\gamma^{G, \phi}$.
	Consider the Whittle network with
	set of queues~$\cU$,
	per-queue arrival rates~$\lambda_{u_1}, \lambda_{u_2}, \ldots, \lambda_{u_n}$,
	and service rate function~$\overline\gamma^{G, \phi}$.
	As observed before,
	\eqref{eq:o-compatibility-graph}
	and \eqref{eq:w-compatibility-graph-1} imply that
	$\gamma^{G, \phi}(c) = \sum_{u_i \in \support(|c|)} \overline\gamma^{G, \phi}_{u_i}(|c|)$
	for each $c \in \cU^*$,
	that is, \eqref{eq:w-o-p-equivalence-1}
	is satisfied for these two models.
	Hence, \Cref{prop:w-o-p-equivalence} implies that
	their stationary distributions are equal
	in the sense of~\eqref{eq:w-o-p-equivalence-stationary}
	when the corresponding \glspl{ctmc} are positive recurrent.
	
	A special case already appeared in \Cref{ex:o1,ex:w}.
	Both these examples refer to the M-model
	with arrival-rate vector $\lambda = (\lambda_{t_1}, \lambda_{t_2})$,
	service-rate vector $\mu = (\mu_{s_1}, \mu_{s_2}, \mu_{s_3})$,
	and the bipartite compatibility graph
	$G^\M = (\{t_1, t_2\}, \{s_1, s_2, s_3\}, \{ \{t_1, s_1\}, \{t_1, s_2\}, \{t_2, s_2\}, \{t_2, s_3\} \})$.
	\Cref{ex:o1} considers the 2-class \gls{oi} queue
	with arrival-rate vector~$\lambda$
	and rate function~$\gamma^{G^\M, \mu}$.
	\Cref{ex:w} considers the 2-class Whittle network
	with arrival-rate vector $\lambda$
	and rate function $\bar\gamma^{G^\M, \mu}$.
	These two models are equivalent
	in the sense that they satisfy
	the rate equality~\eqref{eq:w-o-p-equivalence-1}.
	This is a special case of the previous paragraph,
	but we can also check it directly via~\eqref{eq:o-ex},
	\eqref{eq:w-ex-1}, and~\eqref{eq:w-ex-2}
	(also accounting for the fact that
	$\overline\gamma^{G^\M, \mu}_{t_k}(x) = 0$ if $x_{t_k} = 0$).
	We assume that the \glspl{ctmc} associated with these two models are positive recurrent; by \cite{G15,SV15}, it suffices that $\lambda_{t_1} < \mu_{s_1} + \mu_{s_2}$, $\lambda_{t_2} < \mu_{s_2} + \mu_{s_3}$, and $\lambda_{t_1} + \lambda_{t_2} < \mu_{s_1} + \mu_{s_2} + \mu_{s_3}$.
	Thus, \Cref{prop:w-o-p-equivalence} implies that
	the stationary distributions
	of the models in \Cref{ex:o1,ex:w} are equal
	in the sense of~\eqref{eq:w-o-p-equivalence-stationary}.
	For illustration,
	let us write~\eqref{eq:w-o-p-equivalence-stationary}
	for a particular macrostate,
	$x = (x_{t_1}, x_{t_2}) = (2, 1)$,
	that has only three associated microstates:
	\begin{align}
		\label{eq:w-o-p-ex}
		\pio(t_2, t_1, t_1) + \pio(t_1, t_2, t_1) + \pio(t_1, t_1, t_2)
		&= \piw(2, 1).
	\end{align}
	To give further insight into this equation,
	let us write its two sides explicitly.
	The left-hand-side of~\eqref{eq:w-o-p-ex} can be written as follows:
	\begin{align*}
		&\pio(t_2, t_1, t_1) + \pio(t_1, t_2, t_1) + \pio(t_1, t_1, t_2) \\
		&\overset{\text{(a)}}=
		\pio(\varnothing) \left(
		\Gamma^{G^\M, \mu}(t_2, t_1, t_1)
		+ \Gamma^{G^\M, \mu}(t_1, t_2, t_1)
		+ \Gamma^{G^\M, \mu}(t_1, t_1, t_2)
		\right) {\lambda_{t_1}}^2 \lambda_{t_2}, \\
		&\overset{\text{(b)}}=
		\pio(\varnothing)
		\begin{aligned}[t]
			\Big(
			&\frac1{\mu_{s_2} + \mu_{s_3}}
			\frac1{\mu_{s_1} + \mu_{s_2} + \mu_{s_3}}
			\frac1{\mu_{s_1} + \mu_{s_2} + \mu_{s_3}} \\
			&+
			\frac1{\mu_{s_1} + \mu_{s_2}}
			\frac1{\mu_{s_1} + \mu_{s_2} + \mu_{s_3}}
			\frac1{\mu_{s_1} + \mu_{s_2} + \mu_{s_3}} \\
			&+
			\frac1{\mu_{s_1} + \mu_{s_2}}
			\frac1{\mu_{s_1} + \mu_{s_2}}
			\frac1{\mu_{s_1} + \mu_{s_2} + \mu_{s_3}}
			\Big) {\lambda_{t_1}}^2 \lambda_{t_2},
		\end{aligned}
		\\
		&\overset{\text{(c)}}=
		\pio(\varnothing)
		\begin{aligned}[t]
			&
			\left(
			\left(
			\frac1{\mu_{s_2} + \mu_{s_3}}
			+ \frac1{\mu_{s_1} + \mu_{s_2}}
			\right) \frac1{\mu_{s_1} + \mu_{s_2} + \mu_{s_3}}
			+ \left( \frac1{\mu_{s_1} + \mu_{s_2}} \right)^2
			\right) \\
			&\times \frac1{\mu_{s_1} + \mu_{s_2} + \mu_{s_3}}
			{\lambda_{t_1}}^2 \lambda_{t_2},
		\end{aligned}
	\end{align*}
	where (a) follows by
	applying~\eqref{eq:o-stationary},
	(b) by applying \eqref{eq:o-balance-function}
	and~\eqref{eq:o-ex},
	and (c) by factorizing.
	The right-hand side of~\eqref{eq:w-o-p-ex}
	can be rewritten as follows:
	\begin{align*}
		&\piw(2, 1) \\
		&\overset{\text{(a)}}=
		\piw(0) \overline\Gamma^{G^\M, \mu}(2, 1)
		{\lambda_{t_1}}^2 \lambda_{t_2}, \\
		&\overset{\text{(b)}}=
		\piw(0)
		\left(
		\overline\Gamma^{G^\M, \mu}(1, 1)
		+ \overline\Gamma^{G^\M, \mu}(2, 0)
		\right) \frac1{\mu_{s_1} + \mu_{s_2} + \mu_{s_3}}
		{\lambda_{t_1}}^2 \lambda_{t_2}, \\
		&\overset{\text{(c)}}=
		\piw(0)
		\begin{aligned}[t]
			&\left(
			\left(
			\frac1{\mu_{s_2} + \mu_{s_3}}
			+ \frac1{\mu_{s_1} + \mu_{s_2}}
			\right) \frac1{\mu_{s_1} + \mu_{s_2} + \mu_{s_3}}
			+ \left( \frac1{\mu_{s_1} + \mu_{s_2}} \right)^2
			\right) \\
			&\times \frac1{\mu_{s_1} + \mu_{s_2} + \mu_{s_3}}
			{\lambda_{t_1}}^2 \lambda_{t_2},
		\end{aligned}
	\end{align*}
	where (a) follows from~\eqref{eq:w-stationary},
	(b) by applying~\eqref{eq:w-compatibility-graph} once,
	and (c) by applying~\eqref{eq:w-compatibility-graph} multiple times recursively.
	Thus we can check visually that, up to the normalizing constants,
	both sides of~\eqref{eq:w-o-p-ex} are indeed equal to each other.\hfill$\triangleleft$
\end{example}

\section{Proofs}

\subsection{Proof of \Cref{prop:adherence}} \label{app:adherence}

We prove the equivalence for part~$\one$,
as for part~$\two$ it follows symmetrically.
This result is almost a tautology.
Let $(x^\one, x^\two) \in \cX$ and $u_i \in \cU$.
Recall that $\dep^\one(x^\one)$ is the set of token classes
that are maximal
for~$\preceq^\one$
in $\support(x^\one)$.

Let us first assume that $u_i \in \dep^\one(x^\one)$.
Since $(x^\one, x^\two) \in \bN^n \times \bN^n$
and $\dep^\one(x^\one) \subseteq \support(x^\one)$,
we have directly that $(x^\one - e_{u_i}, x^\two + e_{u_i}) \in \bN^n \times \bN^n$.
It is also immediate that $(x^\one - e_{u_i}) + (x^\two + e_{u_i}) = x^\one + x^\two = h$.
Thus, to prove that $(x^\one - e_{u_i}, x^\two + e_{u_i}) \in \cX$, it suffices to show that
$(x^\one - e_{u_i}, x^\two + e_{u_i})$ adheres to the placement order, that is:
\begin{align*}
	u_{i'} \nsucc^\one u_{j'}, \quad \text{for each $u_{i'} \in \support(x^\one - e_{u_i})$ and $u_{j'} \in \support(x^\two + e_{u_i})$}.
\end{align*}
Since $\support(x^\one - e_{u_i})$ is either $\support(x^\one)$ or $\support(x^\one) \setminus \{u_i\}$,
and $\support(x^\two + e_{u_i})$ is either $\support(x^\two)$ or $\support(x^\two) \cup \{u_i\}$,
it suffices to verify the following assertion:
\begin{align*}
	u_{i'} \nsucc^\one u_{j'}, \quad \text{for each $u_{i'} \in \support(x^\one)$ and $u_{j'} \in \support(x^\two) \cup \{u_i\}$}.
\end{align*}
The assertion for $u_{i'} \in \support(x^\one)$ and $u_{j'} \in \support(x^\two)$
follows from the fact that $(x^\one, x^\two) \in \cX$.
The assertion for $u_{i'} \in \support(x^\one)$ and $u_{j'} = u_i$
follows from the assumption that $u_i \in \dep^\one(x^\one)$.
Thus, $(x^\one - e_{u_i}, x^\two + e_{u_i}) \in \cX$.

Conversely, assume that $(x^\one - e_{u_i}, x^\two + e_{u_i}) \in \cX$.
Since $\cX \subset \bN^n \times \bN^n$, it follows that $x^\one_{u_i} - 1 \ge 0$,
that is, $u_i \in \support(x^\one)$.
But $(x^\one - e_{u_i}, x^\two + e_{u_i}) \in \cX$ also implies that
$(x^\one - e_{u_i}, x^\two + e_{u_i})$ adheres to the placement order,
which in turn implies that $u_{i'} \nsucc^\one u_i$
for each $u_{i'} \in \support(x^\one - e_{u_i})$.
Since $\support(x^\one - e_{u_i})$ is
either $\support(x^\one)$ or $\support(x^\one) \setminus \{u_i\}$,
it follows that $u_i \in \dep^\one(x^\one)$.
\hfill \qed

\subsection{Proof of \Cref{lem:ww-balance}} \label{app:ww-balance}

Equivalence of
\Cref{def:ww-balance}.\ref{def:ww-balance-2}
and \Cref{def:ww-balance}.\ref{def:ww-balance-3}
is immediate: the former is the recursive form of the latter.
Thus, we focus on proving equivalence of
\Cref{def:ww-balance}.\ref{def:ww-balance-1}
and \Cref{def:ww-balance}.\ref{def:ww-balance-2}.
Let $\tq \in \{\one, \two\}$.
We show the two directions of the equivalence separately.

Let us start with the easiest implication:
\Cref{def:ww-balance}.\ref{def:ww-balance-2}
implies \Cref{def:ww-balance}.\ref{def:ww-balance-1};
that is,
assuming that there exists a balance function $\overline\Gamma^\tq$ such that $\overline\gamma^\tq$ is $\overline\Gamma^\tq$-balanced, let us prove that $\overline\gamma^\tq$ is balanced.
For each $x \in \cX^\tq$ and $u_i, u_j \in \dep^\tq(x)$ with $u_i \neq u_j$, we have
\begin{align*}
	\overline\gamma^\tq_{u_i}(x)
	\overline\gamma^\tq_{u_j}(x - e_{u_i})
	&\overset{\text{(a)}}=
	\frac{\overline\Gamma^\tq(x - e_{u_i})}{\overline\Gamma^\tq(x)}
	\frac{\overline\Gamma^\tq(x - e_{u_i} - e_{u_j})}{\overline\Gamma^\tq(x - e_{u_i})}, \\
	&\overset{\text{(b)}}=
	\frac{\overline\Gamma^\tq(x - e_{u_i} - e_{u_j})}{\overline\Gamma^\tq(x - e_{u_j})}
	\frac{\overline\Gamma^\tq(x - e_{u_j})}{\overline\Gamma^\tq(x)}
	\overset{\text{(c)}}=
	\overline\gamma^\tq_{u_i}(x - e_{u_j})
	\overline\gamma^\tq_{u_j}(x),
\end{align*}
where (a) and (c) follow from~\eqref{eq:ww-balance-2},
and (b) by rearranging the factors.
This shows that $\overline\Gamma^\tq$-balance of $\overline\gamma^\tq$ also implies balance of $\overline\gamma^\tq$.

Next, let us show that
\Cref{def:ww-balance}.\ref{def:ww-balance-1}
implies \Cref{def:ww-balance}.\ref{def:ww-balance-2}.
Assume that $\overline\gamma^\tq$ is balanced.
We will prove the following statement by induction over
$k \in \{0, 1, \ldots, \lVert h \rVert\}$:
\textit{With $\cX^\tq_k \triangleq \{x \in \cX^\tq: \lVert x \rVert \le k\}$,
	there exists a function $\overline\Gamma^\tq: \cX^\tq_k \to (0, +\infty)$ that satisfies~\eqref{eq:ww-balance-2} for each $x \in \cX^\tq_k$.} Since
$\cX^\tq_{\lVert h \rVert} = \cX^\tq$,
this is sufficient to conclude the proof.

The base case, with $k = 0$, follows by observing that the restriction of~\eqref{eq:ww-balance-2} to $\cX^\tq_0$ is void.
Now let $k \in \{0, 1, \ldots, \lVert h \rVert - 1\}$, and assume that the statement is true when restricted to the set $\cX^\tq_k$.
We will extend the definition of~$\overline\Gamma^\tq$
from $\cX^\tq_k$ to $\cX^\tq_{k+1}$ and show that this extension satisfies~\eqref{eq:ww-balance-2}.
Let $x \in \cX^\tq_{k+1} \setminus \cX^\tq_k = \{x \in \cX^\tq: \lVert x \rVert = k + 1\}$.
For each $u_i, u_j \in \dep^\tq(x)$ with $u_i \neq u_j$, we have
\begin{align} \label{eq:ww-balance-path-consistency}
	\frac
	{\overline\Gamma^\tq(x - e_{u_i})}
	{\overline\gamma^\tq_{u_i}(x)}
	&\overset{\text{(a)}}=
	\frac
	{\overline\Gamma^\tq(x - e_{u_i} - e_{u_j})}
	{\overline\gamma^\tq_{u_i}(x)
		\overline\gamma^\tq_{u_j}(x - e_{u_i})}
	\overset{\text{(b)}}=
	\frac
	{\overline\Gamma^\tq(x - e_{u_i} - e_{u_j})}
	{\overline\gamma^\tq_{u_i}(x - e_{u_j})
		\overline\gamma^\tq_{u_j}(x)}
	\overset{\text{(c)}}=
	\frac
	{\overline\Gamma^\tq(x - e_{u_j})}
	{\overline\gamma^\tq_{u_j}(x)},
\end{align}
where (a) and (c) follow
from the induction hypothesis
and (b) from~\eqref{eq:ww-balance-1}.
Hence, we can let
\begin{align*}
	\overline\Gamma^\tq(x)
	&\triangleq
	\frac
	{\overline\Gamma^\tq(x - e_{u_i})}
	{\overline\gamma^{\tq}_{u_i}(x)},
	\quad \text{for an arbitrary }
	u_i \in \dep^\tq(x),
\end{align*}
Equation~\eqref{eq:ww-balance-path-consistency} implies that $\overline\Gamma^\tq(x)$ is well defined and satisfies~\eqref{eq:ww-balance-2}.
This shows that balance of $\overline\gamma^\tq$ also implies $\overline\Gamma^\tq$-balance of $\overline\gamma^\tq$ for some balance function~$\overline\Gamma^\tq$. The lemma now follows.
\hfill \qed

\subsection{Proof of \Cref{theo:ww-stationary}} \label{app:ww-stationary}

Let us first verify that the Markov chain is irreducible.
Let $x = (x^\one, x^\two) \in \cX$
and $u_i \in \dep^\one(x^\one)$.
The transition rate from state~$x$
to state $x' = (x^\one - e_{u_i}, x^\two + e_{u_i})$
is $\overline\gamma^\one_{u_i}(x^\one)$,
which is positive because $\overline\gamma^\one$ is $\prec^\one$-compatible
and $u_i \in \dep^\one(x^\one)$.
Since $x \in \cX$ and $u_i \in \support(x^\one)$,
we also know that $u_j \nsucc^\two u_i$
for each $u_j \in \support(x^\two)$,
so that $u_i \in \dep^\two(x^\two + e_{u_i})$.
Combining this with the assumption
that~$\overline\gamma^\two$ is $\prec^\two$-compatible,
we conclude that the transition rate
from state~$x'$ to state~$x$,
given by $\overline\gamma^\two_{u_i}(x^\two + e_{u_i})$,
is also positive.
Hence, by induction, we can verify that
there is a sequence of transitions with positive rate
going from state~$x$ to state~$(0, h)$,
and a sequence of transitions with positive rate
going from state~$(0, h)$ to state~$x$.
Since this is true for every $x \in \cX$, this is sufficient to show irreducibility.

Next, we verify that the candidate stationary distribution~$\piww$ given by~\eqref{eq:ww-stationary} satisfies the following local balance equations:
for each $(x^\one, x^\two) \in \cX$ and
$u_i \in \dep^\one(x^\one)$,
\begin{align*}
	\piww(x^\one, x^\two) \overline\gamma^\one_{u_i}(x^\one)
	= \piww(x^\one - e_{u_i}, x^\two + e_{u_i})
	\overline\gamma^\two_{u_i}(x^\two + e_{u_i}).
\end{align*}
Showing that~$\piww$ satisfies these local balance equations
will prove not only that~\eqref{eq:ww-stationary}
is the stationary distribution of the Markov process,
but also that this Markov process is time-reversible.
We now verify the local balance equations.
For each $(x^\one, x^\two) \in \cX$ and
$u_i \in \dep^\one(x^\one)$, we have
\begin{align*}
	\piww(x^\one, x^\two) \overline\gamma^\one_{u_i}(x^\one)
	&\overset{\text{(a)}}=
	\frac1{\Aww}
	\overline\Gamma^\one(x^\one)
	\overline\gamma^\one_{u_i}(x^\one)
	\overline\Gamma^\two(x^\two)
	\overset{\text{(b)}}=
	\frac1{\Aww}
	\overline\Gamma^\one(x^\one - e_{u_i})
	\overline\Gamma^\two(x^\two), \\
	&\overset{\text{(c)}}=
	\frac1{\Aww}
	\overline\Gamma^\one(x^\one - e_{u_i})
	\overline\Gamma^\two(x^\two + e_{u_i})
	\overline\gamma^\two_{u_i}(x^\two + e_{u_i}), \\
	&\overset{\text{(d)}}=
	\piww(x^\one - e_{u_i}, x^\two + e_{u_i})
	\overline\gamma^\two_{u_i}(x^\two + e_{u_i}),
\end{align*}
where (a) and (d)
follow from~\eqref{eq:ww-stationary}
and (b) and (c) from~\eqref{eq:ww-balance-2}.
By symmetry, we also obtain
$\piww(x^\one, x^\two)
\overline\gamma^\two_{u_i}(x^\two)
= \piww(x^\one + e_{u_i}, x^\two - e_{u_i})
\overline\gamma^\one_{u_i}(x^\one + e_{u_i})$
for each $(x^\one, x^\two) \in \cX$
and $u_i \in \dep^\two(x^\two)$.

Equation~\eqref{eq:ww-normalizing}
follows by combining~\eqref{eq:ww-stationary}
with the normalizing condition
$\sum_{x \in \cX} \piww(x) = 1$.
\hfill \qed

\subsection{Proof of \Cref{theo:pw-stationary}} \label{app:pw-stationary}

Let us first show that the Markov chain is irreducible.
Irreducibility will follow from two assumptions we made
on the transition rates, namely,
\begin{align*}
	\gamma^\one(c^\one) > 0,
	\text{ for each $c^\one \in \cC^\one \setminus \{\varnothing\}$},
	\text{ and }
	\overline\gamma^\two_{u_i}(x^\two) > 0,
	\text{ for each $x^\two \in \cX^\two$ and $u_i \in \dep^\two(x^\two)$}.
\end{align*}
More specifically, we will verify that,
for each $(c^\one, x^\two) \in \spacepw \setminus \{(\varnothing, h)\}$,
there is a sequence of transitions with positive rates
from $(c^\one, x^\two)$ to $(\varnothing, h)$,
and another sequence of transitions with positive rates
from $(\varnothing, h)$ to $(c^\one, x^\two)$.
Let $(c^\one, x^\two) \in \spacepw \setminus \{(\varnothing, h)\}$.
With $u_i = \cls(c^\one, 1)$, there is a transition
from state $(c^\one, x^\two)$ to state
$(\stt(c^\one, 1), x^\two + e_{u_i})$
at rate $\Delta\gamma^\one(c^\one_1)
= \gamma^\one(c^\one_1) - \gamma^\one(\varnothing)
= \gamma^\one(c^\one_1) > 0$,
with $\lVert x^\two + e_{u_i} \rVert = \lVert x^\two \rVert + 1$.
Conversely, with $u_i = c^\one_{\ell^\one}$,
there is a transition
from state $((c^\one_1, \ldots, c^\one_{\ell^\one - 1}), x^\two + e_{u_i})$
to state $(c^\one, x^\two)$
at rate $\overline\gamma^\two_{u_i}(x^\two + e_{u_i})$,
with again $\lVert x^\two + e_{u_i} \rVert_1 = \lVert x^\two \rVert + 1$.
Indeed, $\overline\gamma^\two_{u_i}(x^\two + e_{u_i}) > 0$
because $u_i \in \dep^\two(x^\two + e_{u_i})$
(which we can verify using arguments
similar to the proof of \Cref{prop:adherence}).
We can thus conclude by making a decreasing induction
over $\lVert x^\two \rVert \in \left\{ 0, 1, \ldots, \lVert h \rVert \right\}$.

Let us now verify that
the stationary distribution of the Markov chain is given by~\eqref{eq:pw-stationary}.
It suffices
to show that the distribution $\pipw$
given by~\eqref{eq:pw-stationary} satisfies
the following partial balance equations:
for each $(c^\one, x^\two) \in \spacepw$,
with $x^\one = |c^\one| = h - x^\two$,
\begin{align}
	\label{eq:pw-balance-1}
	\pipw(c^\one; x^\two) \gamma^\one(c^\one)
	&= \pipw((c^\one_1, \ldots, c^\one_{\ell^\one - 1}); x^\two + e_{c^\one_{\ell^\one}})
	\overline\gamma^\two_{c^\one_{\ell^\one}}(x^\two + e_{c^\one_{\ell^\one}}), \\
	\label{eq:pw-balance-2}
	\pipw(c^\one; x^\two) \overline\gamma^\two_{u_i}(x^\two)
	&= \sum_{d^\one \in \cC^\one_{x^\one + e_{u_i}}}
	\sum_{\substack{p = 1 \\ \stt(d^\one, p) = c^\one \\ \cls(d^\one, p) = u_i}}^{\ell^\one+1}
	\pipw(d^\one, x^\two - e_{u_i})
	\Delta\gamma^\one(d^\one_1, \ldots, d^\one_p),
\end{align}
where~\eqref{eq:pw-balance-1} has to be satisfied
whenever $c^\one \neq \varnothing$,
and~\eqref{eq:pw-balance-2}
for each $u_i \in \dep^\two(x^\two)$.

Let us first prove~\eqref{eq:pw-balance-1}
for each $(c^\one, x^\two) \in \spacepw$
such that $c^\one \neq \varnothing$.
Consider such a pair $(c^\one, x^\two)$.
Starting from the right-hand side of~\eqref{eq:pw-balance-1},
we have successively, with $u_i = c^\one_{\ell^\one}$,
\begin{align*}
	\pipw((c^\one_1, \ldots, c^\one_{\ell^\one - 1}), x^\two + e_{u_i})&
	\overline\gamma^\two_{u_i}(x^\two + e_{u_i}) \\
	&\overset{\eqref{eq:pw-stationary}}=
	\frac1{\Apw}
	\Gamma^\one(c^\one_1, \ldots, c^\one_{\ell^\one - 1})
	\overline{\Gamma}^\two(x^\two + e_{u_i})
	\overline\gamma^\two_{u_i}(x^\two + e_{u_i}), \\
	&\overset{\eqref{eq:ww-balance-2}}=
	\frac1{\Apw}
	\Gamma^\one(c^\one_1, \ldots, c^\one_{\ell^\one - 1}) \overline{\Gamma}^\two(x^\two), \\
	&\overset{\eqref{eq:pp-Pi}}=
	\frac1{\Apw}
	\Gamma^\one(c^\one) \gamma^\one(c^\one) \overline{\Gamma}^\two(x^\two), \\
	&\overset{\eqref{eq:pw-stationary}}=
	\pipw(c^\one; x^\two) \gamma^\one(c^\one).
\end{align*}

Let us now prove~\eqref{eq:pw-balance-2}
for each $(c^\one, x^\two) \in \spacepw$
and $u_i \in \dep^\two(x^\two)$.
Consider such a pair $(c^\one, x^\two)$ and class~$u_i$.
Starting from the left-hand side of~\eqref{eq:pw-balance-2},
we have successively with $x^\one = |c^\one| = h - x^\two$:
\begin{align*}
	\pipw(c^\one; x^\two) \overline\gamma^\two_{u_i}(x^\two)
	&\overset{\eqref{eq:pw-stationary}}=
	\frac1{\Apw}
	\Gamma^\one(c^\one) \overline{\Gamma}^\two(x^\two) \overline\gamma^\two_{u_i}(x^\two)
	\overset{\eqref{eq:ww-balance-2}}=
	\frac1{\Apw}
	\Gamma^\one(c^\one) \overline{\Gamma}^\two(x^\two - e_{u_i}), \\
	&\overset{(*)}=
	\frac1{\Apw}
	\left[ \text{ \footnotesize $
		\sum_{d^\one \in \cC^\one_{x^\one + e_{u_i}}}
		\sum_{\substack{p = 1 \\ \stt(d^\one, p) = c^\one, \\ \cls(d^\one, p) = u_i}}^{\ell^\one + 1}
		\Gamma^\one(d^\one) \Delta\gamma^\one(d^\one_1, \ldots, d^\one_p)
		$} \right]
	\overline{\Gamma}^\two(x^\two - e_{u_i}), \\
	&=
	\frac1{\Apw}
	\sum_{d^\one \in \cC^\one_{x^\one + e_{u_i}}}
	\sum_{\substack{p = 1 \\ \stt(d^\one, p) = c^\one, \\ \cls(d^\one, p) = u_i}}^{\ell^\one + 1}
	\Gamma^\one(d^\one) \overline{\Gamma}^\two(x^\two - e_{u_i})
	\Delta\gamma^\one(d^\one_1, \ldots, d^\one_p), \\
	&\overset{\eqref{eq:pw-stationary}}= 
	\sum_{d^\one \in \cC^\one_{x^\one + e_{u_i}}}
	\sum_{\substack{p = 1 \\ \stt(d^\one, p) = c^\one, \\ \cls(d^\one, p) = u_i}}^{\ell^\one + 1}
	\pipw(d^\one, x^\two - e_{u_i})
	\Delta\gamma^\one(d^\one_1, \ldots, d^\one_p),
\end{align*}
where ($*$) follows from \cite[Equation~(14)]{CD21}.
\hfill \qed

\subsection{Proof of \Cref{prop:universal-equivalence}}\label{app:universal-equivalence}

We first prove that \eqref{eq:universal-equivalence-mu} implies \eqref{eq:universal-equivalence-Pi}, after which we show the reverse direction.
Let $\tq \in \{\one, \two\}$,
and assume that~\eqref{eq:universal-equivalence-mu} is satisfied.
We will prove that \eqref{eq:universal-equivalence-Pi}
is satisfied by induction over $\ell = \lVert x \rVert$.
For $\ell = 0$, \eqref{eq:universal-equivalence-Pi}
is always satisfied
because both sides of the equation are 1.
Now let $\ell \in \{0, 1, \ldots, \lVert h \rVert - 1\}$
and assume that~\eqref{eq:universal-equivalence-Pi}
is satisfied
for each $x \in \cX^\tq$
such that $\lVert x \rVert = \ell$.
For each $x \in \cX^\tq$
such that $\lVert x \rVert = \ell + 1$,
we have successively
\begin{align*}
	\sum_{c \in \cC^\tq_{x}} \Gamma^\tq(c)
	&\overset{\text{(a)}}=
	\frac1{\gamma^\tq(d)}
	\sum_{u_i \in \dep^\tq(x)}
	\sum_{c \in \cC^\tq_{x - e_{u_i}}} \Gamma^\tq(c)
	\overset{\text{(b)}}=
	\frac1{\gamma^\tq(d)}
	\sum_{u_i \in \dep^\tq(x)}
	\overline\Gamma^\tq(x - e_{u_i}), \\
	&\overset{\text{(c)}}=
	\frac1{\gamma^\tq(d)}
	\sum_{u_i \in \dep^\tq(x)}
	\overline\gamma^\tq_{u_i}(x)
	\overline\Gamma^\tq(x)
	\overset{\text{(d)}}=
	\overline\Gamma^\tq(x),
\end{align*}
where $d$ is an arbitrary element of~$\cC^\tq_x$,
(a) follows by applying~\eqref{eq:pp-Pi} and the order-independence condition~\eqref{eq:o-oi-condition}
and by partitioning microstates depending on
the class of their last token,
(b) by applying the induction hypothesis,
(c) by applying~\eqref{eq:ww-balance-2},
and (d) applying~\eqref{eq:universal-equivalence-mu}.
This proves that~\eqref{eq:universal-equivalence-mu}
implies~\eqref{eq:universal-equivalence-Pi}.

Let us know assume~\eqref{eq:universal-equivalence-Pi}
and prove~\eqref{eq:universal-equivalence-mu}.
For each $x \in \cX^\tq$,
we have, with $\ell = \lVert x \rVert$,
\begin{align*}
	\sum_{u_i \in \cU}
	\overline\gamma^\tq_{u_i}(x)
	&\overset{\textrm{(a)}}=
	\sum_{u_i \in \dep^\tq(x)}
	\frac
	{\overline\Gamma^\tq(x - e_{u_i})}
	{\overline\Gamma^\tq(x)}
	\overset{\textrm{(b)}}=
	\frac1{\overline\Gamma^\tq(x)}
	\sum_{u_i \in \dep^\tq(x)}
	\sum_{c \in \cC^\tq_{x - e_{u_i}}}
	\Gamma^{\tq}(c), \\
	&\overset{\textrm{(c)}}=
	\frac1{\overline\Gamma^\tq(x)}
	\sum_{u_i \in \dep^{\tq}(x)}
	\sum_{c \in \cC^\tq_{x - e_{u_i}}}
	\gamma^\tq(c_1, \ldots, c_{\ell-1}, u_i)
	\Gamma^\tq(c_1, \ldots, c_{\ell-1}, u_i), \\
	&\overset{\textrm{(d)}}=
	\gamma^\tq(d)
	\frac{\sum_{c \in \cC^\tq_{x}} \Gamma^\tq(c)}
	{\overline\Gamma^\tq(x)}
	\overset{\textrm{(e)}}=
	\gamma^\tq(d),
\end{align*}
where $d$ is an arbitrary element of~$\cC^\tq_x$,
(a) follows from~\eqref{eq:ww-balance-2} and the fact that $\overline{\gamma}^\tq_{u_i}(x)$ is $\prec^\tq$-compatible (i.e., $\overline{\gamma}^\tq_{u_i}(x) =0$ for $u_i\notin \dep^\tq(x)$),
(b) from~\eqref{eq:universal-equivalence-Pi},
(c) from~\eqref{eq:pp-Pi},
(d) by changing indices in the sum and by applying the order-independence condition~\eqref{eq:o-oi-condition},
and (e) by applying again~\eqref{eq:universal-equivalence-Pi}.
\hfill \qed

\subsection{Proof of \Cref{theo:equivalence}} \label{app:equivalence}

We prove each equation one after another.

\paragraph*{Equation~\eqref{eq:equality-stationary-pw-pp}}

For each $(c^\one, x^\two) \in \spacepw$, we have:
\begin{align}
	\nonumber
	\Apw \pipw(c^\one, x^\two)
	&\overset{\text{\eqref{eq:pw-stationary}}}=
	\Gamma^\one(c^\one) \overline\Gamma^\two(x^\two)
	\overset{\text{\eqref{eq:universal-equivalence-Pi}}}=
	\sum_{c^\two \in \cC^\two_{x^\two}}
	\Gamma^\one(c^\one) \Gamma^\two(c^\two), \\
	\label{eq:equality-stationary-pw-pp-1}
	&\overset{\text{\eqref{eq:pp-stationary}}}=
	\sum_{c^\two \in \cC^\two_{x^\two}}
	\App \pipp(c^\one, c^\two).
\end{align}
Summing~\eqref{eq:equality-stationary-pw-pp-1}
over all $(c^\one, x^\two) \in \spacepw$
yields $\Apw = \App$.
Then, Equation~\eqref{eq:equality-stationary-pw-pp}
follows by substituting this information into~\eqref{eq:equality-stationary-pw-pp-1}.

\paragraph*{Equation~\eqref{eq:equality-stationary-ww-pw-pp}}

The proof of~\eqref{eq:equality-stationary-ww-pw-pp}
is similar to that of~\eqref{eq:equality-stationary-pw-pp}.
For each $(x^\one, x^\two) \in \cX$, we have
\begin{align}
	\nonumber
	\Aww \piww(x^\one, x^\two)
	&\overset{\text{\eqref{eq:ww-stationary}}}=
	\overline\Gamma^\one(x^\one) \overline\Gamma^\two(x^\two)
	\overset{\text{\eqref{eq:universal-equivalence-Pi}}}=
	\sum_{c^\one \in \cC^\one_{x^\one}}
	\Gamma^\one(c^\one) \overline\Gamma^\two(x^\two), \\
	\label{eq:equality-stationary-ww-pw-pp-1}
	&\overset{\text{\eqref{eq:pw-stationary}}}=
	\sum_{c^\one \in \cC^\one_{x^\one}}
	\Apw \pipw(c^\one, x^\two).
\end{align}
Summing~\eqref{eq:equality-stationary-ww-pw-pp-1}
over all $(x^\one, x^\two) \in \cX$
yields $\Aww = \Apw$.
Then, we obtain the first part of~\eqref{eq:equality-stationary-ww-pw-pp}
by substituting this information
into~\eqref{eq:equality-stationary-ww-pw-pp-1}.
The second part of~\eqref{eq:equality-stationary-ww-pw-pp}
follows by applying~\eqref{eq:equality-stationary-pw-pp}.

\paragraph*{Equations~\eqref{eq:equality-rates-ww-pp-one}--\eqref{eq:equality-rates-ww-pw}}

By combining the expressions~\eqref{eq:pp-stationary}, \eqref{eq:ww-stationary}, and~\eqref{eq:pw-stationary}
of $\pipp$,
$\piww$, %$\pipw$,
and $\pipw$
with Condition~\eqref{eq:universal-equivalence-Pi}
and the $\App = \Aww = \Apw$ equality showed above,
we can verify that proving~\eqref{eq:equality-rates-ww-pp-one}
and~\eqref{eq:equality-rates-ww-pw}
is actually equivalent to proving:
\begin{multline} \label{eq:equality-rates-ww-pp-one-1}
	\overline\gamma^\one_{u_i}(x^\one)
	= \sum_{c^\one \in \cC^\one_{x^\one}}
	\frac{\Gamma^\one(c^\one)}{\overline\Gamma^\one(x^\one)}
	\sum_{\substack{p = 1 \\ \cls(c^\one, p) = u_i}}^{\ell^\one}
	\Delta\gamma^\one(c^\one_1, \ldots, c^\one_p), \\[-.4cm]
	\quad \text{for each $x^\one \in \cX^\one$ and $u_i \in \dep^\one(x^\one)$}.
\end{multline}
We thus focus on proving~\eqref{eq:equality-rates-ww-pp-one-1}.
Consider $x^\one \in \cX^\one$,
and let $\ell^\one = \lVert x^\one \rVert$.
First observe that
\begin{align} \label{eq:equality-rates-ww-pp-one-2}
	\overline\gamma^\one_{u_i}(x^\one)
	&\overset{\eqref{eq:ww-balance-2}}=
	\frac{\overline\Gamma^\one(x^\one - e_{u_i})}{\overline\Gamma^\one(x^\one)}
	\overset{\eqref{eq:universal-equivalence-Pi}}=
	\frac1{\overline\Gamma^\one(x^\one)}
	\sum_{d^\one \in \cC^\one_{x^\one - e_{u_i}}} \Gamma^\one(d^\one).
\end{align}
Now, the following equation follows
by applying~\eqref{eq:p-induction-identity}
(imported from \cite[Equation~(14)]{CD21})
with $c = d^\one$, $\Gamma = \Gamma^\one$, and $\gamma = \gamma^\one$:
\begin{align*}
	\Gamma^\one(d^\one)
	&= \sum_{c^\one \in \cC^\one_{x^\one}}
	\sum_{\substack{p = 1 \\ \stt(c^\one, p) = d^\one \\
			\cls(c^\one, p) = u_i}}^{\ell^\one}
	\Gamma^\one(c^\one) \Delta\gamma^\one(c^\one_1, \ldots, c^\one_p),
	\quad \text{for each $d^\one \in \cC^\one_{x^\one - e_{u_i}}$}.
\end{align*}
Equation~\eqref{eq:equality-rates-ww-pp-one} follows by
substituting this equation into~\eqref{eq:equality-rates-ww-pp-one-2},
rearranging the sum signs, and simplifying.

\paragraph*{Equations~\eqref{eq:equality-rates-ww-pp-two}--\eqref{eq:equality-rates-pw-pp}}

The argument is similar.
By combining the expressions~\eqref{eq:pp-stationary}, \eqref{eq:ww-stationary}, and~\eqref{eq:pw-stationary}
of $\pipp$, $\piww$, and $\pipw$
with Condition~\eqref{eq:universal-equivalence-Pi}
and the $\App = \Aww = \Apw$ equality showed above,
we can again verify that~\eqref{eq:equality-rates-ww-pp-two} and~\eqref{eq:equality-rates-pw-pp}
are both equivalent to the following equation:
\begin{multline} \label{eq:equality-rates-ww-pp-two-1}
	\overline\gamma^\two_{u_i}(x^\two)
	= \sum_{c^\two \in \cC^\two_{x^\two}}
	\frac{\Gamma^\two(c^\two)}{\overline\Gamma^\two(x^\two)}
	\sum_{\substack{p = 1 \\ \cls(c^\two, p) = u_i}}^{\ell^\two}
	\Delta\gamma^\two(c^\two_1, \ldots, c^\two_p), \\[-.4cm]
	\quad \text{for each $x^\two \in \cX^\two$ and $u_i \in \dep^\two(x^\two)$}.
\end{multline}
Equation~\eqref{eq:equality-rates-ww-pp-two-1}
is shown in a similar way as~\eqref{eq:equality-rates-ww-pp-one-1},
by focusing on part~$\two$ instead of part~$\one$.
\hfill \qed

\subsection{Proof of \Cref{prop:alis-equivalence}} \label{app:alis-equivalence}

Consider $(x^\one, c^\two) \in \spacealis$.
First observe that
\begin{align*}
	\prod_{u_i \in \cU} \left( \frac1{\mu_{s_i}} \right)^{x^\one_{u_i}}
	&\overset{\text{(a)}}=
	\prod_{u_i \in \cU} \left( \frac1{\mu_{s_i}} \right)^{1 - |c^\two|_{u_i}}
	\overset{\text{(b)}}=
	\left( \prod_{u_i \in \cU} \frac1{\mu_{s_i}} \right)
	\left( \prod_{p = 1}^{\ell^\two} \mu_{c^\two_p} \right),
\end{align*}
where (a) follows by recalling that $x^\one_{u_i} = 1 - |c^\two|_{u_i}$ for each $u_i \in \cU$,
and (b) by rearranging the factors.
Combining this with \eqref{eq:alis-stationary} yields
\begin{align*}
	\pialis(x^\one, c^\two)
	&= \frac1{\Aalis}
	\left( \prod_{u_i \in \cU} \frac1{\mu_{s_i}} \right)
	\left( \prod_{p = 1}^{\ell^\two} \mu_{c^\two_p} \right)
	\Gamma^{\two, \alis}(c^\two)
	= \frac1{\Balis}
	\left( \prod_{p = 1}^{\ell^\two} \mu_{c^\two_p} \right)
	\Gamma^{\two, \alis}(c^\two),
\end{align*}
where $\Balis = \Aalis \prod_{u_i \in \cU} \mu_{s_i}$.
The proposition now follows from ~\eqref{eq:alis-Pi}.
\hfill \qed

\subsection{Proof of \Cref{prop:alis-rais-equivalence}} \label{app:alis-rais-equivalence}

We let the reader verify that the
Whittle networks in part~$\one$ of the two models have the same rate function.
In part~$\two$, \eqref{eq:alis-mutwo} and~\eqref{eq:rais-eq} imply that,
for each $x^\two \in \{0, 1\}^n$ and $c^\two \in \cU^*$ with $|c^\two| = x^\two$,
we have
\begin{align*}
	\gamma^{\two, \alis}(c^\two)
	= \sum_{u_i \in \cU} \overline\gamma^{\two, \rais}_{u_i}(x^\two)
	= \sum_{t_k \in \bigcup_{p = 1}^{\ell^\two}
		\cN^{G^{\two, \alis}}_{c^\two_p}} \lambda_{t_k}.
\end{align*}
Thus, Equation~\eqref{eq:universal-equivalence-mu} is satisfied
for each $\tq \in \{\one, \two\}$.
\hfill \qed

\subsection{Proof of \Cref{prop:rais-equivalence-alis}} \label{app:rais-equivalence-alis}

It follows from \Cref{theo:equivalence} and \Cref{prop:alis-rais-equivalence} that,
for each $x^\two \in \{0, 1\}^n$ and $u_i \in \cU$, we have
\begin{align*}
	\overline\gamma^{\two, \rais}_{u_i}(x^\two)
	&= \sum_{c^\two \in \cC^{\two, \alis}_{x^\two}}
	\frac{\pialis(x^\one, c^\two)}{\pirais(x^\one, x^\two)}
	\sum_{\substack{p = 1 \\ c^\two_p = u_i}}^{\ell^\two}
	\Delta\gamma^{\two, \alis}(c^\two_1, \ldots, c^\two_p).
\end{align*}
By applying the definition of~$\gamma^{\two, \alis}$ in~\eqref{eq:alis-mutwo}, we obtain
\begin{align*}
	\overline\gamma^{\two, \rais}_{u_i}(x^\two)
	&= \sum_{c^\two \in \cC^{\two, \alis}_{x^\two}}
	\frac{\pialis(x^\one, c^\two)}{\pirais(x^\one, x^\two)}
	\sum_{\substack{p = 1 \\ c^\two_p = u_i}}^{\ell^\two}
	\sum_{t_k \in \cT}
	\lambda_{t_k} 1 \left\{
	t_k \in
	\cN^{G^{\two, \alis}}_{u_i}
	\setminus
	\bigcup_{q = 1}^{p-1} \cN^{G^{\two, \alis}}_{c^\two_q}
	\right\}.
\end{align*}
Lastly, we rearrange the sums to obtain
\begin{align*}
	\overline\gamma^{\two, \rais}_{u_i}(x^\two)
	&= \sum_{t_k \in \cT}
	\lambda_{t_k}
	\sum_{c^\two \in \cC^{\two, \alis}_{x^\two}}
	\frac{\pialis(x^\one, c^\two)}{\pirais(x^\one, x^\two)}
	\sum_{p = 1}^{\ell^\two}
	\ind \left\{ c^\two_p = u_i, t_k \in \cN^{G^{\two, \alis}}_{u_i} \setminus \bigcup_{q = 1}^{p-1} \cN^{G^{\two, \alis}}_{c^\two_q} \right\}.
\end{align*}
Equation~\eqref{eq:rais-routing} follows by recognizing
the definition of $p_{t_k, u_i}(x^\two)$.

Let us now show that the rate function~$\overline\gamma^{\two, \rais}$
satisfies the inequality conditions~\eqref{eq:rais-leq}.
Consider $x^\two \in \{0, 1\}^n$ and $\cV \subseteq \support(x^\two)$,
and let $x^\one = 1 - x^\two$.
By~\eqref{eq:rais-routing}, we have
\begin{multline*}
	\sum_{u_i \in \cV} \overline\gamma^{\two, \rais}_{u_i}(x^\two) \\
	= \sum_{u_i \in \cV} \sum_{t_k \in \cT} \lambda_{t_k}
	\sum_{c^\two \in \cC^{\two, \alis}_{x^\two}}
	\text{\small $\frac{\pialis(x^\one, c^\two)}{\pirais(x^\one, x^\two)}$}
	\sum_{p = 1}^{\ell^\two}
	\ind \left\{ \text{$c^\two_p = u_i, t_k \in \cN^{G^{\two, \alis}}_{u_i} \setminus \bigcup_{q = 1}^{p-1} \cN^{G^{\two, \alis}}_{c^\two_q}$} \right\}.
\end{multline*}
By rearranging the sum signs, we obtain
\begin{multline*}
	\sum_{u_i \in \cV} \overline\gamma^{\two, \rais}_{u_i}(x^\two) \\
	= \sum_{t_k \in \hspace{-.1cm} \bigcup\limits_{u_i \in \cV}
		\cN^{G^{\two, \alis}}_{u_i}}
		\lambda_{t_k}
	\sum_{c^\two \in \cC^{\two, \alis}_{x^\two}}
	{\text{\small $\frac{\pialis(x^\one, c^\two)}{\pirais(x^\one, x^\two)}$} }
	\sum_{p = 1}^{\ell^\two}
	\ind \left\{ \text{$c^\two_p \in \cV, t_k \in \cN^{G^{\two, \alis}}_{c^\two_p} {\setminus} \bigcup_{q = 1}^{p-1} \cN^{G^{\two, \alis}}_{c^\two_q}$} \right\}.
\end{multline*}
Now, for each $t_k \in \bigcup_{u_i \in \cV} \cN^{G^{\two, \alis}}_{u_i}$
and $c^\two \in \cC^{\two, \alis}_{x^\two}$,
we have
\begin{align*}
	\sum_{p = 1}^{\ell^\two}
	\ind \left\{ c^\two_p \in \cV, t_k \in \cN^{G^{\two, \alis}}_{c^\two_p} \setminus \bigcup_{q = 1}^{p-1} \cN^{G^{\two, \alis}}_{c^\two_q} \right\}
	&\le 
	\sum_{p = 1}^{\ell^\two}
	\ind \left\{ t_k \in \cN^{G^{\two, \alis}}_{c^\two_p} \setminus \bigcup_{q = 1}^{p-1} \cN^{G^{\two, \alis}}_{c^\two_q} \right\}, \\
	&= 1 \left\{
	t_k \in \bigcup_{p = 1}^{\ell^\two}
	\cN^{G^{\two, \alis}}_{c^\two_p}
	\right\}
	\le 1.
\end{align*}
Thus, we obtain the inequality
\begin{align*}
	\sum_{u_i \in \cV} \overline\gamma^{\two, \rais}_{u_i}(x^\two)
	&\le \sum_{t_k \in \bigcup_{u_i \in \cV} \cN^{G^{\two, \alis}}_{u_i}} \lambda_{t_k}
	\sum_{c^\two \in \cC^{\two, \alis}_{x^\two}}
	\frac{\pialis(x^\one, c^\two)}{\pirais(x^\one, x^\two)}
	= \sum_{t_k \in \bigcup_{u_i \in \cV} \cN^{G^{\two, \alis}}_{u_i}} \lambda_{t_k},
\end{align*}
where the equality follows from~\eqref{eq:equality-stationary-ww-pw-pp}.
\hfill \qed

\subsection{Proof of \Cref{prop:fcfs-alis-micro-meso}} \label{app:fcfs-alis-micro-meso}

The proof is divided into three steps.

\paragraph*{Step 1: Simplify~\eqref{eq:fcfs-alis-micro-meso}}

Let us first rewrite
both sides of~\eqref{eq:fcfs-alis-micro-meso}
to highlight that this equation
is in fact a consequence of two simpler equations,
namely, \eqref{eq:intermediary-3} and~\eqref{eq:intermediary-4} below.
Let $(x^\one, x^\two) \in \cX^\fcfsalis$,
$d^\one \in \cD^{\one, \meso}_{x^\one}$,
and $d^\two \in \cD^{\two, \meso}_{x^\two}$.
The left-hand side of~\eqref{eq:fcfs-alis-micro-meso}
can be rewritten as follows:
\begin{align}
	\nonumber
	&\sum_{\substack{c \in \Sigma^\fcfsalis: \res^{\cW}(c^\one) = d^\one \\
			\text{and } \res^{\cU}(c^\two) = d^\two}}
	\pifcfsalis(c^\one, c^\two) \\
	\nonumber
	&\overset{\text{(a)}}=
	\frac1\App
	\sum_{\substack{c \in \Sigma^\fcfsalis: \res^{\cW}(c^\one) = d^\one \\
			\text{and } \res^{\cU}(c^\two) = d^\two}}
	\Gamma^{\one, \fcfsalis}(c^\one) \Gamma^{\two, \fcfsalis}(c^\two), \\
	\label{eq:intermediary-1}
	&\overset{\text{(b)}}=
	\frac1\App
	\left(
	\sum_{\substack{c^\one \in \cC^\one: |c^\one| = x^\one, \\
			\res^\cW(c^\one) = d^\one}}
	\Gamma^{\one, \fcfsalis}(c^\one)
	\right)
	\left(
	\sum_{\substack{c^\two \in \cC^{\two, \fcfsalis}: |c^\two| = x^\two, \\
			\res^\cU(c^\two) = d^\two}}
	\Gamma^{\two, \fcfsalis}(c^\two)
	\right),
\end{align}
where (a) follows from
the definition~\eqref{eq:fcfs-alis-micro} of~$\pifcfsalis$
and (b) from the structure
of the microstate space
(given by~\eqref{eq:pp-state-space},
\eqref{eq:fcfs-alis-cXa}, and~\eqref{eq:fcfs-alis-cCa}).
The right-hand side of~\eqref{eq:fcfs-alis-micro-meso}
can be rewritten as follows:
\begin{align}
	\nonumber
	\pimeso(d^\one, d^\two)
	&\overset{\text{(a)}}=
	\frac1\Ameso \Gamma^{\one, \fcfsalis}(d^\one) \Gamma^{\two, \fcfsalis}(d^\two)
	\prod_{w_k \in \cW} {\lambda_{t_k}}^{x^\one_{w_k}}
	\prod_{u_i \in \cU} {\mu_{s_i}}^{x^\two_{u_i}}, \\
	\nonumber
	&\overset{\text{(b)}}=
	\frac1\Ameso \Gamma^{\one, \fcfsalis}(d^\one) \Gamma^{\two, \fcfsalis}(d^\two)
	\prod_{w_k \in \cW} {\lambda_{t_k}}^{h_{w_k} - x^\two_{w_k}}
	\prod_{u_i \in \cU} {\mu_{s_i}}^{h_{u_i} - x^\one_{u_i}}, \\
	\label{eq:intermediary-2}
	&\overset{\text{(c)}}=
	\frac1{H^{\textsc{meso}}}
	\left( \text{\small $\Gamma^{\one, \fcfsalis}(d^\one) \prod_{u_i \in \cU} \left( \frac1{\mu_{s_i}} \right)^{x^\one_{u_i}}$} \right)
	\left( \text{\small $\Gamma^{\two, \fcfsalis}(d^\two) \prod_{w_k \in \cW} \left( \frac1{\lambda_{t_k}} \right)^{x^\two_{w_k}}$} \right),
\end{align}
where (a) follows from the definition~\eqref{eq:fcfs-alis-meso} of~$\pimeso$,
(b) by definition of the macrostate space~$\cX^\fcfsalis$,
and (c) by letting
$H^{\textsc{meso}} = \Ameso / (\prod_{w_k \in \cW} {\lambda_{t_k}}^{h_{w_k}} \prod_{u_i \in \cU} {\mu_{s_i}}^{h_{u_i}})$.
By combining~\eqref{eq:intermediary-1}
and~\eqref{eq:intermediary-2},
we conclude that, to prove~\eqref{eq:fcfs-alis-micro-meso},
it suffices to show the following two equations:
\begin{align}
	\label{eq:intermediary-3}
	\sum_{\substack{c^\one \in \cC^\one: |c^\one| = x^\one, \\ \res^\cW(c^\one) = d^\one}}
	\Gamma^{\one, \fcfsalis}(c^\one)
	&= \Gamma^{\one, \fcfsalis}(d^\one)
	\prod_{u_i \in \cU} \left( \frac1{\mu_{s_i}} \right)^{x^\one_{u_i}}, \\
	\label{eq:intermediary-4}
	\sum_{\substack{c^\two \in \cC^{\two, \fcfsalis}: |c^\two| = x^\two, \\
			\res^\cU(c^\two) = d^\two}}
	\Gamma^{\two, \fcfsalis}(c^\two)
	&= \Gamma^{\two, \fcfsalis}(d^\two)
	\prod_{w_k \in \cW} \left( \frac1{\lambda_{t_k}} \right)^{x^\two_{w_k}},
\end{align}
where~\eqref{eq:intermediary-3} is for each $x^\one \in \cX^{\one, \fcfsalis}, d^\one \in \cD^{\one, \meso}_{x^\one}$, and~\eqref{eq:intermediary-4} is for each $x^\two \in \cX^{\two, \fcfsalis}, d^\two \in \cD^{\two, \meso}_{x^\two}$.
In the remainder, we focus on proving~\eqref{eq:intermediary-3},
as~\eqref{eq:intermediary-4} follows by symmetry\footnote{%
	Actually, proving~\eqref{eq:intermediary-3}
	is slightly easier than proving~\eqref{eq:intermediary-4},
	because $h_{u_i} = 1$ for each $u_i \in \cU$,
	while in general $h_{w_k} \ge 1$ for each $w_k \in \cW$.
	However, one can verify that the argument below can be generalized,
	at the cost of more tedious notation.
}.
Equation~\eqref{eq:intermediary-3} is equivalent to the following equation:
\begin{align} \label{eq:intermediary-5}
	\sum_{\substack{c^\one \in \cC^\one: |c^\one| = x^\one, \\
			\res^\cW(c^\one) = d^\one}}
	\Gamma^{\one, \fcfsalis}(c^\one)
	\prod_{u_i \in \cU} {\mu_{s_i}} ^{x^\one_{u_i}}
	&= \Gamma^{\one, \fcfsalis}(d^\one),
	\quad \text{for each $x^{\one} \in \cX^{\one, \fcfsalis}, d^\one \in \cD^{\one, \meso}_{x^\one}$}.
\end{align}
Now recall that,
for each $x^\one \in \cX^{\one, \fcfsalis}$ and $u_i \in \cU$,
we have $x^\one_{u_i} \in \{0, 1\}$ because $h_{u_i} = 1$.
Thus, by renumbering the classes in $\cU$ if necessary,
we can assume without loss of generality
that $x^\one_{u_i} = 1$ for each $i \in \{1, 2, \ldots, g\}$
and $x^\one_{u_i} = 0$ for each $i \in \{g+1, \ldots, n\}$,
for some integer~$g \in \{0, 1, \ldots, n\}$,
so that~\eqref{eq:intermediary-5} is equivalent to
\begin{align} \label{eq:intermediary-6}
	\sum_{\substack{c^\one \in \cC^\one: |c^\one| = x^\one, \\
			\res^\cW(c^\one) = d^\one}}
	\Gamma^{\one, \fcfsalis}(c^\one)
	\prod_{i = 1}^g \mu_{s_i}
	&= \Gamma^{\one, \fcfsalis}(d^\one),
\end{align}
for each $g \in \{0, 1, \ldots, n\}, x^\one \in \cX^\one_g, d^\one \in \cD^{\one, \meso}_{x^\one}$,
where
$$\cX^\one_g = \{x^\one \in \cX^{\one, \fcfsalis}: \text{$x^\one_{u_i} = 1$ for all $i \in \{1, 2, \ldots, g\}$ and $x^\one_{u_i} = 0$ for all $i \in \{g+1, \ldots, n\}$}\}.
$$
In the remainder, we focus on proving~\eqref{eq:intermediary-6}.

\paragraph*{Step 2: Rewrite~\eqref{eq:intermediary-6}}

In the FCFS-ALIS model,
we have defined the functions~$\gamma^{\one, \fcfsalis}$ and~$\Gamma^{\one, \fcfsalis}$
only on~$\cC^{\one, \fcfsalis}$,
the subset of~$(\cW \cup \cU)^*$
made of sequences that adhere to the placement order.
However, we can easily extend these definitions
to all sequences in~$(\cW \cup \cU)^*$,
by using the first part of~\eqref{eq:fcfs-alis-mua} for~$\gamma^{\one, \fcfsalis}$
and~\eqref{eq:fcfs-alis-Pi} for~$\Gamma^{\one, \fcfsalis}$.
We also introduce the following notation.
For each $c = (c_1, c_2, \ldots, c_\ell) \in (\cW \cup \cU)^*$
and $p \in \{1, 2, \ldots, \ell+1\}$,
let
\begin{align*}
	c^{u_i \to p} = (c_1, \ldots, c_{p-1}, u_i, c_p, \ldots, c_\ell)
\end{align*}
denote the sequence obtained by adding token~$u_i$ to~$c$ in position~$p$.
If $p = 1$, token~$u_i$ is added at the beginning of the sequence,
with the convention that $(c_1, \ldots, c_{p-1}) = \varnothing$.
If $p = \ell + 1$, token~$u_i$ is added to the end of the sequence,
with the convention that $(c_p, \ldots, c_\ell) = \varnothing$.
Now, for each $c = (c_1, c_2, \ldots, c_\ell) \in \cW^*$,
$f \in \{2, 3, \ldots, n\}$,
and $p_i \in \{1, 2, \ldots, \ell+i\}$
for each $i \in \{1, 2, \ldots, f\}$,
we define recursively
\begin{align} \label{eq:fcfs-alis-recursive}
	c^{u_1, \ldots, u_{f-1}, u_f \to p_1, \ldots, p_{f-1}, p_f}
	= \left( c^{u_1, \ldots, u_{f-1} \to p_1, \ldots, p_{f-1}} \right)^{u_f \to p_f}.
\end{align}
That is,
$c^{u_1, \ldots, u_{f-1}, u_f \to p_1, \ldots, p_{f-1}, p_f}$
is obtained by first adding token~$u_1$
to~$c$ in position~$p_1$
(which gives~$c^{u_1 \to p_1}$),
then token~$u_2$
to $c^{u_1 \to p_1}$ in position~$p_2$
(which gives $c^{u_1, u_2 \to p_1, p_2}$),
and so on.
We adopt the convention that $c^{u_1, \ldots, u_{f-1}, u_f \to p_1, \ldots, p_{f-1}, p_f} = c$ if $f = 0$.
Lastly, for each $c = (c_1, c_2, \ldots, c_\ell) \in (\cW \cup \cU)^*$
and $p \in \{0, 1, \ldots, \ell\}$, we use the shorthand
$c_{1 \ldots p}$ for $(c_1, \ldots, c_p)$,
with the convention that $c_{1 \ldots p} = \varnothing$ if $p = 0$.

With the extended definitions of~$\gamma^{\one, \fcfsalis}$ and~$\Gamma^{\one, \fcfsalis}$
and this new notation at hand,
we are ready to rewrite~\eqref{eq:intermediary-6}
yet another time.
Indeed, we will verify that
the left-hand side of~\eqref{eq:intermediary-6}
can be rewritten as follows:
for each $g \in \{0, 1, \ldots, n\}$,
$x^\one \in \cX^\one_g$
and $d^\one \in \cD^{\one, \meso}_{x^\one}$,
we have
\begin{align} \label{eq:intermediary-7}
	\sum_{\substack{c^\one \in \cC^\one: |c^\one| = x^\one, \\
			\res^\cW(c^\one) = d^\one}}
	\Gamma^{\one, \fcfsalis}(c^\one) \prod_{i = 1}^g \mu_{s_i}
	&= \sum_{p_1 = 1}^{\ell^\one + 1} \dots
	\sum_{p_{g-1} = 1}^{\ell^\one + g - 1}
	\sum_{p_g = 1}^{\ell^\one + g}
	\begin{aligned}[t]
		&\Gamma^{\one, \fcfsalis}((d^\one)^{u_1, \ldots, u_{g-1}, u_g \to p_1, \ldots, p_{g-1}, p_g}) \\
		& \times \prod_{i = 1}^g \Delta\gamma^{\one, \fcfsalis}
		((d^\one)^{u_1, \ldots, u_i \to p_1, \ldots, p_i}_{1 \ldots p_i}),
	\end{aligned}
\end{align}
Here, $\ell^\one$ denotes the length of~$d^\one$,
and we adopt the convention that when $g = 0$,
the right-hand side simplifies to $\Gamma^{\one, \fcfsalis}(d^\one)$.
The two differences between the left-hand side
and the right-hand side of~\eqref{eq:intermediary-7}
are as follows:
(i) we made a change of variable to rewrite any sequence
$c^\one \in \cC^\one$ such that $|c^\one| = x^\one$ and $\res^\cW(c^\one) = d^\one$
as $(d^\one)^{u_1, \ldots, u_{g-1}, u_g \to p_1, \ldots, p_{g-1}, p_g}$
for some $p_1, p_2, \ldots, p_g$;
(ii) we replaced $\mu_{s_i}$
with $\Delta\gamma^{\one, \fcfsalis}((d^\one)^{u_1, \ldots, u_i \to p_1, \ldots, p_i}_{1 \ldots p_i})$.
To verify~\eqref{eq:intermediary-7},
it suffices to observe that,
by definition of~$\Delta\gamma^\one$, we have
\begin{align*}
	\prod_{i = 1}^g \Delta\gamma^{\one, \fcfsalis}\left( (d^\one)^{u_1, \ldots, u_i \to p_1, \ldots, p_i}_{1 \ldots p_i} \right)
	&= \begin{cases}
		\prod_{i = 1}^g \mu_{s_i}
		&\text{ if $\left( d^\one \right)^{u_1, \ldots, u_{g} \to p_1, \ldots, p_{g}} \in \cC^{\one, \fcfsalis}$}, \\
		0 &\text{otherwise}.
	\end{cases}
\end{align*}
Thus, proving~\eqref{eq:intermediary-6} is equivalent to proving
\begin{align} \label{eq:intermediary-8}
	\begin{aligned}
		\sum_{p_1 = 1}^{\ell^\one + 1} \dots
		\sum_{p_{g-1} = 1}^{\ell^\one + g - 1}
		\sum_{p_g = 1}^{\ell^\one + g}
		&\Gamma^{\one, \fcfsalis}
		\left( (d^\one)^{u_1, \ldots, u_{g-1}, u_g \to p_1, \ldots, p_{g-1}, p_g} \right)
		\prod_{i = 1}^g \Delta\gamma^{\one, \fcfsalis}
		\left( (d^\one)^{u_1, \ldots, u_i \to p_1, \ldots, p_i}_{1 \ldots p_i} \right) \\
		&= \Gamma^{\one, \fcfsalis}\left( d^\one \right),
		\text{for each $g \in \{0, 1, \ldots, n\}$, $x^\one \in \cX^\one_g$, and $d^\one \in \cD^{\one, \meso}_{x^\one}$}.
	\end{aligned}
\end{align}

\paragraph*{Step 3}

Lastly, \Cref{lem:intermediary-9} below proves an extension of~\eqref{eq:intermediary-8} to a broader set of states.

\begin{lemma} \label{lem:intermediary-9}
	For each $g \in \{0, 1, \ldots, n\}$, we have
	\begin{align} \label{eq:intermediary-9}
		\begin{aligned}
			&\sum_{p_1 = 1}^{\ell^\one + 1} \dots
			\sum_{p_{g-1} = 1}^{\ell^\one + g - 1}
			\sum_{p_g = 1}^{\ell^\one + g}
			\Gamma^{\one, \fcfsalis}
			\left( (d^\one)^{u_1, \ldots, u_{g-1}, u_g \to p_1, \ldots, p_{g-1}, p_g} \right)
			\prod_{i = 1}^g \Delta\gamma^{\one, \fcfsalis}
			\left( (d^\one)^{u_1, \ldots, u_i \to p_1, \ldots, p_i}_{1 \ldots p_i} \right) \\
			&= \Gamma^{\one, \fcfsalis}\left( d^\one \right),
			\quad
			\begin{aligned}[t]
				&\text{for each $d^\one = (d^\one_1, \ldots, d^\one_{\ell^\one}) \in \cW^*$ and $x^\one \in \{0, 1\}^n$ such that} \\
				&\text{$x^\one_{u_i} = 1$ for each $i \in \{1, 2, \ldots, g\}$ and $x^\one_{u_i} = 0$ for each $i \in \{g+1, \ldots, n\}$.}
			\end{aligned}
		\end{aligned}
	\end{align}
\end{lemma}

\begin{proof}
	Let us prove~\eqref{eq:intermediary-9}
	by induction over $g \in \{0, 1, \ldots, n\}$.
	The base case, for $g = 0$, is immediate:
	when $x^\one = 0$, for each $d^\one \in \cW^*$,
	the left-hand side of~\eqref{eq:intermediary-9}
	is simply given by $\Gamma^{\one, \fcfsalis}(d^\one)$,
	which is exactly the right-hand side of~\eqref{eq:intermediary-9}.
	Let us now show the induction step.
	Let $g \in \{1, 2, \ldots n\}$, $d^\one \in \cW^*$,
	and $x^\one \in \{0, 1\}^n$ such that
	$x^\one_{u_i} = 1$ for each $i \in \{1, 2, \ldots, g\}$ and $x^\one_{u_i} = 0$ for each $i \in \{g+1, \ldots, n\}$.
	Starting from the left-hand side of~\eqref{eq:intermediary-9},
	we obtain the right-hand side in four steps, (a)--(d),
	that are detailed below:
	\begin{align*}
		&\sum_{p_1 = 1}^{\ell^\one + 1} \dots
		\sum_{p_{g-1} = 1}^{\ell^\one + g - 1}
		\sum_{p_g = 1}^{\ell^\one + g}
		\Gamma^{\one, \fcfsalis}\left( (d^\one)^{u_1, \ldots, u_{g-1}, u_g \to p_1, \ldots, p_{g-1}, p_g} \right)
		\prod_{i = 1}^g \Delta\gamma^{\one, \fcfsalis}\left( (d^\one)^{u_1, \ldots, u_i \to p_1, \ldots, p_i}_{1 \ldots p_i} \right) \\
		&\overset{\text{(a)}}=
		\sum_{p_1 = 1}^{\ell^\one + 1} \dots
		\sum_{p_{g-1} = 1}^{\ell^\one + g - 1}
		\begin{aligned}[t]
			&\left(
			\text{\small
				$\sum_{p_g = 1}^{\ell^\one + g}
				\Gamma^{\one, \fcfsalis}\left( \left( d^\one \right)^{u_1, \ldots, u_{g-1}, u_g \to p_1, \ldots, p_{g-1}, p_g} \right)
				\Delta\gamma^{\one, \fcfsalis}\left( \left( d^\one \right)^{u_1, u_2, \ldots, u_g \to p_1, p_2, \ldots, p_g}_{1 \ldots p_g} \right)$
			}
			\right) \\
			&\times \prod_{i = 1}^{g-1} \Delta\gamma^{\one, \fcfsalis}\left( \left( d^\one \right)^{u_1, \ldots, u_i \to p_1, \ldots, p_i}_{1 \ldots p_i} \right),
		\end{aligned} \\
		&\overset{\text{(b)}}=
		\sum_{p_1 = 1}^{\ell^\one + 1} \dots
		\sum_{p_{g-1} = 1}^{\ell^\one + g - 1}
		\begin{aligned}[t]
			& \left(
			\text{ \footnotesize
				\hspace{-.2cm}
				$\sum_{p_g = 1}^{\ell^\one + g}
				\hspace{-.1cm}
				\Gamma^{\one, \fcfsalis} \hspace{-.1cm} \left( \left( \left( d^\one \right)^{u_1, \ldots, u_{g-1} \to p_1, \ldots, p_{g-1}} \right)^{u_g \to p_g} \right)
				\Delta\gamma^{\one, \fcfsalis} \hspace{-.1cm} \left( \left( \left( d^\one \right)^{u_1, \ldots, u_{g-1} \to p_1, \ldots, p_{g-1}} \right)^{u_g \to p_g}_{1 \ldots p_g} \right)$
			} \hspace{-.15cm}
			\right) \\
			&\times \prod_{i = 1}^{g-1} \Delta\gamma^{\one, \fcfsalis}\left( \left( d^\one \right)^{u_1, \ldots, u_i \to p_1, \ldots, p_i}_{1 \ldots p_i} \right),
		\end{aligned} \\
		&\overset{\text{(c)}}=
		\sum_{p_1 = 1}^{\ell^\one + 1} \dots
		\sum_{p_{g-1} = 1}^{\ell^\one + g - 1}
		\Gamma^{\one, \fcfsalis}\left( \left( d^\one \right)^{u_1, u_2, \ldots, u_{g-1} \to p_1, p_2, \ldots, p_{g-1}} \right)
		\prod_{i = 1}^{g-1} \Delta\gamma^{\one, \fcfsalis}\left( \left( d^\one \right)^{u_1, \ldots, u_i \to p_1, \ldots, p_i}_{1 \ldots p_i} \right), \\
		&\overset{\text{(d)}}=
		\Gamma^{\one, \fcfsalis}\left( d^\one \right).
	\end{align*}
	Step~(a) follows by isolating the sum and factor
	corresponding to class~$u_g$.
	Step~(b) follows by applying the recursive definition~\eqref{eq:fcfs-alis-recursive}.
	Now, for Step~(c), we apply~\eqref{eq:p-induction-identity} with $\Gamma = \Gamma^{\one, \fcfsalis}$, $\gamma = \gamma^{\one, \fcfsalis}$, and an empty swapping graph (i.e., no swaps), which yields:
	for each $c = (c_1, \ldots, c_\ell) \in (\cW \cup \cU)^*$
	and $u_i \in \cU$,
	\begin{align*}
		\sum_{p = 1}^{\ell+1} \Gamma^{\one, \fcfsalis}(c_1, \ldots, c_{p-1}, u_i, c_p, \ldots, c_\ell)
		\Delta\gamma^{\one, \fcfsalis}(c_1, \ldots, c_{p-1}, u_i)
		= \Gamma^{\one, \fcfsalis}(c).
	\end{align*}
	Applying this equation
	to $c = (d^\one)^{u_1, \ldots, u_{g-1} \to p_1, \ldots, p_{g-1}}$
	and $u_i = u_g$
	proves Step~(c).
	Lastly, Step~(d) follows from the induction hypothesis.
\end{proof}

\subsection{Proof of \Cref{prop:fcfs-rais-equivalence-rais}} \label{app:prop-fcfs-rais-equivalence-rais}

Let $x^\two \in \cX^{\two, \fcfsrais}$.
Let us first show~\eqref{eq:fcfs-rais-equivalence-rais-1}.
For each $u_i \in \support(x^\two) \cap \cU$, we have
\begin{align*}
	\overline\gamma^{\two, \fcfsrais}_{u_i}(x^\two)
	&\overset{\text{(a)}}= \frac
	{\overline\Gamma^{\two,\fcfsrais}(x^\two - e_{u_i})}
	{\overline\Gamma^{\two,\fcfsrais}(x^\two)}
	\overset{\text{(b)}}= \frac
	{\overline\Gamma^{\two,\rais}\left( \res^\cU(x^\two - e_{u_i}) \right)}
	{\overline\Gamma^{\two,\rais}\left( \res^\cU(x^\two) \right)}, \\
	&\overset{\text{(c)}}= \frac
	{\overline\Gamma^{\two,\rais}\left( \res^\cU(x^\two) - e_{u_i} \right)}
	{\overline\Gamma^{\two,\rais}\left( \res^\cU(x^\two) \right)}
	\overset{\text{(d)}}=
	\overline\gamma^{\two, \rais}_{u_i}(\res^\cU(x^\two)).
\end{align*}
where (a) and (d) follow from~\eqref{eq:ww-balance-2},
(b) from~\eqref{eq:fcfs-rais-Pitwo},
and (c) by observing that $\res^\cU(x^\two - e_{u_i}) = \res^\cU(x^\two) - e_{u_i}$.
This concludes the proof of~\eqref{eq:fcfs-rais-equivalence-rais-1}.
Equation~\eqref{eq:fcfs-rais-equivalence-rais-2}
follows from~\eqref{eq:ww-balance-2} and~\eqref{eq:fcfs-rais-Pitwo},
and by observing that $\res^\cU(x^\two - e_{w_k}) = \res^\cU(x^\two)$
for each $x^\two \in \cX^{\two, \fcfsrais}$
and $w_k \in \dep^\two(x^\two) \cap \cW$.
\hfill \qed

\subsection{Proof of \Cref{coro:fcfs-rais-equivalence-rais}} \label{app:fcfs-rais-equivalence-rais}

All results follow by combining \Cref{prop:fcfs-rais-equivalence-rais}
with results shown for the RAIS system:
The rate function~$\overline\gamma^{\two, \fcfsrais}$
satisfies the constraints
\eqref{eq:fcfs-rais-t_k}--\eqref{eq:fcfs-rais-leq}
as a consequence of \Cref{prop:rais-equivalence-alis}.
The rate function~$\overline\gamma^{\two, \fcfsrais}$
satisfies the constraint~\eqref{eq:fcfs-rais-eq}
because $\overline\gamma^{\two, \rais}$
satisfies~\eqref{eq:rais-eq} by construction.
Lastly, \eqref{eq:fcfs-rais-routing}
follows from~\eqref{eq:rais-routing}.
\hfill \qed

\subsection{Proof of \Cref{prop:fcfsalis-fcfsrais-equivalence}} \label{app:fcfsalis-fcfsrais-equivalence}

The equality
$\gamma^{\one, \fcfsalis} = \gamma^{\one, \fcfsrais}$
is by definition.
Now we show~\eqref{eq:universal-equivalence-mu}
for $\tq = \two$, which in this case says:
for each $c^\two \in \cC^{\two, \fcfsalis}$ and
$x^{\two} \in \cX^{\two, \fcfsrais}$ such that $|c^\two| = x^\two$,
\begin{align*}
	\gamma^{\two, \fcfsalis}(c^\two)
	= \sum_{w_k \in \dep^\two(x^\two) \cap \cW}
	\overline\gamma^{\two, \fcfsrais}_{w_k}(x^\two)
	+ \sum_{u_i \in \support(x^\two) \cap \cU}
	\overline\gamma^{\two, \fcfsrais}_{u_i}(x^\two),
\end{align*}
where on the right-hand side
we have applied~\eqref{eq:support}.
Let $c^\two \in \cC^{\two, \fcfsalis}$ and $x^{\two} \in \cX^{\two, \fcfsrais}$ such that $|c^\two| = x^\two$.
Starting from the right-hand side, we have successively:
\begin{align*}
	&\sum_{w_k \in \dep^\two(x^\two) \cap \cW}
	\overline\gamma^{\two, \fcfsrais}_{w_k}(x^\two)
	+ \sum_{u_i \in \support(x^\two) \cap \cU}
	\overline\gamma^{\two, \fcfsrais}_{u_i}(x^\two) \\
	&\overset{\text{(a)}}=
	\sum_{w_k \in \dep^\two(x^\two) \cap \cW}
	\lambda_{t_k}
	+ \sum_{t_k \in \cT}
	\lambda_{t_k}
	1 \left\{
	\sum_{\substack{u_i \in \support(x^\two) \cap \cU: \\ \{t_k, s_i\} \in \cE^\sbqs}}
	x^\two_{u_i} > 0
	\right\}, \\
	&\overset{\text{(b)}}=
	\sum_{t_k \in \cT}
	\lambda_{t_k} \left(
	1 \left\{
	w_k \in \dep^\two(x^\two) \cap \cW
	\right\}
	+ 1 \left\{
	\sum_{\substack{u_i \in \support(x^\two) \cap \cU: \\ \{t_k, s_i\} \in \cE^\sbqs}}
	x^\two_{u_i}
	> 0
	\right\}
	\right), \\
	&\overset{\text{(c)}}=
	\sum_{t_k \in \cT}
	\lambda_{t_k}
	1 \left\{ x^\two_{w_k} > 0 \right\}
	= 
	\sum_{t_k \in \cT}
	\lambda_{t_k}
	1 \left\{ |c^\two|_{w_k} > 0 \right\}
	\overset{\text{(d)}}=
	\gamma^{\two, \fcfsalis}(c^\two).
\end{align*}
Here, (a) follows from~\eqref{eq:fcfs-rais-t_k}
and~\eqref{eq:fcfs-rais-eq},
and (b) follows by rearranging the sums.
Step (c) follows by observing that,
due to the placement order,
the set
$\support(x^\two) \cap \cW
(= \{w_k \in \cW: x^\two_{w_k} > 0\})$
can be partitioned into two parts:
$\dep^\two(x^\two) \cap \cW$
and $\{w_k \in \cW: \{t_k, s_i\} \in \cE^\sbqs \text{ for some } u_i \in \support(x^\two) \cap \cU\}$.
Lastly, (d) follows from~\eqref{eq:fcfs-alis-mub}.
\hfill \qed

\end{document}